\newcommand{\aktretreat}{This research project was started at the annual research retreat of the Algorithmics and Computational Complexity (AKT) group of TU Berlin, held in Darlingerode, Germany, September 7-12, 2025.}
\newcommand{\thetitle}{Stable Housing Allocation with Diversity~Indices\thanks{\aktretreat}}

\def\thxPACSs{by Deutsche Forschungsgemeinschaft (DFG, German
	Research Foundation), project PACS (FL~1247/1-1, 522475669).}
\def\HUaffil{Humboldt-Universität zu Berlin, 
	Department of Computer Science, Algorithm Engineering Group, Germany}

\def\paperauthorlist{%
	\paperauthor{Paula~Böhm}{1}{}%
	\paperauthor{Robert~Bredereck}{1}{}%
	\paperauthor{Tom-Lukas~Breitkopf}{2}{}%
  \paperauthor{Till~Fluschnik}{3}{Funded \thxPACSs}%
	\paperauthor{Leon~Kellerhals}{1}{}%
}
\def\paperaffillist{%
	\paperaffil{1}{TU Clausthal, Institut für Informatik, Germany}%
	\paperaffil{2}{Technische Universität Berlin, Algorithmics and Computational Complexity, Germany}%
	\paperaffil{3}{\HUaffil}%
}

\documentclass[10pt,a4paper,onecolumn]{scrartcl}
\usepackage[margin=25mm]{geometry}

\usepackage[T1]{fontenc}
\usepackage{lmodern}
\setkomafont{disposition}{\normalfont\bfseries}
\setkomafont{descriptionlabel}{\normalfont\bfseries}
\makeatletter
\renewenvironment{abstract}{%
	\if@abstrt
		\small
		\begin{center}%
			{\normalfont\sectfont\nobreak\abstractname\vspace{-.5em}\vspace{\z@}}%
		\end{center}%
	\fi
	\list{}{%
		\leftmargin    2em%
		\rightmargin   \leftmargin
		\listparindent 1em%
		\itemindent    \z@
		\parsep        \z@ \@plus\p@
	}%
	\item\relax
}{%
	\endlist
}
\makeatother

\let\labeling\relax

\usepackage[square,authoryear,sort]{natbib}
\AtBeginDocument{\let\cite\citep}

\usepackage{authblk}
\def\paperauthor#1#2#3{%
	\if\relax\detokenize{#3}\relax
		\author[#2]{#1}%
	\else
		\author[#2]{#1\thanks{#3}$^,$}%
	\fi
}
\def\paperaffil#1#2{\affil[#1]{\normalsize #2}}
\paperauthorlist
\paperaffillist
\date{}

\usepackage{url}
\makeatletter
\renewcommand*{\@maketitle}{%
	\global\@topnum=\z@
	\setparsizes{\z@}{\z@}{\z@\@plus 1fil}\par@updaterelative
	\null
  \vskip -2em%
	\begin{center}%
		{\usekomafont{title}{\huge \@title \par}}%
		\vskip 1em
		{%
			\usekomafont{author}{%
				\lineskip .5em%
				\begin{tabular}[t]{c}
					\@author
				\end{tabular}\par
			}%
		}%
	\end{center}%
	\par
}
\def\url@leostyle{%
	\@ifundefined{selectfont}{\def\UrlFont{\sf}}{\def\UrlFont{\small\ttfamily}}}
\makeatother
\usepackage{graphicx}
\usepackage{booktabs}

\DeclareUnicodeCharacter{1EF3}{\`y}
\title{\thetitle}

\usepackage{amsmath, amssymb, amsthm}
\usepackage{nicefrac}
\usepackage[mathic]{mathtools}
\usepackage{stmaryrd}
\usepackage{thm-restate}
\usepackage{scalerel}
\usepackage{xcolor-material}
\usepackage{multirow}

\usepackage{xparse}
\usepackage{tabularray}
\UseTblrLibrary{booktabs,siunitx}
\NewDocumentCommand{\phantomsection}{}{}

\usepackage{dsfont, microtype, enumerate}
\usepackage{tabularx}

\usepackage{enumerate}

\usepackage{tikz}
\usetikzlibrary{arrows, arrows.meta, calc, decorations.pathmorphing, decorations.pathreplacing, calligraphy, backgrounds, math, shapes, shapes.geometric, spy, positioning, quotes,fit}
\usetikzlibrary{patterns.meta}

\tikzstyle{path} = [color=black!10,line cap=round, line join=round, line width=12pt]
\tikzset{
	vertex/.style={
		circle,
		draw=black,
		solid,
		thick,
		fill=white,
		minimum size=2mm,
		inner sep=0,
	},
	edge/.style={
		draw=black,
		semithick,
	},
	arc/.style={
		edge,
		->,
		>=stealth',
	},
	colornode/.style = {
		circle,
		draw=#1!70!black,
		very thick,
		fill=#1
	},
	smallcolornode/.style = {
		colornode=#1,
		thick,
		scale=0.65
	}
}

\usepackage[pdfdisplaydoctitle,menucolor=orange!40!black,filecolor=magenta!40!black,urlcolor=blue!40!black,linkcolor=red!40!black,citecolor=green!40!black,colorlinks]{hyperref}
\usepackage[ocgcolorlinks]{ocgx2}
\usepackage[capitalise]{cleveref}

\usepackage{thmtools}
\makeatletter
\@ifundefined{newcounteralias}{}{%
  \renewcommand\thmt@autorefsetup{\@xa\def\csname\thmt@envname autorefname\@xa\endcsname\@xa{\thmt@thmname}}%
}
\makeatother

\theoremstyle{plain}
\newtheorem{theorem}{Theorem}
\newtheorem{lemma}[theorem]{Lemma}

\newtheorem{observation}[theorem]{Observation}

\crefname{theorem}{Theorem}{Theorems}
\Crefname{theorem}{Th}{Ths}
\newtheorem{rrule}{Reduction Rule}
\crefname{rrule}{Reduction Rule}{Reduction Rules}
\Crefname{rrule}{RR}{RRs}

\theoremstyle{definition}
\newtheorem{problem}{Problem}

\Crefname{observation}{Obs{.}}{Obs{.}}
\crefname{observation}{Observation}{Observations}

\crefname{corollary}{Corollary}{Corollaries}
\Crefname{corollary}{Cor{.}}{Cor{.}}

\theoremstyle{definition}

\theoremstyle{remark}

\declaretheorem[style=definition,name=Construction,qed=$\diamond$]{construction}
\crefname{construction}{Construction}{Constructions}

\newcommand{\prob}[1]{\textnormal{\textsc{#1}}}

\usepackage{xargs}

\newcommandx{\decprob}[6][1=Input,2=Question]{
\begin{problem}[{#3}]\label{prob:#4}
	\nobreakspace\par\noindent
	\setlength{\tabcolsep}{3pt}%
	\begin{tabularx}{0.95\linewidth}{@{}>{\normalsize}l>{\normalsize}X@{}}
		\normalsize
		{\bfseries #1:} & #5
	\end{tabularx}\par\noindent
	\begin{tabularx}{0.95\linewidth}{@{}>{\normalsize}l>{\normalsize}X@{}}
		\normalsize
		{\bfseries #2:} & #6
	\end{tabularx}
\end{problem}
}

\DeclarePairedDelimiterX{\abs}[1]{\lvert}{\rvert}{#1}

\newcommand{\mymathset}[1]{\mathds{#1}}
\newcommand{\NN}{\ensuremath{\mymathset{N}}}
\newcommand{\Nzero}{\ensuremath{\NN_0}}
\newcommand{\ZZ}{\ensuremath{\mymathset{Z}}}
\newcommand{\RR}{\ensuremath{\mymathset{R}}}

\newcommand{\XP}{\ensuremath{\mathrm{XP}}}
\newcommand{\FPT}{\ensuremath{\mathrm{FPT}}}
\newcommand{\NP}{\ensuremath{\mathrm{NP}}}

\newcommand{\yes}{\textnormal{\texttt{yes}}}
\newcommand{\no}{\textnormal{\texttt{no}}}

\newcommand{\wpb}{when parameterized by}

\NewDocumentCommand\brcs{m}{\left\{ #1 \right\}}
\NewDocumentCommand\bcks{d[]}{\left[ #1 \right]}
\NewDocumentCommand\bcksz{d[]}{\left[ #1 \right]_0}

\DeclareMathOperator{\supp}{supp}
\DeclareMathOperator*{\bigland}{\bigwedge}

\newcommand{\ceq}{\ensuremath{\coloneqq}}

\makeatletter
	\def\mk@font#1#2{\expandafter\def\csname mk#1\endcsname##1{%
			\expandafter\gdef\csname #1##1\endcsname{\ensuremath{#2{##1}}}}}
	\mk@font{cal}{\mathcal}\mk@font{bf}{\mathbf}\mk@font{rm}{\mathrm}
	\@tfor\L:=A,B,C,D,E,F,G,H,I,J,K,L,M,N,O,P,Q,R,S,T,U,V,W,X,Y,Z\do{%
		\expandafter\mkcal\L\expandafter\mkbf\L\expandafter\mkrm\L} %
	\@tfor\L:=a,b,c,d,e,f,g,h,i,j,k,l,m,n,o,p,q,r,s,t,u,v,w,x,y,z\do{%
		\expandafter\mkbf\L\expandafter\mkrm\L} %
\makeatother

\newcommand\cc{\boldsymbol{\mathit{c}}}
\newcommand\ff{\boldsymbol{\mathit{f}}}
\newcommand\uu{\boldsymbol{\mathit{u}}}

\newcommand{\Pot}{\operatorname{\calP}}

\newcommand{\RD}{$(\Rightarrow)\quad$}
\newcommand{\LD}{$(\Leftarrow)\quad$}

\newcommandx{\set}[2][1=1]{\ensuremath{\{#1,\ldots,#2\}}}

\newcommand{\subCref}[2]{\Cref{#1}\eqref{item:#2}}
\newcommand{\subcref}[2]{\cref{#1}(\ref{item:#2})}

\newcommand{\tikzpreamble}{%
\tikzstyle{param}=[minimum width=5*\xr em,minimum height=1.75*\yr em,rounded corners,draw]
\tikzstyle{colPNPH}=[fill=red!70]
\tikzstyle{colXP}=[fill=yellow]
\tikzstyle{colWH}=[fill=orange]
\tikzstyle{colFPT}=[fill=green]
\tikzstyle{colFPTPK}=[preaction={fill=green},,pattern={Lines[%
			angle=45,
			distance=6pt,
			line width=3pt
		]}, pattern color=green!20!white]
}

\newcommand{\paraBox}[9]{%
	\node (#1) at (#2*\xs,#3*\ys)[minimum width=\bw*\xr cm,minimum height=\bh*\yr cm,rounded corners,fill=lightgray!75!white,draw]{};
	\node at (#1.north)[anchor=south,minimum width=\bw*\xr cm,minimum height=0.4*\yr cm,rounded corners,fill=lightgray!75!white,draw,inner sep=1pt]{\scriptsize #4};
	\node at (#1.south east)[anchor=north east,minimum width=0.5*\bw*\xr cm,minimum height=0.225*\yr cm,rounded corners,draw,fill=white,inner sep=0pt]{\tiny u-s};
	\node at (#1.south west)[anchor=north west,minimum width=0.5*\bw*\xr cm,minimum height=0.225*\yr cm,rounded corners,draw,fill=white,inner sep=0pt]{\tiny a-s};
	\node at (#1.west)[anchor=south west,minimum width=\bh*0.5*\yr cm,minimum height=0.25*\yr cm,rounded corners,draw,rotate=90,fill=white,inner sep=-1pt]{\tiny R};
	\node at (#1.west)[anchor=south east,minimum width=\bh*0.5*\yr cm,minimum height=0.25*\yr cm,rounded corners,draw,rotate=90,fill=white,inner sep=-1pt]{\tiny S};
	\node (#1nw) at (#1.north west)[anchor=north west,minimum width=0.5*\bw*\xr cm,minimum height=0.5*\bh*\yr cm,rounded corners,draw,#5]{};
	\node (#1ne) at (#1.north east)[anchor=north east,minimum width=0.5*\bw*\xr cm,minimum height=0.5*\bh*\yr cm,rounded corners,draw,#6]{};
	\node (#1sw) at (#1.south west)[anchor=south west,minimum width=0.5*\bw*\xr cm,minimum height=0.5*\bh*\yr cm,rounded corners,draw,#7]{};
	\node (#1se) at (#1.south east)[anchor=south east,minimum width=0.5*\bw*\xr cm,minimum height=0.5*\bh*\yr cm,rounded corners,draw,#8]{};
}

\newcommand{\LabelBoxes}[5]{%
	\foreach \x/\y in {nw/#2,ne/#3,sw/#4,se/#5}{
		\node at (#1\x)[scale=0.55]{\y};
	}
}

\newcommand{\HG}{\ensuremath{\mathcal{G}}}
\newcommand{\Hset}{\ensuremath{\mathcal{H}}}
\newcommand{\agents}{\ensuremath{A}}
\newcommand{\units}{\ensuremath{U}}
\newcommand{\house}{\ensuremath{H}}
\newcommand{\labelset}{\ensuremath{L}}
\newcommand{\labeling}{\ensuremath{\Lambda}}

\NewDocumentCommand{\labelvec}{O{}O{}}{\ensuremath{\lambda^{#1}_{#2}}}
\NewDocumentCommand{\HGlong}{O{\ensuremath{G = (V = \agents \uplus \units, E)}}O{\ensuremath{\Hset}}O{\ensuremath{\Lambda}}}{\ensuremath{\HG = (#1, #2, #3)}}
\NewDocumentCommand{\assign}{o}{\ensuremath{%
  \IfValueTF{#1}{%
    \ifx\relax#1\relax\pi\else\pi(#1)\fi%
  }{\pi}%
}}
\newcommand{\labelass}[2]{\ensuremath{\labelvec(#1, #2)}}

\newcommand{\Ri}{\ensuremath{\mathrm{Ri}}}
\newcommand{\Si}{\ensuremath{\mathrm{Si}}}
\newcommand{\houseColour}{orange}
\newcommand{\houseLabColour}{orange!70!black}

\newcommand{\mutually}{mutually}

\newcommand{\mutual}{mutual}
\newcommand{\Mutual}{Mutual}

\usepackage{etoolbox}
\newcommand{\appsymb}{$\bigstar$}
\NewDocumentCommand{\appref}{m}{\hyperref[proof:#1]{\appsymb}}
\newcommand{\FigMax}[1]{\llceil\hspace{-0.1em}#1\hspace{-0.1em}\rrceil}
\NewDocumentCommand{\maxH}{}{\FigMax{H}}%
\NewDocumentCommand{\maxNa}{}{\FigMax{N(a)}}%
\NewDocumentCommand{\maxNu}{}{\FigMax{N(u)}}%
\NewDocumentCommand{\maxNH}{}{\FigMax{N(\house)}}%

\newcommand{\appendixsection}[1]{%
	\gappto{\appendixProofText}{\section{Additional Material for Section~\ref{#1}}\label{app:#1}}%
}

\newcommand{\toappendix}[1]{%
  \gappto{\appendixProofText}
  {{
    #1
  }}
}

\newcommand{\appendixproof}[2]{%
  \gappto{\appendixProofText}
  {
    \subsection[Missing Proof]{Proof of \cref{#1}}\label{proof:#1}
    #2
  }%
}

\newcommand{\theabstract}{%
In various many-to-one matching settings, such as assigning agents (e.g., tenants) to grouped resources (units in houses), not just a single edge in the matching is of interest to the parties involved, but rather a whole connected component: Tenants may care not only about the unit they are assigned to, but also about their future neighbors in the house, just as houses may care about their tenants as a whole.

We introduce a model to assign agents to units in houses
where the preferences are not static, but depend on the assignment.
The goal is to achieve a diverse assignment based on labels carried by agents and houses:
the diversity of a house is based on the aggregate label multiset of its own labels and those of its tenants
and evaluated by a diversity index from ecology.

We capture these competing interests using a local stability concept:
An assignment is stable if there is no agent-unit pair that would benefit from being paired.
Depending on which side must strictly benefit, we obtain three notions: agent-stability, unit-stability, and mutual stability (both sides strictly benefit).
We show that a mutually stable assignment always exists and can be found in polynomial time, whereas agent- and unit-stable assignments need not exist, and deciding their existence is NP-hard.
We determine tractability borders and chart the parameterized complexity of these problems, showing that NP-hardness persists even under stark restrictions.
}

\begin{document}

\maketitle

\begin{abstract}
	\theabstract{}
\end{abstract}

\setcounter{tocdepth}{1}%
\tableofcontents

\section{Introduction}
In many real-world assignment settings, one matches agents to resources that come grouped into larger entities,
where the parties care not about a single agent-resource pair but about the \emph{composition} of each group.
Students, for instance, are assigned to rooms in shared flats and value flatmates from varied study programs;
residents of a co-housing project care about the mix of household types in their building;
and employees seated in a shared team office value deskmates who bring complementary skills and disciplines.
In all these settings, both sides value diversity within a group:
an agent is better off in a well-mixed group,
and the group---or the authority managing it---likewise favors a mixed composition,
as diverse environments can foster social cohesion~\cite{McKennaEtAl2018,GenkovaSchreiber2025,FanEtAl2023}.

Preferences described above cannot be modeled as explicit lists.
Instead, they are induced by the diversity of the respective group,
and they are interdependent: who joins a group changes how diverse it is for everyone already there
(some places may be occupied from the start, contributing to the mix).
Crucially, the allocation settings described above are often decentralized:
an agent may move to a more diverse group they prefer whenever that group does not thereby become less diverse,
so a planned assignment persists only if no such move is pending.
This calls for a \emph{local} notion of stability rather than global diversity maximization:
individual, self-interested moves need not improve---and may even harm---overall diversity,
so a maximally diverse assignment may simply unravel.
We give an abstract model (sketched next) that can be instantiated for concrete settings
such as housing or shared offices.

\paragraph{Model overview.}
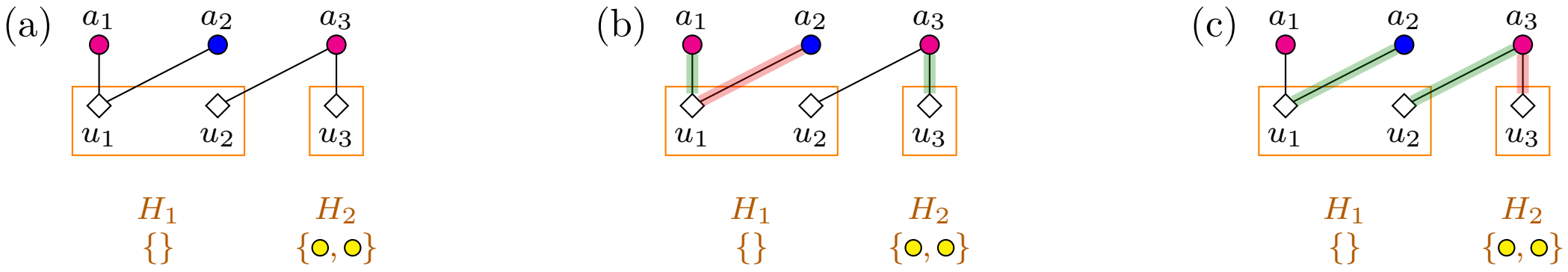
\begin{figure}[t]
 \centering
 \begin{tikzpicture}[x=0.7cm,y=0.6cm]
	\def\xr{1.5}
	\def\xs{3.5}
	\def\yr{0.9}
  \def\teps{0.225}
  \tikzstyle{unit}=[diamond, draw, scale=0.45]
  \tikzstyle{agent}=[circle, fill, draw, scale=0.5]
  \tikzstyle{edge}=[-]
  \tikzstyle{house}=[-,thin,color=\houseColour]
  \tikzstyle{houselabel}=[color=\houseLabColour,font=\footnotesize]
  \tikzstyle{pi}=[-, line width=3pt, green!50!black, opacity=0.3]
  \tikzstyle{break}=[-, line width=3pt, red!90!black, opacity=0.3]
  \def\labelr{\ensuremath{\{r\}}}
  \tikzset{every label/.style={font=\footnotesize}}

  \newcommand{\tikzlabel}[1]{\tikz{\node[circle,fill=#1,draw=black,scale=0.5] {}}}

  \newcommand{\ASE}{%
		\node (a1) at (0*\xr,1*\yr)[agent,fill=magenta,label={[label distance=-2pt]90:{$a_1$}}]{};
		\node (a2) at (1*\xr,1*\yr)[agent,fill=blue,label={[label distance=-2pt]90:{$a_2$}}]{};
		\node (a3) at (2*\xr,1*\yr)[agent,fill=magenta,label={[label distance=-2pt]90:{$a_3$}}]{};

		\node (u1) at (0*\xr,0*\yr)[unit,label={[label distance=-1pt]270:{$u_1$}}]{};
		\node (u2) at (1*\xr,0*\yr)[unit,label={[label distance=-1pt]270:{$u_2$}}]{};
		\node (u3) at (2*\xr,0*\yr)[unit,label={[label distance=-1pt]270:{$u_3$}}]{};

		\draw[house] ($(u1)+(-1.5*\teps,-3.25*\teps)$) rectangle ($(u2)+(1.5*\teps,1.25*\teps)$);
		\draw[house] ($(u3)+(-1.5*\teps,-3.25*\teps)$) rectangle ($(u3)+(1.5*\teps,1.25*\teps)$);

		\node (h1) at ($(u1)!0.5!(u2)$)[houselabel,yshift=-3.5*\yr em,align=center]{$H_1$\\$\{\}$};
    \node (h2) at (u3)[houselabel,yshift=-3.5*\yr em,align=center]{$H_2$\\$\{ \tikzlabel{yellow}, \tikzlabel{yellow}\}$};

		\draw[edge] (a1) -- (u1);
		\draw[edge] (a2) -- (u1);
		\draw[edge] (a3) -- (u2);
		\draw[edge] (a3) -- (u3);
  }
  \newcommand{\mylbl}[1]{\node at ($(a1)+(-0.6*\xr,+0.3*\yr)$)[]{(#1)};}

  \begin{scope}
   \ASE{}
   \mylbl{a}
  \end{scope}

  \begin{scope}[xshift=1*\xs*\xr cm]
   \ASE{}
   \draw[pi] (a1) -- (u1);
	 \draw[pi] (a3) -- (u3);
	 \draw[break] (a2) -- (u1);
   \mylbl{b}
  \end{scope}

  \begin{scope}[xshift=2*\xs*\xr cm]
   \ASE{}
   \draw[pi] (a2) -- (u1);
	 \draw[pi] (a3) -- (u2);
	 \draw[break] (a3) -- (u3);
   \mylbl{c}
  \end{scope}

 \end{tikzpicture}
 \caption{Example for our model with agents $a_1,a_2,a_3$, units
 $u_1,u_2,u_3$, and houses $H_1= \{u_1,u_2\}, H_2=\{u_3\}$.
 Colors indicate labels (so $a_1$ and $a_3$ have the same label,
 $H_1$ has no labels, $H_2$ one label twice).
 Edges in an assignment are green, breaking pairs red.
 The diversity index is Richness.
 (a) The input.
 (b) A unit-stable, but not agent-stable, assignment.
 (c) An agent-stable, but not unit-stable, assignment.
 }
 \label{fig:introex}
\end{figure}
We are given a set of \emph{agents}, each carrying a label,
and a set of \emph{units} grouped into \emph{houses}.
To model
occupied units, houses may already have some own labels.
If an agent and (the landlord of) a unit \emph{approve} each other,
there is an edge in the bipartite graph,
which, together with the partition into houses and all labelings, we call a \emph{housing graph}.
An \emph{assignment} is a matching in this graph.
The \emph{diversity} of a house (and its units and all agents assigned to its units)
is determined by the multiset of labels assigned to the house.
The diversity of an agent is always lowest when unassigned.
\newcommand{\figOverview}{%
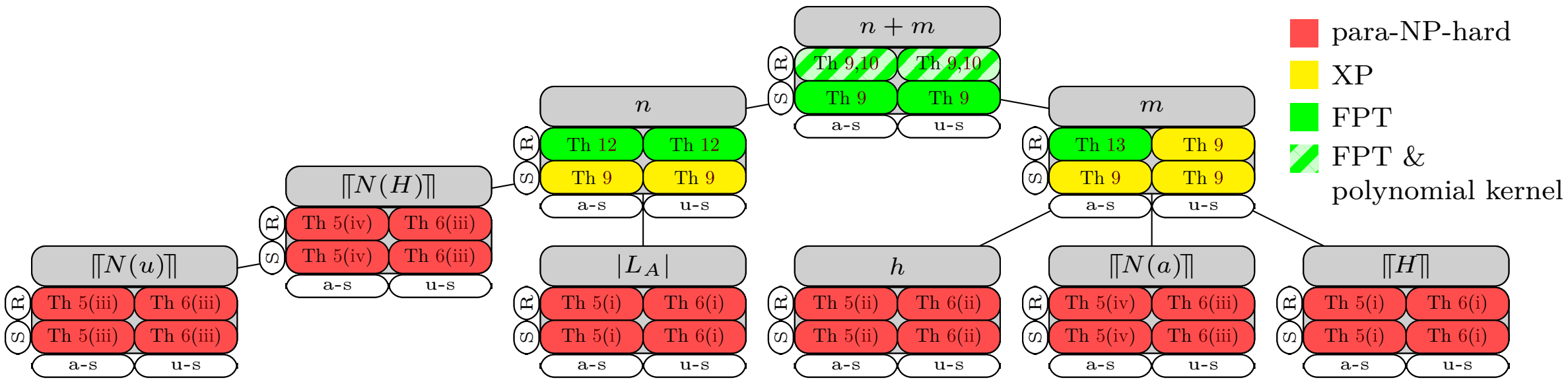
\begin{figure*}
 \centering
 \begin{tikzpicture}
	\def\xr{.98}
	\def\yr{1}
	\def\xs{1.3*\xr}
	\def\ys{1.6*\yr}
	\def\bw{2.1}
	\def\bh{0.66}
	\def\red{1}
	\ifnum\red=0
		\def\ll{3}
		\def\nbx{-4}\def\nby{3.5}
	\else
		\def\ll{4}
		\def\nbx{-5}\def\nby{4}%
	\fi
	\tikzpreamble{}

	\newcommand{\theBoxes}{
		\paraBox{nm}{1}{5.5}{$n+m$}{colFPTPK}{colFPTPK}{colFPT}{colFPT}{}
		\paraBox{n}{-1}{5}{$n$}{colFPT}{colFPT}{colXP}{colXP}{}
		\paraBox{m}{3}{5}{$m$}{colFPT}{colXP}{colXP}{colXP}{}
		\paraBox{LA}{-1}{\ll}{$|L_A|$}{colPNPH}{colPNPH}{colPNPH}{colPNPH}{}
		\paraBox{h}{1}{\ll}{$h$}{colPNPH}{colPNPH}{colPNPH}{colPNPH}{}
		\paraBox{Hsize}{5}{\ll}{$\FigMax{H}$}{colPNPH}{colPNPH}{colPNPH}{colPNPH}{}
		\paraBox{NBsize}{\nbx}{\nby}{$\FigMax{N(u)}$}{colPNPH}{colPNPH}{colPNPH}{colPNPH}{}
		\paraBox{NHsize}{-3}{4.5}{$\FigMax{N(H)}$}{colPNPH}{colPNPH}{colPNPH}{colPNPH}{}
		\paraBox{NAsize}{3}{\ll}{$\FigMax{N(a)}$}{colPNPH}{colPNPH}{colPNPH}{colPNPH}{}
		\ifnum\red=0
			\paraBox{LANHsize}{-4}{4}{$|L_A|+\FigMax{N(H)}$}{colWH}{colPNPH}{}{colPNPH}{}
			\paraBox{hNAsize}{5}{4}{$h+\FigMax{N(a)}$}{colPNPH}{colPNPH}{}{colPNPH}{}
		\fi
	}

	\newcommand{\theLabelings}{
    \LabelBoxes{nm}{{Th~\ref{thm:nm},\ref{thm:R:as:PKnm}}}{{Th~\ref{thm:nm},\ref{thm:R:as:PKnm}}}{\Cref{thm:nm}}{\Cref{thm:nm}}{}
		\LabelBoxes{n}{\Cref{thm:R:AS:nkernel}}{\Cref{thm:R:AS:nkernel}}{\Cref{thm:nm}}{\Cref{thm:nm}}{}
		\LabelBoxes{m}{\Cref{thm:R:AS:mFPT}}{\Cref{thm:nm}}{\Cref{thm:nm}}{\Cref{thm:nm}}{}
		\LabelBoxes{Hsize}{\subCref{thm:AS:nph}{AS:nph:1unit2labs}}{\subCref{thm:US:nph}{US:nph:1unit2labs}}{\subCref{thm:AS:nph}{AS:nph:1unit2labs}}{\subCref{thm:US:nph}{US:nph:1unit2labs}}{}
		\LabelBoxes{LA}{\subCref{thm:AS:nph}{AS:nph:1unit2labs}}{\subCref{thm:US:nph}{US:nph:1unit2labs}}{\subCref{thm:AS:nph}{AS:nph:1unit2labs}}{\subCref{thm:US:nph}{US:nph:1unit2labs}}{}
		\LabelBoxes{h}{\subCref{thm:AS:nph}{AS:nph:1house}}{\subCref{thm:US:nph}{US:nph:3houses}}{\subCref{thm:AS:nph}{AS:nph:1house}}{\subCref{thm:US:nph}{US:nph:3houses}}{}
		\LabelBoxes{NAsize}{\subCref{thm:AS:nph}{agent-nph-na:iii}}{\subCref{thm:US:nph}{US:nph:Nu1}}{\subCref{thm:AS:nph}{agent-nph-na:iii}}{\subCref{thm:US:nph}{US:nph:Nu1}}{}
		\LabelBoxes{NBsize}{\subCref{thm:AS:nph}{agent-nph-na:ii}}{\subCref{thm:US:nph}{US:nph:Nu1}}{\subCref{thm:AS:nph}{agent-nph-na:ii}}{\subCref{thm:US:nph}{US:nph:Nu1}}{}
		\LabelBoxes{NHsize}{\subCref{thm:AS:nph}{agent-nph-na:iii}}{\subCref{thm:US:nph}{US:nph:Nu1}}{\subCref{thm:AS:nph}{agent-nph-na:iii}}{\subCref{thm:US:nph}{US:nph:Nu1}}{}
		\ifnum\red=0
			\LabelBoxes{hNAsize}{}{\subCref{thm:US:nph}{US:nph:3houses}}{}{\subCref{thm:US:nph}{US:nph:3houses}}{}
			\LabelBoxes{LANHsize}{}{\subCref{thm:US:nph}{US:nph:Nu1}}{}{\subCref{thm:US:nph}{US:nph:Nu1}}{}
		\fi
	}

	\theBoxes{}

	\ifnum\red=0
		\foreach \x/\y in {n/nm,m/nm,LA/n,
		NBsize/NHsize,NHsize/n,h/m,NAsize/m,Hsize/m,h/hNAsize,NAsize/hNAsize,LA/LANHsize,NHsize/LANHsize,LANHsize/n}{\draw[-] (\x.north) to (\y);}
	\else
		\foreach \x/\y in {n/nm,m/nm,LA/n,
		NBsize/NHsize,NHsize/n,h/m,NAsize/m,Hsize/m}{\draw[-] (\x.north) to (\y);}
	\fi

	\theBoxes{}
	\theLabelings{}

	\begin{scope}[shift={(4.2*\xs,5.8*\ys)},every label/.style={font=\footnotesize}]
	 \def\lys{0.42}
	 \node at (0,0*\lys)[colPNPH,inner sep=4pt,label=0:{para-\NP-hard}]{};
	 \node at (0,-1*\lys)[colXP,inner sep=4pt,label=0:{XP}]{};
	 \node at (0,-2*\lys)[colFPT,inner sep=4pt,label=0:{FPT}]{};
	 \node at (0,-3*\lys)[colFPTPK,inner sep=4pt,label={[name=fptpklabel]0:{FPT \&\vphantom{polynomial kernel}}}]{};
	 \node[font=\footnotesize,anchor=base west] at ([yshift=-9.5pt]fptpklabel.base west) {polynomial kernel};
	\end{scope}

 \end{tikzpicture}
 \caption{Hasse diagram(s) on the parameterized complexity of our four problems
 (for each parameter, each problem has its own box:
 \Ri{} on top, \Si{} at the bottom; agent-stable to the left, unit-stable to the right).\protect\footnotemark
}
 \label{fig:results}
\end{figure*}
}

We consider two classical diversity indices from ecology.
\emph{Richness} ($\Ri)$ counts the number of distinct labels,
while the \emph{Simpson index} ($\Si$) also rewards a balanced label distribution.

Stability is defined through \emph{breaking pairs},
analogous to blocking pairs in classical matching theory.
An agent~$a$ and a unit~$u$ form a breaking pair
if swapping them into the assignment 
would improve the diversity for at least one of the two without worsening it for the other.
Depending on who would benefit, we get three notions:
a pair is \emph{agent-breaking} if the agent strictly gains and the house does not lose,
\emph{unit-breaking} if the house strictly gains and the agent does not lose,
and \emph{\mutually{} breaking} if both strictly gain.
An assignment is \emph{$\Pi$-stable} (for~$\Pi\in\{\text{agent},\text{unit},\text{\mutually{}}\}$) if no $\Pi$-breaking pair exists.
In the decentralized reading above,
an agent-breaking pair is a move an agent requests and the managing authority grants,
whereas a unit-breaking pair is one the authority initiates and the agent does not refuse.

In \cref{fig:introex}(b),
the assignment~$\{\{a_1,u_1\},\{a_3,u_3\}\}$ is unit-stable but not agent-stable:
the pair~$\{a_2,u_1\}$ is agent-breaking,
because~$a_2$ would gain diversity (going from unassigned to a house) while~$H_1$'s diversity would not decrease
(swapping $a_1$'s magenta for $a_2$'s blue keeps the richness of $H_1$ at~$1$).
In \cref{fig:introex}(c),
the assignment~$\{\{a_2,u_1\},\{a_3,u_2\}\}$ is agent-stable but not unit-stable:
the pair~$\{a_3,u_3\}$ is unit-breaking,
because~$H_2$ would gain a new label type (magenta on top of yellow)
while~$a_3$'s diversity would not decrease
(each of~$H_1$ and~$H_2$ has richness~$2$ when~$a_3$ is assigned to it).

\paragraph{Our contributions.}
We introduce a model that combines ecological diversity indices, preferences induced by the composition of one's house, and local stability from matching theory.
For this model, we analyze algorithmic and complexity-theoretic properties for three notions of stability and $\Si$ or $\Ri$ as diversity indices.
We show that \mutually{} stable assignments always exist and can be found efficiently (\cref{sec:strongly}),
while agent-stable and unit-stable assignments need not exist.
We establish \NP-hardness for both existence problems and investigate their classical tractability boundaries (hardness in \cref{sec:nph}, tractability in \cref{sec:p}) and their parameterized complexity (\cref{sec:fpt}).
Our results, summarized in \cref{fig:results,fig:results:pNPh}, reveal largely identical tractability boundaries for both diversity indices, with notable exceptions.
\figOverview
Next to our results on \mutual{} stability, we highlight three directions that illustrate our model's structural and computational properties:
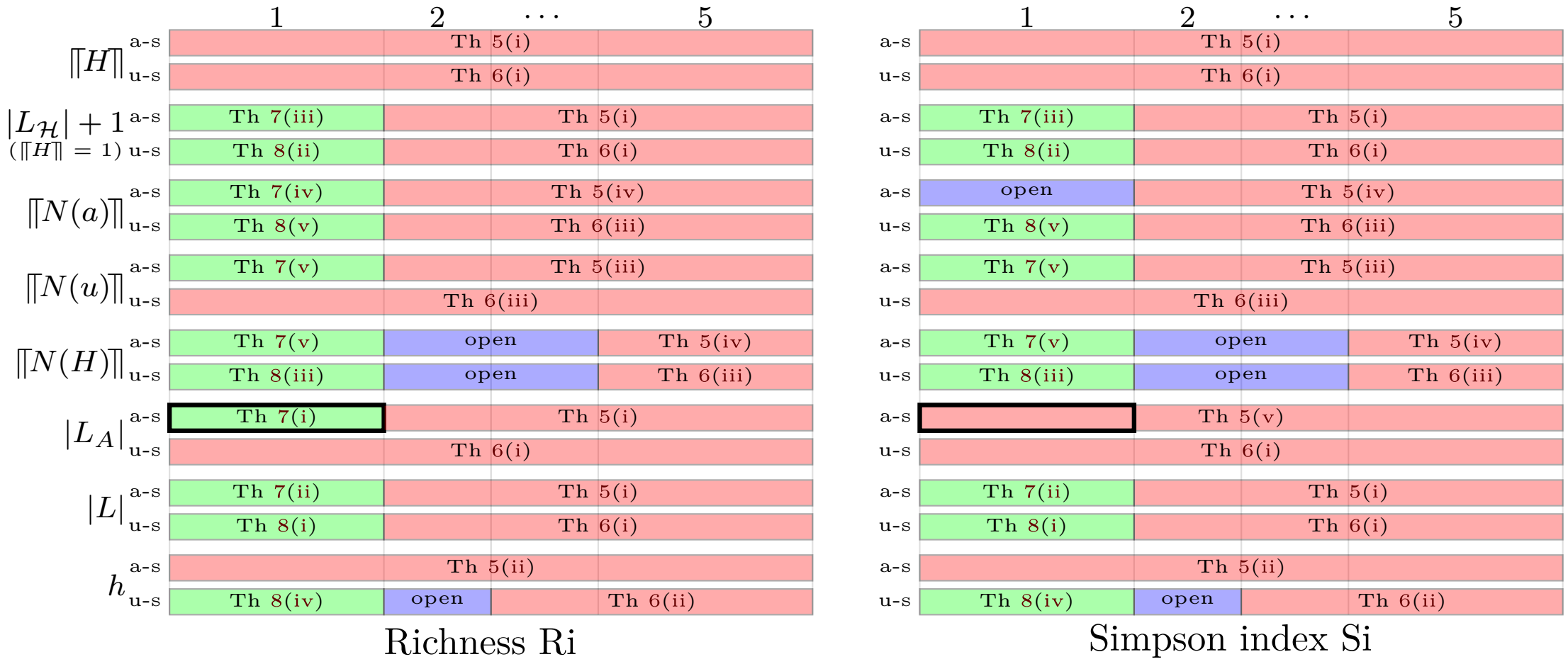
\begin{figure}[t]
 \centering
 \begin{tikzpicture}
	\def\xr{1}
	\def\xsh{2.0}
	\def\parx{-0.5*\xsh*\xr-0.4}%
	\def\yr{1}
	\def\ysh{0.7}
	\def\bh{0.24}
	\def\bsc{0.66}
	\def\vmax{5}
	
	\node (H)  at (\parx,-1*\ysh*\yr)[inner sep=0pt,label={[font=\footnotesize,yshift=-1pt, label distance=-4pt]180:{$\FigMax{H}$}}]{};
  \node (LH) at (\parx,-2*\ysh*\yr)[inner sep=0pt,label={[font=\footnotesize,yshift=-0pt, label distance=-4pt,align=center]180:{$\abs{\labelset_\Hset}+1$\\[-3pt] {\tiny ($\FigMax{H}=1)$}}}]{};
  \node (Na) at (\parx,-3*\ysh*\yr)[inner sep=0pt,label={[font=\footnotesize,yshift=-1pt, label distance=-4pt]180:{$\FigMax{N(a)}$}}]{};
	\node (Nb) at (\parx,-4*\ysh*\yr)[inner sep=0pt,label={[font=\footnotesize,yshift=-1pt, label distance=-4pt]180:{$\FigMax{N(u)}$}}]{};
	\node (NH) at (\parx,-5*\ysh*\yr)[inner sep=0pt,label={[font=\footnotesize,yshift=-1pt, label distance=-4pt]180:{$\FigMax{N(H)}$}}]{};
	\node (LA) at (\parx,-6*\ysh*\yr)[inner sep=0pt,label={[font=\footnotesize,yshift=0pt, label distance=-4pt]180:{$|L_A|$}}]{};
	\node (L)  at (\parx,-7*\ysh*\yr)[inner sep=0pt,label={[font=\footnotesize,yshift=0pt, label distance=-4pt]180:{$|L|$}}]{};
	\node (h)  at (\parx,-8*\ysh*\yr)[inner sep=0pt,label={[font=\footnotesize,yshift=0pt, label distance=-4pt]180:{$h$}}]{};
	
	\foreach \l in {H,LH,Na,Nb,NH,LA,L,h}{
		\node (\l as) at ($(\l)+(0,\bh*\bsc*\yr)$)[inner sep=0pt]{};
		\node (\l us) at ($(\l)+(0,-\bh*\bsc*\yr)$)[inner sep=0pt]{};
	}

  \foreach \x/\y in {R/0,S/3.5}{
    \foreach \n/\p/\z/\w in {
      1/1/-.5/0.5,
      2/2/0.5/{1/4},
      3/\cdots/{1.0}/{1/4},
      4//{1.0}/{1/4},
      5/5/{1.5}/0.5
    }{
      \node (\x\n l) at (\z*\xsh*\xr+\y*\xsh*\xr,-0.375*\yr)[inner sep=0]{};
      \node (\x\n)   at (\z*\xsh*\xr+\y*\xsh*\xr+\w*\xsh*\xr,-0.300*\yr)[inner sep=0,font=\footnotesize]{$\p$};
      \node (\x\n r) at (\z*\xsh*\xr+\y*\xsh*\xr+2*\w*\xsh*\xr,-0.375*\yr)[inner sep=0]{};
    }
	}
	
	\foreach \x in {R,S}{
		\foreach \y in {1,...,\vmax}{
			\draw[lightgray!50!white] ($(\x\y l|-Has)+(-0.0*\xsh*\xr,\bh/2*\yr)$) -- ($(\x\y l|-hus)+(-0.0*\xsh*\xr,-\bh/2*\yr)$);
			\ifnum\y=1
				\foreach \l in {H,LH,Na,Nb,NH,LA,L,h}{
					\node at ($(\x\y|-\l as)+(-0.5*\xsh*\xr,0*\yr)$)[anchor=east,inner sep=2pt]{\tiny a-s};
					\node at ($(\x\y|-\l us)+(-0.5*\xsh*\xr,0*\yr)$)[anchor=east,inner sep=2pt]{\tiny u-s};
				}
			\fi
			\ifnum\y=\vmax
				\draw[lightgray!50!white] ($(\x\y r|-Has)+(+0.0*\xsh*\xr,\bh/2*\yr)$) -- ($(\x\y r|-hus)+(+0.0*\xsh*\xr,-\bh/2*\yr)$);
			\fi
		}
	}
	
	\newcommand{\Obox}[5]{%
    \draw[fill=blue,opacity=0.33] ($(#1#4l|-#3#2)+(-0.0*\xsh*\xr,0.5*\bh*\yr)$) rectangle node(tmp)[inner sep=0pt]{}($(#1#5r|-#3#2)+(+0.0*\xsh*\xr,-0.5*\bh*\yr)$);
    \node at (tmp)[font=\tiny]{open};
	}
	
	\newcommand{\Pbox}[5]{%
		\draw[fill=green,opacity=0.33] ($(#11l|-#3#2)+(-0.0*\xsh*\xr,0.5*\bh*\yr)$) rectangle node(tmp)[inner sep=0pt]{}($(#1#4r|-#3#2)+(+0.0*\xsh*\xr,-0.5*\bh*\yr)$);
		\node at (tmp)[font=\tiny]{#5};
	}
	
	\newcommand{\NPbox}[5]{%
		\draw[fill=red,opacity=0.33] ($(#1#4l|-#3#2)+(-0.0*\xsh*\xr,0.5*\bh*\yr)$) rectangle node(tmp)[inner sep=0pt]{}($(#1\vmax r|-#3#2)+(+0.0*\xsh*\xr,-0.5*\bh*\yr)$);
		\node at (tmp)[font=\tiny]{#5};
	}
	
	\newcommand{\Hbox}[5]{%
		\draw[very thick] ($(#1#4l|-#3#2)+(-0.0*\xsh*\xr,0.5*\bh*\yr)$) rectangle node(tmp)[inner sep=0pt]{}($(#1#4r|-#3#2)+(+0.0*\xsh*\xr,-0.5*\bh*\yr)$);
		\node at (tmp)[font=\tiny]{\phantom{#5}};
	}
	
	\NPbox{R}{as}{H}{1}{\subCref{thm:AS:nph}{AS:nph:1unit2labs}}
	\NPbox{R}{us}{H}{1}{\subCref{thm:US:nph}{US:nph:1unit2labs}}

  \Pbox{R}{as}{LH}{1}{\subCref{thm:AS:p}{AS:p:lh}}
	\NPbox{R}{as}{LH}{2}{\subCref{thm:AS:nph}{AS:nph:1unit2labs}}
  \Pbox{R}{us}{LH}{1}{\subCref{thm:US:p}{US:p:lh}}
	\NPbox{R}{us}{LH}{2}{\subCref{thm:US:nph}{AS:nph:1unit2labs}}
	
  \Pbox{R}{as}{Na}{1}{\subCref{thm:AS:p}{AS:p:Na}}
	\NPbox{R}{as}{Na}{2}{\subCref{thm:AS:nph}{agent-nph-na:iii}}
  \Pbox{R}{us}{Na}{1}{\subCref{thm:US:p}{US:p:Na}}
	\NPbox{R}{us}{Na}{2}{\subCref{thm:US:nph}{US:nph:Nu1}}
	
	\Pbox{R}{as}{Nb}{1}{\subCref{thm:AS:p}{AS:p:Nu}}
	\NPbox{R}{as}{Nb}{2}{\subCref{thm:AS:nph}{agent-nph-na:ii}}
	\NPbox{R}{us}{Nb}{1}{\subCref{thm:US:nph}{US:nph:Nu1}}
	
	\Pbox{R}{as}{NH}{1}{\subCref{thm:AS:p}{AS:p:Nu}}
	\Obox{R}{as}{NH}{2}{4}
	\NPbox{R}{as}{NH}{5}{\subCref{thm:AS:nph}{agent-nph-na:iii}}
	\Pbox{R}{us}{NH}{1}{\subCref{thm:US:p}{US:p:Nh}}
	\Obox{R}{us}{NH}{2}{4}
	\NPbox{R}{us}{NH}{5}{\subCref{thm:US:nph}{US:nph:Nu1}}
	
	\Pbox{R}{as}{LA}{1}{\subCref{thm:AS:p}{AS:p:la}}
	\Hbox{R}{as}{LA}{1}{\subCref{thm:AS:p}{AS:p:la}}
	\NPbox{R}{as}{LA}{2}{\subCref{thm:AS:nph}{AS:nph:1unit2labs}}
	\NPbox{R}{us}{LA}{1}{\subCref{thm:US:nph}{US:nph:1unit2labs}}
	
	\Pbox{R}{as}{L}{1}{\subCref{thm:AS:p}{AS:p:l}}
	\NPbox{R}{as}{L}{2}{\subCref{thm:AS:nph}{AS:nph:1unit2labs}}
  \Pbox{R}{us}{L}{1}{\subCref{thm:US:p}{US:p:l}}
	\NPbox{R}{us}{L}{2}{\subCref{thm:US:nph}{US:nph:1unit2labs}}
	
	\NPbox{R}{as}{h}{1}{\subCref{thm:AS:nph}{AS:nph:1house}}
  \Pbox{R}{us}{h}{1}{\subCref{thm:US:p}{US:p:h}}
  \Obox{R}{us}{h}{2}{2}
	\NPbox{R}{us}{h}{3}{\subCref{thm:US:nph}{US:nph:3houses}}

	\NPbox{S}{as}{H}{1}{\subCref{thm:AS:nph}{AS:nph:1unit2labs}}
	\NPbox{S}{us}{H}{1}{\subCref{thm:US:nph}{US:nph:1unit2labs}}

  \Pbox{S}{as}{LH}{1}{\subCref{thm:AS:p}{AS:p:lh}}
	\NPbox{S}{as}{LH}{2}{\subCref{thm:AS:nph}{AS:nph:1unit2labs}}
  \Pbox{S}{us}{LH}{1}{\subCref{thm:US:p}{US:p:lh}}
	\NPbox{S}{us}{LH}{2}{\subCref{thm:US:nph}{US:nph:1unit2labs}}
	
	\Obox{S}{as}{Na}{1}{1}
	\NPbox{S}{as}{Na}{2}{\subCref{thm:AS:nph}{agent-nph-na:iii}}
  \Pbox{S}{us}{Na}{1}{\subCref{thm:US:p}{US:p:Na}}
	\NPbox{S}{us}{Na}{2}{\subCref{thm:US:nph}{US:nph:Nu1}}
	
	\Pbox{S}{as}{Nb}{1}{\subCref{thm:AS:p}{AS:p:Nu}}
	\NPbox{S}{as}{Nb}{2}{\subCref{thm:AS:nph}{agent-nph-na:ii}}
	\NPbox{S}{us}{Nb}{1}{\subCref{thm:US:nph}{US:nph:Nu1}}
	
	\Pbox{S}{as}{NH}{1}{\subCref{thm:AS:p}{AS:p:Nu}}
	\Obox{S}{as}{NH}{2}{4}
	\NPbox{S}{as}{NH}{5}{\subCref{thm:AS:nph}{agent-nph-na:iii}}
	\Pbox{S}{us}{NH}{1}{\subCref{thm:US:p}{US:p:Nh}}
	\Obox{S}{us}{NH}{2}{4}
	\NPbox{S}{us}{NH}{5}{\subCref{thm:US:nph}{US:nph:Nu1}}
	
	\NPbox{S}{as}{LA}{1}{\subCref{thm:AS:nph}{agent-nph-SiLa1}}
	\Hbox{S}{as}{LA}{1}{\subCref{thm:AS:nph}{agent-nph-SiLa1}}
	\NPbox{S}{us}{LA}{1}{\subCref{thm:US:nph}{US:nph:1unit2labs}}
	
	\Pbox{S}{as}{L}{1}{\subCref{thm:AS:p}{AS:p:l}}
	\NPbox{S}{as}{L}{2}{\subCref{thm:AS:nph}{AS:nph:1unit2labs}}
  \Pbox{S}{us}{L}{1}{\subCref{thm:US:p}{US:p:l}}
	\NPbox{S}{us}{L}{2}{\subCref{thm:US:nph}{US:nph:1unit2labs}}
	
	\NPbox{S}{as}{h}{1}{\subCref{thm:AS:nph}{AS:nph:1house}}
  \Pbox{S}{us}{h}{1}{\subCref{thm:US:p}{US:p:h}}
  \Obox{S}{us}{h}{2}{2}
	\NPbox{S}{us}{h}{3}{\subCref{thm:US:nph}{US:nph:3houses}}
	
	\node at ($(R2|-h)+(0.2*\xsh,-0.75*\ysh)$)[]{Richness \Ri};
	\node at ($(S2|-h)+(0.2*\xsh,-0.75*\ysh)$)[]{Simpson index \Si};
 \end{tikzpicture}
 \caption{Polynomial time (green) versus \NP-hard (red) borders for several parameters,
   left for \Ri, right for \Si,
   upper bar for agent-stable (a-s), lower bar for unit-stable (u-s).\protect\footnotemark[1]
 }
 \label{fig:results:pNPh}
\end{figure}

\emph{Agent-stability with identically labeled agents}.
This shows a difference in complexity caused by \Ri{} and \Si{}: tractability under \Ri{}, but \NP-hardness under \Si{}.
The hardness reduction exploits carefully tuned multiplicities of just two labels distinguishable only by $\Si$'s third decimal place.

\emph{Approving few units}. This is motivated by tenant allocation processes where applicants only approve a few units. Even if each approves one unit, the stability notions differ: a unit-stable assignment always exists while an agent-stable one need not; deciding its existence is tractable under \Ri{}.

\emph{Fixed-parameter tractability.}
We emphasize the number of units~$m$ as a parameter and, particularly, the structural obstacles to obtaining exponential-size kernels.

Proofs deferred to the appendix are denoted by \appsymb{}.

\footnotetext{
For a definition of the parameters see~\cref{sec:preliminaries}.
Throughout this work, we write $\FigMax{x}$ and $\FigMax{N(x)}$ for $\max_x |x|$ and $\max_x |N(x)|$ for all $x$ in its domain, which becomes clear from the notation; e.g., $\FigMax{H}$ and $\FigMax{N(H)}$ is for all $H \in \Hset$.
}

\subsection{Related work}
Structurally, our model is a housing allocation problem with blocking pair-based stability;
in spirit, it is close to hedonic diversity games, as preferences are induced by the composition of one's house.
We review both strands, as well as work using diversity as an algorithmic objective.

\paragraph*{Stable matching and housing allocation.}
Stable matchings go back to \citet{GaleShapley62}; see \citet{Manlove13} for an overview.
Our model differs from the classical setting in two ways:
preferences are endogenous, derived from a diversity index rather than given as explicit lists,
and they exhibit externalities---assigning an agent to a house changes the diversity that every other agent in this house experiences.
Externalities in matching have been studied, e.g., through peer effects in social networks~\cite{BodineBaronEtAl11};
our externalities are structured, governed entirely by a diversity index on label vectors.
Diversity in stable matching has mainly been modeled through \emph{hard constraints}:
classified stable matching with type-specific quotas~\cite{Huang10},
school choice with diversity constraints and matching with regional quotas~\cite{AzizGSW19},
and stable matching with diversity constraints%
~\cite{ChenGH20};
see \citet{AzizBY22} for a survey on constrained matching markets.
Most closely related, \citet{KnopSchierreich23} study refugee housing where incumbents and newcomers both have preferences over their neighborhood's composition, with existence, hardness, and parameterized complexity results; their composition is a fixed graph neighborhood with dichotomous preferences,
while ours is the shared house evaluated by a diversity index.
In the quota-based line, \citet{BenabbouCHSZ18,BenabbouCHSZ20} and \citet{GrossHumbertBBM23} study assignment under ethnicity quotas and neighbourhood-based utilities, motivated by Singapore's public housing.
Recently, \citet{CsajiSun26} showed how to optimize institutional (e.g., diversity) objectives within the set of classically stable matchings.
In all these works, preferences are given explicitly, and diversity acts as a constraint or a secondary objective;
in our model, diversity is the sole source of preferences and thereby of stability.
On the parameterized side, our work extends a line of research on stable matchings with couples~\cite{MarxSchlotter11},
covering constraints~\cite{MnichSchlotter20},
structural graph parameters~\cite{BredereckHKN19},
incremental settings~\cite{BoehmerHN22mfcs},
multilayer approvals~\cite{BentertBHK23},
and quotas~\cite{BoehmerHN22teac}.

\paragraph*{Hedonic diversity games.}
In \emph{hedonic diversity games} (HDGs), introduced by \citet{BredereckEI19},
agents of two types form coalitions
and compare them by the fraction of agents of their own type.
Follow-up work covered further stability and preference notions~\cite{BoehmerE20,Darmann23}
and gave a complete parameterized complexity picture for more than two types~\cite{GanianHKSS23}.
In particular, \citet{BoehmerE20} show that individually stable outcomes always exist in the two-type model, whereas in our setting agent- and unit-stable assignments may fail to exist (\cref{fig:introex}).
A key difference is capacity: an HDG coalition can grow without bound, whereas each house has a fixed set of single-occupancy units.
Two lines of work bring HDGs closer to matching:
the stable roommate problem with diversity preferences~\cite{BoehmerE20roommates},
where the coalitions are rooms of fixed size,
and its popularity variant~\cite{GeItoh24}.
Our model takes a further step towards two-sided matching:
agents are assigned to units inside houses rather than partitioned freely;
the composition of a house is a \emph{label vector} evaluated by a diversity index,
which permits any number of types and captures both richness and balancedness;
and stability is defined through blocking \emph{pairs} of agents and units,
so that, unlike in hedonic games, the houses form preferences, too.
Relatedly, Schelling games~\cite{ElkindGISV21,AgarwalEGV20} model residential segregation of homophilic agents on graphs;
our agents can be seen as their diversity-seeking counterparts.

\paragraph*{Diversity as an objective.}
The diversity indices, Richness and the Simpson index, originate in ecology,
where they are widely used to measure the heterogeneity of a community \cite{Simpson1949}.
\citet{boehm2025maximizing} use the same ecological diversity indices
in multiwinner elections with labeled candidates---a one-sided selection problem
where a diverse committee is chosen subject to score constraints,
without stability requirements.
In the \emph{diverse solutions} framework of \citet{BFJMOPR20},
studied also for matchings~\cite{FominEtAl24diverse},
one instead seeks several solutions to a combinatorial problem that are pairwise far apart;
we measure diversity \emph{within} a single assignment.
\section{Preliminaries and Our Model}
\label{sec:preliminaries}

We use basic notation from graph theory (cf.~\cite{Diestel}) and parameterized algorithms (cf.~\cite{bluebook}).
Let~$G=(V,E)$ with~$V=A\uplus B$ be a bipartite graph.
By~$N(v)=\{w\in V: \{v,w\}\in E\}$ we denote all neighbors of~$v$ in~$G$.
In the following, let $\bcks[t]$ be the set $\brcs{1,\dots,t}$ and $\bcksz[t]$ be the set $\brcs{0,\dots,t}$ for any positive integer $t$.

\paragraph{The housing graph.}
A \emph{housing graph}
$\HGlong$ consists of a bipartite graph $G$, a set of houses $\Hset$, and a labeling $\labeling$.
The bipartite graph $G = (V = \agents \uplus \units, E)$ has two parts that correspond to the set of $n$ \emph{agents} $\agents$ and the set of $m$ \emph{units} $\units$,
where an edge $\{a, u\}$ indicates that $a$ and~$u$ \emph{approve} each other.
The \emph{houses} $\Hset = \{\house_1, \dots, \house_h\}$ partition the units, i.e., $\house_1 \uplus \dots \uplus \house_h = \units$; each unit $u$ is part of exactly one house.
For each $u \in \units$, define $\house(u) \in \Hset$ to be the house containing $u$.
For each $\house \in \Hset$, let $N(\house) = \bigcup_{u \in \house} N(u)$ be the set of agents that approve a unit in $\house$.
We also say that an agent $a$ approves $\house$ if $a \in N(\house)$.

Let $\labelset$ be a set of \emph{labels}.
Each agent is assigned one label from $\labelset$ and each house a multi-subset of $\labelset$.
We interpret the multisets as \emph{label vectors}:
A \emph{labeling} $\labeling$ consists of
a \emph{house labeling} $\labeling_\Hset = (\labelvec[\house])_{\house \in \Hset}$ with a label vector $\labelvec[\house] \in \Nzero^{\labelset}$ for each $\house\in\Hset$,
and an \emph{agent labeling} $\labeling_\agents = (\labelvec[a])_{a \in \agents}$ with a label vector $\labelvec[a] \in \Nzero^{\labelset}$ with $||\labelvec[a]||_1=1$ for each $a \in \agents$.
Abusing notation, if each entry of a label vector $\labelvec$ has value at most one, we also write it in set notation, i.e.~$\labelvec\subseteq \labelset$.
For example, if $\labelset = \{\ell_1,\ell_2,\ell_3\}$ and $\labelvec=(1,0,1)$, we write $\labelvec=\{\ell_1,\ell_3\}$.
We denote by
$\labelset_\agents = \{\ell\in L: (\exists a\in A: \labelvec[a][\ell] = 1)\}$ and
$\labelset_\Hset = \{\ell\in L: (\exists \house\in \Hset: \labelvec[\house][\ell] \geq 1)\}$ the labels assigned to at least one agent and house, respectively.

\paragraph{Assignments.}

An \emph{assignment} $\assign \subseteq E$ is a matching:
no two edges in $\assign$ share an endpoint.
If $\{v, w\} \in \assign$, then we say $v$ is \emph{assigned} to $w$.
Denote by $\assign[v]$ the (at most one) vertex assigned to $v$
and by $\assign[\house] = \bigcup_{u \in \house} \assign[u]$ the set of agents assigned to a unit in $\house$.
We also say that agent $a$ is assigned to $\house$ if $a \in \assign[\house]$.
An assignment $\assign$ is \emph{agent-perfect}/\emph{unit-perfect}/\emph{perfect} if all agents/units/vertices are assigned.

The \emph{labels assigned} by $\assign$ to a house $\house \in \Hset$, 
to an agent $a \in \agents$,
and to a unit $u\in \units$,
are
\begin{align*}
	\labelass{\assign}{\house} ={}& \labelvec[\house] + \sum_{a \in \assign[\house]} \labelvec[a],
	\quad
  \labelass{\assign}{u} 
  ={} 
  \labelass{\assign}{\house(u)}, 
  \ \text{and}\\
	\labelass{\assign}{a} ={}& \begin{cases}
		\mathbf{0}\in \Nzero^\labelset & \text{if $a$ is not assigned to any unit},\\
		\labelass{\assign}{\house} & \text{else, where~$\pi(a)\in H$.}
	\end{cases}
\end{align*}

\paragraph{Diversity indices.}
A diversity index $D \colon \Nzero^\labelset \to \RR$ assigns each label vector a value,
subject to $D(\mathbf{0}) < D(\labelvec)$ for every non-zero $\labelvec$ (to ensure that each agent prefers to be assigned).
The diversity indices \emph{Richness} \Ri{} and \emph{Simpson index}\footnote{The Simpson index
is usually defined without negation, expressing the probability that two labels chosen independently and at random from the label multiset are the same. We added the negation so that a higher value indicates a higher diversity.} \Si{} are
\[ \Ri(\lambda)=|\supp(\lambda)| \in \set[0]{|L|}, \quad \text{and}\]
\[ \quad \Si(\lambda) = -\frac{\|\lambda\|_2^2}{\|\lambda\|_1^2} = - \sum_{\ell\in L} \lambda_\ell^2 \cdot \Big( \sum_{\ell\in L} \lambda_\ell\Big)^{-2} \in [-1,0). \]
where $\supp(\lambda)=\{\ell\in L: \lambda_\ell > 0\}$.
As a special case,
we define~$\Si(\mathbf{0})\ceq -2$.

For an assignment $\pi$,
the diversity of an agent $a \in A$, a house $\house \in \Hset$, and a unit $u \in \units$ is
$D(\labelass{\assign}{a})$,
$D(\labelass{\assign}{\house})$, and 
$D(\labelass{\assign}{\house(u)}$, respectively.
We also use the shorthand notation $D(\assign, a)$, $D(\assign, \house)$ and $D(\assign, u)$, respectively.

\paragraph{Stability.}
	Let $\assign$ be an assignment and $D$ a diversity index.
	Let $\{a, u\} \in E$ be an edge and let
 	\[
		\assign' = \{ \{a, u\} \} \cup \assign \setminus \{\{a, \assign(a)\}, \{\assign(u), u\}\}
 	\]
	be the assignment in which $a$ and $u$ are assigned to each other.
	We say that $\{a, u\}$ is 

  \noindent\emph{agent-breaking} if $D(\pi', a)\!\!>\!\!D(\pi, a)$ and $D(\pi', u)\!\!\ge\!\!D(\pi, u)$,

  \noindent\emph{unit-breaking} if $D(\pi', a)\!\!\ge\!\!D(\pi, a)$ and $D(\pi', u)\!\!>\!\!D(\pi, u)$,

  \noindent\emph{\mutually{} breaking} if $\{a,u\}$ is agent- and unit-breaking.

	For $\Pi \in \{\text{agent}, \text{unit}, \text{\mutually{}}\}$, an assignment $\pi$ is 
	\emph{$\Pi$-stable} if it contains no $\Pi$-breaking~pair.

\paragraph{Problem definition.}
For a diversity index~$D$ and for $\Pi \in \{\text{agent}, \text{unit}, \text{\mutually{}}\}$, 
we define:
\decprob{$D$-\prob{$\Pi$-Stable Assignment}}{stabassign}
{A housing graph~${\HGlong}$.}
{Is there a $\Pi$-stable assignment $\assign$ under diversity index $D$?}

\section{\Mutual{} Stability}
\label{sec:strongly}
\appendixsection{sec:strongly}

While housing graphs may not admit agent- or unit-stable assignments,
we show that every housing graph admits a \mutually{} stable assignment for any diversity index,
and
such an assignment can be found in polynomial time if $D \in \{\Ri, \Si\}$.

\begin{restatable}{theorem}{exStronglyStable}
  \label{prop:ex-strongly-stable}
  For every diversity index $D$, every housing graph admits a \mutually{} stable assignment.
\end{restatable}
\begin{proof}
  Given a housing graph $\HGlong$ and a diversity index $D$, we proceed as follows.
  First, initialize $G_0 \coloneqq G$ and $\Hset_0 \coloneqq \Hset$, then do the following for each $i = 0, \dots, h-1$.
  Find an assignment $\assign_i$ that maximizes $\max_{\house \in \Hset_i} D(\assign_i, \house)$.
  Let $\house_i$ be a house with the highest diversity and assume without loss of generality that $\assign_i$ only contains units in $\house_i$ (i.e.~$\forall e\in \assign_i: e\cap H_i = 1$).
  Set $\Hset_{i+1} \coloneqq \Hset_i \setminus \brcs{H_i}$ and
  $G_{i+1} \coloneqq G_i - (H_i \cup \assign_i(H_i))$.

  Then $\assign^* \coloneqq \assign_0 \cup \dots \cup \assign_{h-1}$ is \mutually{} stable:
	Let $0 \le i \le j \le h-1$.
  Then
	\(
		D(\assign^*, \house_i) = D(\assign_i, \house_i) \ge D(\assign_j, \house_j) = D(\assign^*, \house_j).
	\)
	Thus, if $a \in \agents$ is assigned in $\assign_i$, then $a$ forms no breaking pair with any~$u \in \house_j$.
  Further, $u \in \house_i$ forms no breaking pair with any $a$ assigned in $\assign_{j}$;
  otherwise
  the assignment $\assign_i$ would not have maximized $\max_{\house \in \Hset_i} D(\assign_i, \house)$.
  Thus, there is no breaking pair.
\end{proof}

The algorithm for \cref{prop:ex-strongly-stable} is efficient whenever
one can quickly find an assignment $\assign$ maximizing $D(\assign, \house)$ for a given house $\house$.
For \Ri{}, this problem breaks down to computing a maximum-cardinality matching.

\begin{restatable}[\appref{lem:ri-max}]{lemma}{rimax}
	\label{lem:ri-max}
  One can compute an assignment $\assign$ maximizing $\Ri(\assign, \house)$ in polynomial time.
\end{restatable}
\appendixproof{lem:ri-max}{\rimax*
\begin{proof}
  For $\ell \in \labelset$, define $A^\ell \subseteq A$ to be the set of agents with label $\ell$ in $G$.
  Let $\labelset' \coloneqq \labelset \setminus \supp(\labelvec[\house])$ be the set of labels not carried by $\house$.
  We compute the graph $G^*$ from $G$ by merging all agents in $A^\ell$ into one vertex, and deleting the remaining agents,
  i.e., $G^* \coloneqq (\labelset' \uplus U, \bigcup_{\ell \in \labelset} \{ \{\ell, u\} : u \in N_{G}(A^\ell) \})$.

  We claim that $G^*$ contains a matching $M$ of size $k$ if and only if
  $\HG$ admits an assignment $\assign$ with $\Ri(\assign, \house) = \labelvec[\house]+k$.

  Suppose first that $M$ is a matching of size $k$ in $G^*$.
  For each edge $\{\ell, u\} \in M$, let $a^\ell \in A^\ell$ be an agent with $u \in N_{G}(a^\ell)$; note that such an agent exists by construction of $G^*$.
  Then $\assign \coloneqq \{ \{a^\ell, u\} : \{\ell, u\} \in M \}$ is a valid assignment.
  Since each agent assigned in $\assign$ carries a unique label that does not appear in $\labelvec[\house]$, we have
  \[
    \Ri(\assign, \house) = |\supp(\labelvec[\house])| + |\assign| = |\supp(\labelvec[\house])| + k.
  \]

  For the other direction, suppose that there is an assignment $\assign$ with $\Ri(\assign, \house) = \labelvec[\house] + k$.
  Let $\labelset_{\assign} \coloneqq \{ \ell \in \labelset : \assign[\house] \cap A^\ell \ne \emptyset \}$ be the set of labels carried by the assigned agents,
  and let $\labelset'_{\assign} \coloneqq \labelset_{\assign} \cap \labelset'$.
  By definition of $\Ri$, we have
  \(
    \big| \supp(\sum_{a \in \assign(\house)} \labelvec[a]) \setminus \supp(\labelvec[\house]) \big| = \left| \labelset'_{\assign} \right| = k.
  \)
  Note that we can assume that $\assign(\house)$ contains exactly one agent $a^\ell \in A^\ell$ for each $\ell \in \labelset'_{\assign}$; any further agent does not increase $\Ri(\assign, \house)$.
  Then, $M \coloneqq \{ \{a^\ell, \assign(a^\ell)\} : \ell \in \labelset'_{\assign} \}$ is a matching in $G^*$ of size $|\labelset'_{\assign}| = k$.

  Therefore, to compute a $\Ri$-maximizing assignment for $\HG$, it suffices to find a maximum-cardinality matching $M^*$ in $G^*$, which can be done in $|E|^{1+o(1)}$ time \cite{chen2025flow}.
  Computing $G^*$ and an assignment $\assign$ from $M^*$ requires $O(|A| + |H| + |E|)$ time; resulting in the overall running time.
\end{proof}
}

To compute an assignment $\assign$ maximizing $\Si(\assign,\house)$,
we first guess the number of agents assigned to $\house$, and then reduce to min-cost flow. 
For this, we encode the quadratic Simpson index into the linearly growing cost function,
making sure that we obtain an integer solution in the min-cost flow instance.

Given a directed graph $G = (V, E)$ with capacities $\uu \in \Nzero^E$ and costs $\cc \in \ZZ^E$, two vertices $s, t \in V$, and $\delta \in \ZZ$,  
a flow routing demand $\delta$ is a vector $\ff \in \Nzero^E$
satisfying
$\ff \le \uu$
and
$\sum_{(u,v) \in E} \ff_{(u,v)} - \sum_{(v,u) \in E} \ff_{(v,u)} = d_v$ for $v \in V$,
where $d_v$ is $-\delta$~if~$v=s$, $\delta$~if~$v=t$, and $0$~else.
It is min-cost if $\cc^\top\ff$ is the smallest among all flows routing demand $\delta$.

\begin{lemma}%
  \label{lem:si-max}
  One can compute an assignment $\assign$ maximizing $\Si(\assign, \house)$ in polynomial time.
\end{lemma}

\begin{proof}
  Let $\HGlong$ be a housing graph with $\Hset = \{H\}$.
	For each $\ell \in \labelset$, let $A^\ell \coloneqq \{ a^\ell_1, \dots, a^\ell_{n_\ell}\}$ be the agents with label $\ell$.
  We build a directed graph $G' = (V', E')$, capacities $\uu$, and costs $\cc$,
  where $G'$ contains all vertices in $V$ plus $s$ and $t$ and, for each $\ell \in \labelset$, vertices $s^\ell$, $w^\ell$, and $v_1^\ell, \dots, v_{n_\ell}^\ell$.
  Moreover, $G'$ contains all edges from $E$, directed from $\agents$ to $\units$,
  edges from $s$ to each $s^\ell$ and from each $u \in \units$ to $t$,
  and for each $\ell \in \labelset$ and each $i \in \bcks[n_\ell]$, the path $(s^\ell, v_i^\ell, w^\ell, a_i^\ell)$.
  The cost of $(s^\ell, v_i^\ell)$ is 
	\(
		\big(2\lambda_\ell^H + 2i-1\big);
	\)
	all other edges have cost~$0$.
  Edges $(s, s^\ell)$ have capacity $n_\ell$;
	all other edges have capacity~$1$.

  Let $\delta \in \bcksz[n]$ be such that there is a min-cost flow~$\ff$ routing demand~$\delta$.
  We claim that
  $\pi \coloneqq \{ \{a, u\} \in E : \ff_{(a,u)} = 1 \}$
  is an assignment for $\HG$ with $|\assign(H)| = \delta$
	with the greatest $\Si(\lambda(\assign, H))$ among all cardinality-$\delta$ assignments.
  This is clear for $\delta=0$, so we focus on the case $\delta>0$.
  For each $\ell \in \labelset$, let $j_\ell \coloneqq \ff_{(s, s^\ell)}$.
  Then we can assume that $\ff$ sends flow only along the first $j_\ell$ edges $(s^\ell, v^\ell_i)$, otherwise $\ff$ is not min-cost.
  The cost of the overall flow thus is
	\begin{equation}
		\label{eq:si-ctf}
		\cc^\top\ff = \sum_{\ell \in \labelset} \sum_{i = 1}^{n_\ell} \cc_{(s^\ell, v^\ell_i)}\ff_{(s^\ell, v^\ell_i)}
		= \sum_{\ell \in \labelset} \sum_{i=1}^{j_\ell} \big(2\lambda_\ell^H + 2i-1\big)
		= \sum_{\ell \in \labelset} \big(2j_\ell\lambda_\ell^H + j_\ell^2\big).
	\end{equation}
	By definition of $\pi$,
  the set $\pi(H)$ of assigned agents contains exactly $j_\ell$ agents with label $\ell$.
  Therefore, $\big\|\sum_{a \in \pi(H)} \labelvec[a]\big\|_1 = \sum_{\ell \in \labelset} j_\ell = \delta$.
	Thus, $\|\lambda(\pi, H)\|_2^2$ is equal to
	\begin{equation}
		\label{eq:si-2}
		\Big\| \labelvec[H] + \sum_{a \in \pi(H)} \labelvec[a] \Big\|_2^2
		= \sum_{\ell \in \labelset} \big(\labelvec[H][\ell] + j_\ell\big)^2
		= \sum_{\ell \in \labelset} \big((\labelvec[H][\ell])^2 + 2 j_\ell \labelvec[H][\ell] + j_\ell^2\big)
		= \|\labelvec[H]\|_2^2 + \cc^\top\ff.
	\end{equation}
  Since the flow routes a demand of $\delta$, we have
	\begin{align*}
		\|\lambda(\pi, H)\|_1
		= \Big\| \labelvec[H] + \sum_{a \in \pi(H)} \labelvec[a] \Big\|_1
		= \|\labelvec[H]\|_1 + \delta;
	\end{align*}
  therefore, $\Si$ only depends on the value of $\cc^\top\ff$, since
	\begin{align}
		\label{eq:flow-to-si}
		\Si(\lambda(\pi, H))
		&= -\frac{\|\lambda(\pi, H)\|_2^2}{\|\lambda(\pi, H)\|_1^2}
    = -\frac{\|\labelvec[H]\|_2^2 + \cc^\top\ff}{(\|\labelvec[H]\|_1 + \delta)^2}.
	\end{align}

  Indeed, suppose that $\assign^*$ with $|\assign^*(H)|=\delta$ has greater diversity.
  For each $\ell \in \labelset$, 
  let $j_\ell \coloneqq |\assign^*(H) \cap A^\ell|$
  and let $\varphi_\ell \colon \assign^*(H) \cap A^\ell \to \bcks[j_\ell]$ be a bijection.
  Define $\ff^*$ to send one unit of flow along the path
  $(s, s^\ell, v_{\varphi_\ell(a)}^\ell, w^\ell, a, \assign^*(a), t)$
  for each
  $a \in \assign^*(H) \cap A^\ell$.
  Then $\ff^*$ routes demand~$\delta$.
  By \eqref{eq:si-ctf}--\eqref{eq:si-2} and the definition of $\Si$, $\cc^\top\ff^* < \cc^\top\ff$, a contradiction.

  To compute an $\Si$-maximizing assignment, 
  first construct the axuiliary flow instance in $O(n+|H|+|E|)$ time.
  Then,
  compute for each $\delta \in \bcksz[n]$ a min-cost flow routing demand~$\delta$ (if it exists),
  and the corresponding assignment $\assign_\delta$.
  Return the assignment $\assign_\delta$ with greatest diversity.
\end{proof}

Using \cref{lem:ri-max,lem:si-max}, we obtain the following.

\begin{restatable}[\appref{cor:strongly-ri-si}]{corollary}{stronglyRiSi}
  \label{cor:strongly-ri-si}
  Given a housing graph $\HG$
  and a diversity index $D \in \{\Ri, \Si\}$,
  one can compute a \mutually{} stable assignment with respect to $D$ in polynomial time.
\end{restatable}
\appendixproof{cor:strongly-ri-si}{\stronglyRiSi*
\begin{proof}
  We use the algorithm in \cref{prop:ex-strongly-stable} to compute a \mutually{} stable assignment.
	For the running time,
  observe that we have $O(h^2)$ calls to the algorithm for computing a diversity-maximizing assignment for a house,
  which are computable in polynomial time for $D=\Ri$ (\cref{lem:ri-max}) and for $D = \Si$ (\cref{lem:si-max}).
  The remaining parts of the algorithm also run in polynomial time.
\end{proof}
}

\section{Intractability for Agent and Unit Stability}%
\label{sec:nph}
\appendixsection{sec:nph}

While the tractability borders for agent and unit stability mostly align,
the reductions to obtain the hardness results differ greatly.
This is mostly due to the fact that the units are contained in houses while agents are ``on their own'', so their roles cannot simply be flipped
to make a reduction for agent stability work for unit stability instead.\footnote{With the notable exception where each house has only one unit. Here, units are ``on their own'', too. Indeed, the reduction for \subcref{thm:AS:nph}{AS:nph:1unit2labs} is a slight modification of the one for \subcref{thm:US:nph}{US:nph:1unit2labs}.}

Due to space constraints, we will only present the reduction for the result that distinguishes $\Si$ from $\Ri$ (for which we will see the corresponding result in \subcref{thm:AS:p}{AS:p:la}).
\newcounter{asnphenum}
\begin{restatable}[\appref{thm:AS:nph}]{theorem}{ASnph}
\label{thm:AS:nph}
	For $D\in\brcs{\Ri, \Si}$, $D$-\prob{Agent-Stable Assignment} is \NP-hard, even if
	\begin{romanenumerate}
		\item $\maxH = 1$, $\abs{\labelset}=2$;%
      \label{item:AS:nph:1unit2labs}%
		\item $h=1$;
      \label{item:AS:nph:1house}
		\item $\maxNa = \maxNu = 2, \maxH = 5, \maxNH = 10$;%
      \label{item:agent-nph-na:ii}%
       \item $\maxNa = 2, \maxNu = \maxH = 3, \maxNH = 5$.%
       \label{item:agent-nph-na:iii}%
	\end{romanenumerate}
	\setcounter{asnphenum}{\value{enumi}}
	$\Si$-\prob{Agent-Stable Assignment} is \NP-hard, even if
  \begin{romanenumerate}
    \setcounter{enumi}{\value{asnphenum}}
    \item $\abs{L_A} = 1, \abs{L} = 2, \maxH = 4$.%
    \label{item:agent-nph-SiLa1}
  \end{romanenumerate}
\end{restatable}

\NewDocumentCommand{\addAgentN}{O{west} m m m m o o o o}{
	\node[anchor=#1](#2) at (#3) {#4};
	\draw (#2) -- (#5);
	\IfValueT{#6}{
		\draw (#2) -- (#6);
	}
	\IfValueT{#7}{
		\draw (#2) -- (#7);
	}
	\IfValueT{#8}{
		\draw (#2) -- (#8);
	}
	\IfValueT{#9}{
		\draw (#2) -- (#9);
	}
}
\NewDocumentCommand{\addAgentGrey}{O{west} m m m m}{
	\node[anchor=#1,gray](#2) at (#3) {#4};
	\draw[dotted,thick,gray] (#2) -- (#5);
}

\appendixproof{thm:AS:nph}
{
	\ASnph*
\begin{construction}[For \subcref{thm:AS:nph}{AS:nph:1unit2labs}, see~\cref{fig:NPh:1flat}]
\label{con:AS:nph:1unit2labs}
\begin{figure}[t!]
	\centering
	\begin{tikzpicture}%
		\node(u) at (3,1) {$3\times \{l_1\}$ (``$y$'')};
		\node(v) at (6,1) {$3\times: \{l_1\}$ (``$v$'')};
		\node(x) at (9,1) {$3\times: \{l_1\}$ (``$x$'')};
		\node(ar2) at (0,1) {…};
		\node(t) at (4,-3.5) {$3(\abs{V'}-k) - \abs{E'}\times \{l_2\}$};

		\node(b1) at (-1,-1.5) {$u_{e,y}$};
		\node(h1l) at (-1,-2) {$\brcs{l_1}$};
		\draw[draw=\houseColour,thick] ($(b1.north east-|b1.north west)+(-3pt,3pt)$) rectangle ($(h1l.south east-|h1l.south east)+(3pt,-3pt)$);

		\node(h2l) at (1,-2) {$\brcs{l_1}$};
		\node(b2) at (1,-1.5) {$u_{e,v}$};
		\draw[draw=\houseColour,thick] ($(b2.north east-|b2.north west)+(-3pt,3pt)$) rectangle ($(h2l.south east-|b2.south east)+(3pt,-3pt)$);

		\node(h3l) at (3,-2) {$\brcs{l_1}$};
		\node(b3) at (3,-1.5) {$u_{e', y}$};
		\draw[draw=\houseColour,thick] ($(b3.north east-|b3.north west)+(-3pt,3pt)$) rectangle ($(h3l.south east-|b3.south east)+(3pt,-3pt)$);

		\node(h4l) at (5,-2) {$\brcs{l_1}$};
		\node(b4) at (5,-1.5) {$u_{e',w}$};
		\draw[draw=\houseColour,thick] ($(b4.north east-|b4.north west)+(-3pt,3pt)$) rectangle ($(h4l.south east-|b4.south east)+(3pt,-3pt)$);

		\node(h5l) at (7,- 2) {$\brcs{l_1}$};
		\node(b5) at (7,-1.5) {$u_{e'', y}$};
		\draw[draw=\houseColour,thick] ($(b5.north east-|b5.north west)+(-3pt,3pt)$) rectangle ($(h5l.south east-|b5.south east)+(3pt,-3pt)$);

		\node(h6l) at (9,-2) {$\brcs{l_1}$};
		\node(b6) at (9,-1.5) {$u_{e'',x}$};
		\draw[draw=\houseColour,thick] ($(b6.north east-|b6.north west)+(-3pt,3pt)$) rectangle ($(h6l.south east-|b6.south east)+(3pt,-3pt)$);

		\node(r2) at (10.5,-1.5) {…};
		\node(r1) at (-2.5,-1.5) {…};

		\draw (u) -- (b1);
		\draw (u) -- (b3);
		\draw (u) -- (b5);
		\draw (v) -- (b2);
		\draw (v) -- (7,0.5);
		\draw (v) -- (7.5,0.5);
		\draw (x) -- (b6);
		\draw (x) -- (10,0.5);
		\draw (x) -- (10.5,0.5);
		\draw[lightgray] (t) -- (r1);
		\draw[lightgray] (t) -- (r2);
		\draw[lightgray] (t) -- (b1);
		\draw[lightgray] (t) -- (b2);
		\draw[lightgray] (t) -- (b3);
		\draw[lightgray] (t) -- (b4);
		\draw[lightgray] (t) -- (b5);
		\draw[lightgray] (t) -- (b6);

		\node(e) at (-1,-0.5) {``$e$'': $\{l_2\}$};
		\node(ed) at (4,-0.5) {``$e'$'': $\{l_2\}$};
		\node(edd) at (8,-0.5) {``$e''$'': $\{l_2\}$};
		\draw (e) -- (b1);
		\draw (e) -- (b2);
		\draw (ed) -- (b3);
		\draw (ed) -- (b4);
		\draw (edd) -- (b5);
		\draw (edd) -- (b6);
	\end{tikzpicture}
	\caption{Illustrative example for the reduction from \prob{Cubic Independent Set}, leading to $\abs{\house} = 1$ for each $\house\in\Hset$ and $\abs{\labelset} = 2$. Each house is represented by an orange rectangle. ``$n\times \brcs{x}$'' represents $n$ agents that all have the same label $x$ and approve the same units.}
	\label{fig:NPh:1flat}
\end{figure}
	Let $(G'=(V',E'), k)$ be an instance of \prob{Independent Set in Cubic Graphs}, where $G'$ is a cubic graph (i.e.~each vertex is of degree exactly three) and $1\leq k\leq \abs{V'}$ is an integer.
	First, note the following: In a cubic graph, we have $\abs{E'}=\frac{3\abs{V'}}{2}$ edges overall and $V^*$ is an independent set of size $k$ if and only if $3k$ edges have one endpoint and all other edges have no endpoint in $V^*$. Thus, there can be no independent set of size~$k$ if $\abs{E'}= \frac{3\abs{V'}}{2} < 3k \iff \frac{\abs{V'}}{2} < k$.
	Therefore, we assume $k \leq \frac{\abs{V'}}{2}$ in the following.

	We construct a housing graph $\HG$ as follows.
	We set the label set to $L=\brcs{l_1, l_2}$ and the agent set to $A=A_V\cup A_E\cup A_R$,
	where $A_V=\bigcup_{v \in V'} A_v$ with $A_v= \{a_v^{(1)},a_v^{(2)},a_v^{(3)}\}$ is the set of \emph{vertex agents} in which each agent has the label $l_1$ (i.e.~$\forall a\in A_V: \labelvec[a]=(1,0)$),
	$A_E = \brcs{a_e: e\in E'}$ is the set of \emph{edge agents} in which each agent has the label $l_2$ (i.e.~$\forall a\in A_E: \labelvec[a]=(0,1)$),
	and $A_R=\brcs{a_i: i\in\bcks[3(\abs{V'}-k)-\abs{E'}]}$ is the set of \emph{indifferent agents} in which each agent has the label $l_2$ (i.e.~$\forall a\in A_R: \labelvec[a]=(0,1)$; note that the number of indifferent agents is nonnegative, as $3(\abs{V'}-k)-\abs{E'} = 3(\frac{\abs{V'}}{2}-k) \geq 0$).
	In addition, we add, for each edge $e=\brcs{y,v}\in E'$, the houses $\house_{e,y}=\brcs{u_{e,y}}$ and $\house_{e,v}=\brcs{u_{e,v}}$.
	For each house $\house\in\Hset$, we set $\labelvec[\house]=(1,0)$.
	Thus, there are $3\abs{V'}$ houses and as many units overall.
	A unit $u_{e,x}$ is adjacent to all agents from $A_R$ (i.e.~all indifferent agents), to edge agent $a_e\in A_E$, and to vertex agents $a_x^{(1)},a_x^{(2)},a_x^{(3)}\in A_V$.
\end{construction}

\begin{proof}[Proof of \subcref{thm:AS:nph}{AS:nph:1unit2labs}]
	We reduce from the \NP-hard~\cite{Fleischner_2010} \prob{Cubic Independent Set} problem
	and obtain a housing graph $\HG$ from an instance $(G'=(V',E'), k)$ of \prob{Independent Set in Cubic Graphs} using \cref{con:AS:nph:1unit2labs},
	which can clearly be computed in polynomial time.
	Note that each house has only one unit and that there are two labels overall.
	It remains to prove that $(G'=(V',E'), k)$ has an independent set of size at least $k$ if and only if there is an agent-stable assignment $\pi$ for $\HG$.

	\RD{} Let $V^{**}$ be an independent set of size at least $k$.
	We consider $V^*\subseteq V^{**}$ of size exactly $k$, which is clearly an independent set as well.
	For each $v\in V^*$, we assign each of the vertex agents in $A_v$ arbitrarily to one of the three units in $\brcs{u_{e, v}: v\in e}$ so that no two agents share a unit.
	After this, for each $e=\brcs{y,v}\in E'$, at most one unit from $\brcs{u_{e,y}, u_{e,v}}$ is already assigned to an agent due to $V^*$ being an independent set.
	Thus, we can and do assign each edge agent $a_e$ to a currently unassigned unit from $\brcs{u_{e,y}, u_{e,v}}$.
	After this, $\abs{E'} + 3k $ of the $3\abs{V'}$ units overall are assigned to agents,
	leaving $3(\abs{V'}-k)-\abs{E'}$ units unassigned.
	We assign the $3(\abs{V'}-k)-\abs{E'}$ indifferent agents from $A_R$ arbitrarily to these units so that no two agents share a unit.
	After this, each unit is assigned to exactly one agent, and we have an agent-stable assignment $\assign$:
	An agent assigned to a unit cannot improve by getting a different unit, as each house has one unit and the same house labeling.
	The unassigned agents are exactly the vertex agents from $\bigcup_{x \notin V^*} A_x \subseteq A_V$.
	Suppose towards a contradiction that there is an agent-breaking pair $\brcs{a, u}$ with an unassigned vertex agent $a\in A_V$.
	Let $\assign' = \{ \brcs{a,u} \} \cup \assign \setminus \{\{\assign(u), u\}\}$.
	Note that $\assign(u)\in A_E\cup A_R$.
	Thus, $\Ri(\assign, \house(u)) = \Ri((1,1)) = 2 > \Ri(\assign', \house(u)) = \Ri((2,0)) = 1$ and $\Si(\assign, \house(u)) = \Si((1,1)) = -\frac{1}{2} > \Si(\assign', \house(u)) = \Si((2,0)) = -1$, and hence $\brcs{a, u}$ is not agent-breaking, a contradiction.

	\LD{}
	Let $\assign$ be an agent-stable assignment.
	Then all agents from $A_V\cup A_E$ are assigned to a unit,
	as each of them has the label $l_2$ not present in any house, in contrast to the agents from $A_V$, and because having an agent with label $l_2$ is better than having an agent with $l_1$ for each house, as $\Ri((1,1)) = 2 > \Ri((2,0))=1$ and $\Si((1,1)) = -\frac{1}{2} > \Si((2,0)) = -1$.
	Hence, $3\abs{V'} - \abs{E'} - (3(\abs{V'}-k) - \abs{E'})=3k$ unassigned units remain overall for the vertex agents from $A_V$ and at most one unassigned unit from $\brcs{u_{e,y}, u_{e,v}}$ for each edge $e=\brcs{y,v}\in E'$.
	Each of these units is assigned to a vertex agent from $A_V$ in $\assign$, as
	$\Ri((1,0))=\Ri((2,0)) = 1$, $\Si((1,0))=\Si((2,0))=-1$ (i.e.~the diversity of a house with labeling $l_1$ does not decrease when assigning its unit to a vertex agent from $A_V$, each of which has label $l_1$) and as each agent prefers to be assigned to a unit over being unassigned.
	If, for some vertex $v\in V'$, at least one of the three agents in $A_v$ approving all three units $\brcs{a_{e,v}: v\in e}$
	gets a unit, each of these three agents gets a unit:
	Assume towards a contradiction that there is a $v\in V'$ with $a,a'\in A_v$, $a$ assigned to a unit $u$, and $a'$ unassigned in $\assign$.
	Let $\assign' = \{ \brcs{a', u} \} \cup \assign \setminus \{\{a,u\}\}$.
	Then it holds that $\labelass{\assign}{\house(u)} = \labelass{\assign'}{\house(u)}$ and hence $\Ri(\assign, \house(u))=\Ri(\assign', \house(u)) = \Ri((2,0)) = 1$, $\Si(\assign, \house(u))=\Si(\assign', \house(u)) = \Si((2,0)) = -1$.
	Thus, $\brcs{a', u}$ is agent-breaking in $\assign$, a contradiction to $\assign$ being agent-stable.
	Therefore, there are exactly $k$ vertices so that, for each vertex $x$ of these vertices, all three vertex agents from $A_x$ get different units and hence, for each edge $e$ of the three edges with $x\in e$, $u_{e,x}$ is assigned to one agent from $A_x$.
	As, additionally, at most one unit per edge $e=\brcs{v,w}$ of the two units $u_{e,v}$ and $u_{e,w}$ representing the edge is given to an agent in $A_V$ (as each agent from $A_E$ gets a unit),
	these $k$ vertices $\brcs{v\in V': \text{all } a\in A_v \text{ are assigned to a unit in }\pi}$ form an independent set in $G'$.
\end{proof}

\begin{construction}[For \subcref{thm:AS:nph}{AS:nph:1house}, see~\cref{fig:NPh:1house}]
\label{con:AS:nph:1house}
\begin{figure}
\centering
\begin{tikzpicture}%
	\node(u) at (3,1) {$3\times \{l\}$ (``$y$'')};
	\node(v) at (6,1) {$3\times: \{l\}$ (``$v$'')};
	\node(x) at (9,1) {$3\times: \{l\}$ (``$x$'')};
	\node(ar2) at (0,1) {…};
	\node(t) at (4,-3.5) {$3(\abs{V'}-k) - \abs{E'}$ agents, each with a distinct label};
	\node(b1) at (-1,-1.5) {$u_{e,y}$};
	\node(b2) at (1,-1.5) {$u_{e,v}$};
	\node(b3) at (3,-1.5) {$u_{e', y}$};
	\node(ll) at (4,-2) {$\brcs{9\abs{V'}^2\times l^*}$};
	\node(b4) at (5,-1.5) {$u_{e',w}$};
	\node(b5) at (7,-1.5) {$u_{e'', y}$};
	\node(b6) at (9,-1.5) {$u_{e'',x}$};
	\node(r2) at (10.5,-1.5) {…};
	\node(r1) at (-2.5,-1.5) {…};

	\draw (u) -- (b1);
	\draw (u) -- (b3);
	\draw (u) -- (b5);
	\draw (v) -- (b2);
	\draw (v) -- (7,0.5);
	\draw (v) -- (7.5,0.5);
	\draw (x) -- (b6);
	\draw (x) -- (10,0.5);
	\draw (x) -- (10.5,0.5);
	\draw[lightgray] (t) -- (r1);
	\draw[lightgray] (t) -- (r2);
	\draw[lightgray] (t) -- (b1);
	\draw[lightgray] (t) -- (b2);
	\draw[lightgray] (t) -- (b3);
	\draw[lightgray] (t) -- (b4);
	\draw[lightgray] (t) -- (b5);
	\draw[lightgray] (t) -- (b6);

	\node(e) at (-1,-0.5) {``$e$'': $\{l'_e\}$};
	\node(ed) at (4,-0.5) {``$e'$'': $\{l'_{e'}\}$};
	\node(edd) at (8,-0.5) {``$e''$'': $\{l'_{e''}\}$};
	\draw (e) -- (b1);
	\draw (e) -- (b2);
	\draw (ed) -- (b3);
	\draw (ed) -- (b4);
	\draw (edd) -- (b5);
	\draw (edd) -- (b6);
	\draw[draw=\houseColour,thick] ($(r1.north east-|r1.north west)+(-3pt,3pt)$) rectangle ($(ll.south-|r2.south east)+(3pt,-3pt)$);
\end{tikzpicture}
\caption{Illustrative example for the reduction from \NP-hard~\cite{Fleischner_2010} \prob{Independent Set in Cubic Graphs}, leading to only one house, which is represented by an orange rectangle. ``$n\times \brcs{x}$'' represents $n$ agents that all have the same label $x$ and approve the same units.}
\label{fig:NPh:1house}
\end{figure}
The construction is very similar to \cref{con:AS:nph:1unit2labs}:
There are the same $3\abs{V'}$ units, but all of them are now part of the same house $\house$
which has a label $l^*$ $9\abs{V'}^2$ times.
There is the same agent set, and each agent is adjacent to the same units as in \cref{con:AS:nph:1unit2labs}, but the labeling differs:
Each edge agent $a_e\in A_E$ now has a distinct label $l'_e$, each indifferent agent $a_i\in A_R$ a distinct label $l_i$, while each vertex agent $a_v\in A_V$ has label $l$.
Thus, we set the label set to $L=\brcs{l_i: i\in\bcks[3(\abs{V'}-k)-\abs{E'}]}\cup \brcs{l'_e: e\in E'}\cup \brcs{l,l^*}$.
\end{construction}
In the proof of \subcref{thm:AS:nph}{AS:nph:1house}, and later in the proof of \subcref{thm:US:nph}{US:nph:3houses}, we will exploit the following about our diversity indices:
\begin{lemma}
\label{lem:UniqLabIncrDiv}
	For both $\Ri$ and $\Si$, adding a label that is currently not present increases the diversity:
	Let $\labelvec \in \Nzero^\labelset$ with $\labelvec[][l] = 0$ for an $l\in \labelset$ and $\Vert \labelvec[][] \Vert_1\geq 1$, and $\labelvec[*][] \in \Nzero^\labelset$ with $\labelvec[*][l] = 1$ and $\forall l'\in\labelset\setminus\{l\}: \labelvec[*][l'] = \labelvec[][l']$.
	Then $D(\labelvec[*][])>D(\labelvec[][])$ for $D\in\{\Ri, \Si\}$.
\end{lemma}

\begin{proof}
	Clearly, $\Ri(\labelvec[*][]) = \Ri(\labelvec[][])+1$. For $\Si$, let $y=\Vert \labelvec[][] \Vert_1$ and $x=\Vert \labelvec[][] \Vert_2^2$.
	Then
  \[
    \Si(\labelvec[*][])=-\frac{x+1}{(y+1)^2}>\Si(\labelvec[][])=-\frac{x}{y^2},
  \]
  as $-\frac{x+1}{(y+1)^2}>-\frac{x}{y^2} \iff xy^2+y^2 < xy^2+2yx+x \iff 0 < 2yx+x-y^2$, which holds due to $x\geq y$.
\end{proof}

\begin{proof}[Proof of \subcref{thm:AS:nph}{AS:nph:1house}]
We reduce from the \NP-hard~\cite{Fleischner_2010} problem \prob{Independent Set in Cubic Graphs}
and obtain a housing graph $\HG$ from an instance $(G'=(V',E'), k)$ of \prob{Independent Set in Cubic Graphs} using \cref{con:AS:nph:1house},
which can clearly be computed in polynomial time.
It remains to prove that $(G'=(V',E'), k)$ has an independent set of size at least $k$ if and only if there is an agent-stable assignment $\pi$ for $\HG$.
Note that, as each unit is part of the same house $\house$, it holds for every assignment $\assign$ and each agent $a$ assigned to a unit that $\labelass{\assign}{H} =  \labelass{\assign}{a}$.

\RD{} Let $V^{**}$ be an independent set of size at least $k$.
We consider $V^*\subseteq V^{**}$ of size exactly $k$, which is clearly an independent set as well.
For each $v\in V^*$, we assign each of the vertex agents in $A_v$ arbitrarily to one of the three units in $\brcs{u_{e, v}: v\in e}$ so that no two agents share a unit.
After this, for each $e=\brcs{y,v}\in E'$, at most one unit from $\brcs{u_{e,y}, u_{e,v}}$ is already assigned to an agent due to $V^*$ being an independent set.
Thus, we can and do assign each edge agent $a_e$ to a currently unassigned unit from $\brcs{u_{e,y}, u_{e,v}}$.
After this, $\abs{E'} + 3k$ of the $3\abs{V'}$ units overall are assigned to agents,
leaving $3(\abs{V'}-k)-\abs{E'}$ units unassigned.
We assign the $3(\abs{V'}-k)-\abs{E'}$ indifferent agents from $A_R$ arbitrarily to these units so that no two agents share a unit.
After this, each unit is assigned to exactly one agent, and we have an agent-stable assignment $\assign$:

An agent assigned to a unit cannot improve by getting a different unit:
Suppose towards a contradiction that there is an agent-breaking $\{a, u\}$ with $a$ assigned to a unit in $\assign$.
Let $\assign' = \{ \{a, u\} \} \cup \assign \setminus \{\{\assign(u), u\}, \{a, \assign(a)\}\}$ and
$l'$ the label of agent $\assign(u)$, i.e.~the label whose frequency is decreased by one.
The label vectors $\labelass{\assign}{H}$ and $\labelass{\assign'}{H}$ only differ in entry $l'$:
$\labelass{\assign}{H}_{l'} = \labelass{\assign'}{H}_{l'}+1$.
Thus, $\Ri(\assign,H) - \Ri(\assign',H) = \Ri(\assign,a) - \Ri(\assign',a) \geq 0$ and hence $\brcs{a, u}$ is not agent-breaking when using $\Ri$, a contradiction.
For $\Si$, if $\assign(u)\in A_E\cup A_R$ and hence a distinct label is removed in $\assign'$ compared to $\assign$, $\Si(\assign,H) > \Si(\assign',H)$ due to \cref{lem:UniqLabIncrDiv}.
If $\assign(u)\in A_V$, we have the following with $x=3\abs{V'}-3k + (3k-1)^2 + (9\abs{V'}^2)^2$ and $y=3\abs{V'}-1+9\abs{V'}^2$:
$\Si(\assign', H) = - \frac{x}{y^2}$
and $\Si(\assign, H) = -\frac{x+6k-1}{(y+1)^2}$.
Note that $x\geq 81\abs{V'}^4  > 6 \abs{V'}^2 - 2\abs{V'}+18\abs{V'}^3 = 2\abs{V'} y$.
Based on this, we have
\begin{align*}
	{}&\Si(\assign, H) - \Si(\assign', H) = -\frac{x+6k-1}{(y+1)^2} + \frac{x}{y^2} > 0\\
	\iff {}& (y+1)^2x = y^2 x + (2y+1)x > y^2 (x+6k-1),\text{ which holds as}\\
	{}&(2y+1)x > 2yx \overset{x\geq  2\abs{V'} y}{\geq} 4\abs{V'}y^2 \overset{1\leq k\leq \abs{V'}/2}{>}
	y^2 (6k-1).
\end{align*}
Therefore, $\brcs{a,u}$ is not agent-breaking for $\Si$ as well, a contradiction.

The unassigned agents are exactly the agents from $\bigcup_{x\notin V^*}A_x\subseteq A_V$.
Suppose towards a contradiction that there is an agent-breaking $\{a, u\}$ with unassigned vertex agent $a$.
Let $\assign' = \{ \{a, u\} \} \cup \assign \setminus \{\{\assign(u), u\}\}$.
Note that $\assign(u)\in A_E\cup A_R$.
Let $l'$ be the distinct label of this agent $\assign(u)$.
Thus, the label vectors $\labelass{\assign}{H}$ and $\labelass{\assign'}{H}$ only differ at $l'$ and $l$:
$\labelass{\assign}{H}_{l'} = 1 >\labelass{\assign'}{H}_{l'} = 0$
and $\labelass{\assign}{H}_{l} = 3k < \labelass{\assign'}{H}_{l} = 3k+1$.
Thus, $\Ri(\assign, H) - \Ri(\assign', H) = 1$ and
$\Si(\assign, H) - \Si(\assign', H) = \frac{-(3k)^2-1+(3k+1)^2}{(3\abs{V'}+9\abs{V'}^2)^2} = \frac{6k}{(3\abs{V'}+9\abs{V'}^2)^2} > 0$.
Therefore, $\brcs{a,u}$ is not agent-breaking, a contradiction.

\LD{}
Let $\assign$ be an agent-stable assignment.
Then all agents from $A_V\cup A_E$ are assigned to a unit, as each
such agent has a distinct label:
Suppose towards a contradiction that there is an unassigned agent $a\in A_V\cup A_E$. Let $l'$ be the distinct label of $a_i$.
If there is an assigned agent $a'\in A_V\cup A_E$, let $l''$ be the distinct label of this agent and consider $\assign'  = \{ \{a, \assign(a')\} \} \cup \assign \setminus \{\{a', \assign(a')\}\}$.
Thus, the label vector $\labelass{\assign}{H}$ and the label vector $\labelass{\assign'}{H}$ only differ at $l'$ and $l''$:
$\labelass{\assign}{H}_{l''} = \labelass{\assign'}{H}_{l'}  = 1$ and $\labelass{\assign}{H}_{l'} = \labelass{\assign'}{H}_{l''}  = 0$.
Thus, $\Ri(\assign, H) = \Ri(\assign', H)$, $\Si(\assign, H) = \Si(\assign', H)$, and hence $\brcs{a, \assign(a')}$ is agent-breaking, a contradiction to $\assign$ being agent-stable.
If no agent from $A_V\cup A_E$ is assigned in $\pi$ and $\labelass{\assign}{H}_l=0$,
$\assign$ is empty.
Then, $\assign'=\assign\cup\{\{a, u\}\}$ for an arbitrary unit $u$ is clearly agent-breaking, as $\Ri(\assign',H) = 2 > \Ri(\assign, H) = 1$ and $\Si(\assign', H) = -\frac{(9\abs{V'}^2)^2+1}{(9\abs{V'}^2 + 1)^2} > \Si(\assign, H) = -1$.
If no agent from $A_V\cup A_E$ is assigned and $i\ceq \assign, H_l>0$,
let vertex agent $a'$ be an assigned agent from $A_V$ and consider
$\assign'=\{\{a, \assign(a')\}\}\cup \assign\setminus\{\{a', \assign(a')\}\}$.
Then, $\Ri(\assign', H) - \Ri(\assign, H) = 3- 2= 1$ and $\Si(\assign', H) = -\frac{(9\abs{V'}^2)^2+(i-1)^2+1}{(9\abs{V'}^2+i)^2} > \Si(\assign, H) = -\frac{(9\abs{V'}^2)^2+i^2}{(9\abs{V'}^2+i)^2}$, and hence $\brcs{a, \assign(a')}$ is agent-breaking, a contradiction to $\assign$ being agent-stable.

Therefore, all agents from $A_V\cup A_E$ are assigned to a unit, $3\abs{V'} - \abs{E'} - (3(\abs{V'}-k) - \abs{E'})=3k$ units remain overall for the vertex agents from $A_V$ and at most one unassigned unit from $\brcs{u_{e,y}, u_{e,v}}$ for each edge $e=\brcs{y,v}\in E'$.
All these units are assigned in $\assign$, as each agent prefers to be assigned to a unit over being unassigned and
as adding (the potentially already present) label $l$ does not worsen the diversity: Consider towards a contradiction that only $0\leq i< 3k$ of the remaining units are assigned to vertex agents from $A_V$.
Then, there is a vertex agent $a\in A_V$ and a unit $u$ approved by $a$ that are both unassigned in $\assign$.
Consider $\brcs{a, u}$ and $\assign'=\{\{a, u\}\}\cup \assign$.
Clearly, $a$ prefers to be assigned over being unassigned.
In addition, the diversity also does not worsen:
The label vector $\labelass{\assign}{H}$ and the label vector $\labelass{\assign'}{H}$ only differ at $l$ with
$\labelass{\assign}{H}_{l} + 1 = \labelass{\assign'}{H}_{l}$.
Thus, $\Ri(\assign, H) \leq \Ri(\assign', H)$.

For $\Si$, we have the following with $x=3\abs{V'} -3k + (3k-i)^2 + (9\abs{V'}^2)^2$ and $y=3\abs{V'}-i+9\abs{V'}^2$:
$\Si(\assign, H) = - \frac{x}{y^2}$
and $\Si(\assign',H) = -\frac{x+6k-2i+1}{(y+1)^2}$.
Note that $x\geq 3\abs{V'} - 3k + 1 + 81\abs{V'}^4 > 81\abs{V'}^4 > 6\abs{V'}^2 +18 \abs{V'}^3> 2\abs{V'}y$.
Based on this, we have
\begin{align*}
	{}&\Si(\assign', H) - \Si(\assign, H) = -\frac{x+6k-2i+1}{(y+1)^2} + \frac{x}{y^2} > 0\\
	\iff {}& (y+1)^2x = y^2 x + (2y+1)x > y^2 (x+6k-2i+1),\text{ which holds as}\\
	{}& (2y+1)x > 2yx \overset{x\geq  2\abs{V'} y}{\geq} 4\abs{V'}y^2 \overset{1\leq k\leq \abs{V'}/2}{>}
	y^2 (6k-2i+1),
\end{align*}
Therefore, $\brcs{a, u}$ is agent-breaking, a contradiction to $\assign$ being agent-stable.
Thus, $3k$ units are assigned to agents from $A_V$ in $\assign$.

If, for some vertex $v\in V'$, at least one of the three agents in $A_v$ approving all three units $\brcs{a_{e,v}: v\in e}$
gets a unit, each of these three agents gets a unit:
Assume towards a contradiction that there is a $v\in V'$ with $a,a'\in A_v$, $a$ assigned to a unit $u$, and $a'$ unassigned in $\assign$.
Let $\assign' = \{ \brcs{a', u} \} \cup \assign \setminus \{\{a,u\}\}$.
Then, it holds that $\labelass{\assign}{H})=\labelass{\assign'}{H})$ because $a$ and $a'$ have the same label.
Thus, the diversity of $H$ is the same in both assignments so that $\brcs{a', u}$ is agent-breaking in $\assign$, a contradiction to $\assign$ being agent-stable.

Therefore, there are exactly $k$ vertices so that, for each vertex $x$ of these vertices, all three vertex agents from $A_x$ get different units and hence, for each edge $e$ of the three edges with $x\in e$, $u_{e,x}$ is assigned to one agent from $A_x$.
As, additionally, at most one unit per edge $e=\brcs{v,w}$ of the two units $u_{e,v}$ and $u_{e,w}$ representing the edge is given to an agent in $A_V$ (as each agent from $A_E$ gets a unit),
these $k$ vertices $\brcs{v\in V': \text{all } a\in A_v \text{ are assigned to a unit in }\pi}$ form an independent set in $G'$.
\end{proof}

We next turn to proving hardness for the case that each agent approves at most two units.
For this, we give reductions from two \NP-hard variants of the 3-satisfiability problem, where one is given a 3-CNF formula $\phi = \bigland_{j=1}^M C_j$ over a variable set $X = \{x_1, \dots, x_N\}$. 
In the first variant, \prob{(2,2)-3SAT} \cite{berman2007hardness}, each variable appears both positively and negatively in exactly two clauses, and one is asked whether there is a satisfying assignment.
In the second variant, \prob{Cubic Planar Monotone Exact 1-in-3 Sat (CPMX3SAT)} \cite{MooreR01}, the formula is planar, exact, monotone (i.e., every literal is positive), and each variable appears in exactly three literals, and the question is whether there is a truth assignment such that exactly one literal in each clause evaluates to true.

\begin{construction}[For \subcref{thm:AS:nph}{agent-nph-na:ii}, \Ri{}, see~\cref{fig:agent-nph-na-ii}]
	\label{con:agent-nph-na-ii}
\begin{figure}
 \centering
 \begin{tikzpicture}
  \def\xr{1}
  \def\yr{1}
  \def\teps{0.25*\xr}
  \tikzstyle{unit}=[diamond, draw, scale=0.45]
  \tikzstyle{xunit}=[diamond, draw, densely dotted, thick, scale=0.45]
  \tikzstyle{agent}=[circle, fill, draw, scale=0.5]
  \tikzstyle{xagent}=[circle, draw, densely dotted, thick, scale=0.5]
  \tikzstyle{edge}=[-]
  \tikzstyle{house}=[-,thin,color=\houseColour]
  \tikzstyle{houselabel}=[color=\houseLabColour,font=\footnotesize]
  \tikzstyle{pi}=[-, line width=3pt, green!50!black, opacity=0.3]
  \def\labelr{\ensuremath{\{r,r'\}}}
  \def\labelt{\ensuremath{\{r\}}}
  \tikzset{every label/.style={font=\footnotesize}}

  \newcommandx{\drawhouse}[4][1=,3=n]{%
   \draw[-,thin,color=\houseColour] ($(#2)+(-1*\teps,1*\teps)$) to ($(#2)+(+1*\teps,1*\teps)$) to ($(#4)+(1*\teps,-1*\teps)$) to ($(#4)+(-1*\teps,-1*\teps)$) to cycle;
   \ifstrequal{#3}{n}{\node at ($(#2)$)[anchor=south,xshift=0,yshift=0.2*\yr cm,font=\footnotesize,color=\houseLabColour]{#1};}{}
   \ifstrequal{#3}{e}{\node at ($(#2)!0.5!(#4)$)[anchor=west,xshift=0.2*\xr cm,yshift=0*\yr cm,font=\footnotesize,color=\houseLabColour]{#1};}{}
   \ifstrequal{#3}{s}{\node at ($(#4)$)[anchor=north,xshift=0,yshift=-0.2*\yr cm,font=\footnotesize,color=\houseLabColour]{#1};}{}
   \ifstrequal{#3}{w}{\node at ($(#2)!0.5!(#4)$)[anchor=east,xshift=-0.2*\xr cm,yshift=0*\yr cm,font=\footnotesize,color=\houseLabColour]{#1};}{}
   \ifstrequal{#3}{sw}{\node at ($(#2)$)[anchor=north east,xshift=0.4*\xr cm,yshift=-0.2*\yr cm,font=\footnotesize,color=\houseLabColour]{#1};}{}
  }

  \begin{scope}

    \node[unit,label=180:{$u_x^1$}] (ux1) at ( 0.2*\xr,  1.70*\yr) {};
    \node[unit,label=000:{$u_x$}]   (ux)  at (-0.2*\xr,  0.85*\yr) {};
    \node[unit,label=180:{$u_x^2$}] (ux2) at ( 0.2*\xr,  0.00*\yr) {};
    \node[xunit,label=000:{$u'_x$}] (upx) at (-0.2*\xr, -0.85*\yr) {};
    \node[unit,label=180:{$u_x^3$}] (ux3) at ( 0.2*\xr, -1.70*\yr) {};

    \draw[house] (-0.4*\xr, 1.90*\yr) rectangle ( 0.4*\xr, -1.90*\yr);
    \node[houselabel] (lHx) at (-0.3*\xr, -2.10*\yr) {$(3\times)\labelr$};

    \node[agent,label=180:{$s_x$}]          (sx)   at (-1.0*\xr,  1.10*\yr) {};
    \node[agent,label=180:{$s_{\neg x}$}]   (snx)  at (-1.0*\xr,  0.60*\yr) {};
    \node[xagent,label=180:{$s'_x$}]        (spx)  at (-1.0*\xr, -0.60*\yr) {};
    \node[xagent,label=180:{$s'_{\neg x}$}] (spnx) at (-1.0*\xr, -1.10*\yr) {};

    \draw[edge] (sx) to (ux);
    \draw[edge] (snx) to (ux);
    \draw[edge] (spx) to (upx);
    \draw[edge] (spnx) to (upx);

    \node[agent,label=090:{$d^1_x$}]        (dx1)  at ( 1.0*\xr,  1.95*\yr) {};
    \node[agent,label=270:{$d^1_{\neg x}$}] (dnx1) at ( 1.0*\xr,  1.45*\yr) {};

    \node[agent,label=090:{$d^2_x$}]        (dx2)  at ( 1.0*\xr,  0.25*\yr) {};
    \node[agent,label=270:{$d^2_{\neg x}$}] (dnx2) at ( 1.0*\xr, -0.25*\yr) {};

    \node[agent,label=090:{$d^3_x$}]        (dx3)  at ( 1.0*\xr, -1.45*\yr) {};
    \node[agent,label=270:{$d^3_{\neg x}$}] (dnx3) at ( 1.0*\xr, -1.95*\yr) {};

    \node[unit,label=000:{$v^1_x$}] (vx1) at ( 1.8*\xr,  1.70*\yr) {};
    \node[unit,label=180:{$w^1_x$}] (wx1) at ( 3.3*\xr,  1.70*\yr) {};

    \node[unit,label=000:{$v^2_x$}] (vx2) at ( 1.8*\xr, -0.00*\yr) {};
    \node[unit,label=180:{$w^2_x$}] (wx2) at ( 3.3*\xr, -0.00*\yr) {};

    \node[unit,label=000:{$v^3_x$}] (vx3) at ( 1.8*\xr, -1.70*\yr) {};
    \node[unit,label=180:{$w^3_x$}] (wx3) at ( 3.3*\xr, -1.70*\yr) {};

    \draw[edge] (ux1) to (dx1) to (vx1);
    \draw[edge] (ux1) to (dnx1) to (vx1);

    \draw[edge] (ux2) to (dx2) to (vx2);
    \draw[edge] (ux2) to (dnx2) to (vx2);

    \draw[edge] (ux3) to (dx3) to (vx3);
    \draw[edge] (ux3) to (dnx3) to (vx3);

    \draw[house] (1.6*\xr,  1.50*\yr) rectangle (3.5*\xr,  1.90*\yr);
    \draw[house] (1.6*\xr, -0.20*\yr) rectangle (3.5*\xr,  0.20*\yr);
    \draw[house] (1.6*\xr, -1.50*\yr) rectangle (3.5*\xr, -1.90*\yr);
    \node[houselabel] at (3.4*\xr,  1.30*\yr) {$\labelr$};
    \node[houselabel] at (3.4*\xr, -0.40*\yr) {$\labelr$};
    \node[houselabel] at (3.4*\xr, -2.10*\yr) {$\labelr$};

    \node[agent,label=090:{$a^1_x$}]        (ax1)  at ( 4.1*\xr,  1.95*\yr) {};
    \node[agent,label=270:{$a^1_{\neg x}$}] (anx1) at ( 4.1*\xr,  1.45*\yr) {};
                                                                      
    \node[agent,label=090:{$a^2_x$}]        (ax2)  at ( 4.1*\xr,  0.25*\yr) {};
    \node[agent,label=270:{$a^2_{\neg x}$}] (anx2) at ( 4.1*\xr, -0.25*\yr) {};
                                                                      
    \node[agent,label=090:{$a^3_x$}]        (ax3)  at ( 4.1*\xr, -1.45*\yr) {};
    \node[agent,label=270:{$a^3_{\neg x}$}] (anx3) at ( 4.1*\xr, -1.95*\yr) {};

    \draw[edge] (wx1) to (ax1);
    \draw[edge] (wx1) to (anx1);

    \draw[edge] (wx2) to (ax2);
    \draw[edge] (wx2) to (anx2);

    \draw[edge] (wx3) to (ax3);
    \draw[edge] (wx3) to (anx3);
  \end{scope}

  \begin{scope}[xshift=8*\xr cm]
    \node[unit,label=000:{$u_C^x$}] (ucx) at (-0.2*\xr,  1.70*\yr) {};
    \node[unit,label=180:{$v_C^1$}] (vc1) at ( 0.2*\xr,  0.85*\yr) {};
    \node[unit,label=000:{$u_C^y$}] (ucy) at (-0.2*\xr,  0.00*\yr) {};
    \node[unit,label=180:{$v_C^2$}] (vc2) at ( 0.2*\xr, -0.85*\yr) {};
    \node[unit,label=000:{$u_C^z$}] (ucz) at (-0.2*\xr, -1.70*\yr) {};

    \draw[house] (-0.4*\xr, 1.90*\yr) rectangle ( 0.4*\xr, -1.90*\yr);
    \node[houselabel] (lHx) at (-0.3*\xr, -2.10*\yr) {$(2\times\labelt)$};

    \node[agent,label=000:{$a_C^{x,1}$}] (acx1) at ( 1.0*\xr,  1.10*\yr) {};
    \node[agent,label=000:{$a_C^{y,1}$}] (acy1) at ( 1.0*\xr,  0.60*\yr) {};
    \node[agent,label=000:{$a_C^{y,2}$}] (acy2) at ( 1.0*\xr, -0.60*\yr) {};
    \node[agent,label=000:{$a_C^{z,2}$}] (acz2) at ( 1.0*\xr, -1.10*\yr) {};

    \draw[edge] (vc1) to (acx1);
    \draw[edge] (vc1) to (acy1);
    \draw[edge] (vc2) to (acy2);
    \draw[edge] (vc2) to (acz2);

    \node[color=gray,font=\footnotesize] (ay) at (-1.6*\xr,  0.8*\yr) {$\{y\}$};
    \node[color=gray,font=\footnotesize] (az) at (-1.6*\xr, -2.0*\yr) {$\{z\}$};
  \end{scope}

  \draw[edge] (ucx) to (ax1);
  \draw[edge,dashed,gray] (ucy) to (ay);
  \draw[edge,dashed,gray] (ucz) to (az);

  \draw[edge,dashed,gray] (ax2)  to ++(0.5*\xr,0.2*\yr);

  \draw[edge,dashed,gray] (ax3)  to ++(0.5*\xr,0.0*\yr);

  \draw[pi] (sx) to (ux);
  \draw[pi] (spx) to (upx);
  \draw[pi] (ux1) to (dnx1);
  \draw[pi] (ux2) to (dnx2);
  \draw[pi] (ux3) to (dnx3);
  \draw[pi] (dx1) to (vx1);
  \draw[pi] (dx2) to (vx2);
  \draw[pi] (dx3) to (vx3);
  \draw[pi] (wx1) to (anx1);
  \draw[pi] (wx2) to (anx2);
  \draw[pi] (wx3) to (anx3);
  \draw[pi] (ax1) to (ucx);
  \draw[pi] (vc1) to (acy1);
  \draw[pi] (vc2) to (acz2);

  \draw[pi,dashed] (ax2)  to ++(0.5*\xr,0.2*\yr);
  \draw[pi,dashed] (ax3)  to ++(0.5*\xr,0.0*\yr);

 \end{tikzpicture}
 \caption{
   Illustration of \cref{con:agent-nph-na-ii} for \subcref{thm:AS:nph}{agent-nph-na:ii}
   with an exemplary variable gadget for variable $x$ (left)
   and an exemplary clause gadget for a clause $C = \{x, \neg y, z\}$.
   Agents are drawn as circles and carry labels $x$, $\neg x$, $y$, or $z$; specified by their sub- or superscript.
   Units are drawn as non-filled diamonds.
   The dotted agents and units only exist in \cref{con:agent-nph-na-ii-si}. 
   Houses are displayed as orange boxes, carrying the labels written in orange (with label information in parentheses being specific for \cref{con:agent-nph-na-ii-si}). 
   Gray dashed edges go to variable/clause gadgets that are not displayed.
   Specifically, the gray edges leaving $u_C$ go to agents carrying the displayed labels.
   The highlighted edges show an assignment corresponding to a solution where $C$ is satisfied by $x$ being set to true.
 }
 \label{fig:agent-nph-na-ii}
\end{figure}

	Let $\phi$ be an instance of \prob{CPMX3SAT} with variables $x_1, \dots, x_N$ and clauses $C_1, \dots, C_M$.
	We construct a housing graph $\HGlong$ as follows.
	Our label set $\labelset$ contains the labels $r$, $r'$, and $x, \neg x$ for each variable $x$.

	For each variable $x$
	we add a variable gadget, consisting of four houses,
	the \emph{selection house} $\house_{x} = \{u_x, u^1_x, u^2_x, u^3_x\}$, which carry labels $r$ and $r'$ once,
	and the \emph{connection houses}
	$\house^1_{x} = \{v^1_x, w^1_x\}$,
	$\house^2_{x} = \{v^2_x, w^2_x\}$, and
	$\house^3_{x} = \{v^3_x, w^3_x\}$, which each carry labels $r$ and $r'$ once.
	Moreover, for each $\ell \in \{x, \neg x\}$ and each $t \in \bcks[3]$,
	we have a \emph{propagation agent} $d^t_\ell$ with label $\ell$ which is adjacent to $u^t_x$ and $v^t_x$,
  a \emph{connection agent} $a^t_x$ with label $x$, adjacent to $w^t_x$,
  and a \emph{negative agent} $a^t_{\neg x}$ with label $\neg x$, adjacent to $w^t_x$.
	Finally, for each $\ell \in \{x, \neg x\}$,
  we have a \emph{selection agent} $s_\ell$ with label $\ell$, which is adjacent to $u_x$.

	For each clause $C = \{x, y, z\}$ (recall that all literals in $\phi$ are positive),
	we add a clause gadget, consisting of
	one \emph{clause house} $\house_C = \{u_C^{x}, u_C^{y}, u_C^{z}, v^1_C, v^2_C\}$, which carries no label,
	and four \emph{clause agents} $a_C^{x, 1}$, $a_C^{y, 1}$, $a_C^{y, 2}$, and $a_C^{z, 2}$,
	of which the first two are adjacent to $v^1_C$, and the remaining two are adjacent to $v^2_C$.
  Each clause agent carries the label indicated in its super-script.

	Finally, we connect the variable and clause gadgets.
	For each variable $x$, let $C^t_x$, $t \in \bcks[3]$, be the three clauses containing the literal $x$.
	Then, for each $t \in \bcks[3]$, make the connection agent $a^t_x$ adjacent to $u^x_{C^t_x}$.  
\end{construction}

\begin{construction}[For \subcref{thm:AS:nph}{agent-nph-na:ii}, \Si{}, see~\cref{fig:agent-nph-na-ii}]
	\label{con:agent-nph-na-ii-si}
  For an instance $\phi$ of \prob{CPMX3SAT} with variables $x_1, \dots, x_N$ and clauses $C_1, \dots, C_M$,
  we first obtain a housing graph $\HGlong$ using \cref{con:agent-nph-na-ii},
  then, for each variable $x$,
  we add a new unit $u'_x$ to the selection house $\house_{x}$.
  The new unit is adjacent to two new selection agents $s'_x$ and $s'_{\neg x}$.
  Moreover, we change the labels carried by the houses: Each selection house carries three copies each of $r$ and $r'$, each connection house carries the labels $r$ and $r'$ once, and each clause house carries label $r$ twice.
\end{construction}

\begin{proof}[Proof of \subcref{thm:AS:nph}{agent-nph-na:ii}]
  The reductions for Richness and Simpson index differ slightly.
  Both reductions are from \prob{CPMX3SAT};
  the reduction for Richness uses \cref{con:agent-nph-na-ii} to obtain the housing graph $\HG$ from an instance $\phi$,
  the reduction for the Simpson index uses \cref{con:agent-nph-na-ii-si} instead.
  In both housing graphs,
	each agent approves at most $2$ units,
	each unit is approved by at most $2$ agents,
	each house contains at most $5$ units and each house is approved by at most $10$ agents.
	It remains to prove that $\phi$ is satisfiable if and only if there is an agent-stable assignment $\pi$ for $\HGlong$.
  We will first prove the statement for Richness and then explain how to adapt it to the statement for the Simpson index. 

	\RD{}
	Suppose that $\phi$ is a \yes-instance, i.e., there is an assignment for $\phi$ such that in each clause, exactly one variable is true.
	If in this assignment, variable $x$ is set to true,
	then, in the variable gadget,
	assign $s_x$ to $u_x$
	and for each $t \in \bcks[3]$,
	assign
	$d^t_{\neg x}$ to $u^t_x$,
	$d^t_x$ to $v^t_x$,
	and
	$a^t_{\neg x}$ to $w^1_x$.
	If $x$ is set to false, then assign as above, but replace each occurrence of $x$ with $\neg x$ (canceling double negations).
	Further, for each clause $C$, let $x' \in C$ be the variable that is assigned to true by the assignment for $\phi$,
	and let $y', z' \in C$ be the two other variables.
	Then assign a clause agent with label $y'$ and a clause agent with label $z'$ to $v^1_C$ and $v^2_C$; note that this is always possible.
	Finally, assign $u^{x'}_C$ to its adjacent connection agent $a^t_{x'}$, for some $t \in \bcks[3]$, in the variable gadget for $x'$.

	To see that this assignment is agent-stable,
  observe first that all assigned agents with a single neighbor cannot be part of a breaking pair.
  It remains to consider unassigned agents and agents with two neighbors.

  The only unassigned agents are selection agents, negative agents, and clause agents.
  In all three cases, the agents do not form breaking pairs with their unique neighbor
  because, in doing so, the house would lose a unique label and receive a second copy of a label and therefore its richness would decrease.
  For the negative agents for a variable $x$, the corresponding connection house would lose the label $x$ from a connection agent and gain a copy of $\neg x$, which it already obtains from a propagation agent.
  For selection agents with label $\ell \in \{x, \neg x\}$, the house would lose label $\neg\ell$ from another selection agent, and gain a copy of $\ell$, which it already obtains from a propagation agent.
  For clause agents for a clause $C$, the clause house carries three (unique) labels, and these labels are the only ones carried by any of the clause agents.
  Moreover, each of the units $v^1_C$ and $v^2_C$ is adjacent to clause agents with two distinct labels; therefore, the clause house does not form a breaking pair with any of the unassigned clause agents.

  The only agents with two neighbors are propagation agents and connection agents.
  For the propagation agents, it is easy to see that the houses of the two adjacent units both obtain the same richness from $\assign$; therefore they are not part of a breaking pair.
  Consider now a connection agent $a^t_x$ for some variable $x$ and $t \in \bcks[3]$.
  If $a^t_x$ is assigned to a unit in a clause gadget, then it does not form a breaking pair with $w^t_x$ as this would reduce the richness of the connection house.
  If $a^t_x$ is assigned to $w^t_x$, then it does not form a breaking pair with its adjacent unit in a clause house as the richness of both $a^t_x$ and the clause house would remain unchanged (both have three unique labels in $\assign$).

  In all, we can thus conclude that the assignment is agent-stable. 

  \LD{}
  Suppose that $\assign$ is an agent-stable assignment.

  Observe first that for each variable $x$, one of the two selection agents $s_\ell$, $\ell \in \{x, \neg x\}$ is assigned,
  otherwise, both will be part of a breaking pair.
  We construct a variable assignment for $\phi$ from $\assign$ by setting variable $x$ to true if selection agent $s_x$ is assigned, and to false if $s_{\neg x}$ is assigned.

  We first claim that for each variable $x$,
  the units in the selection house are assigned to a selection agent $s_\ell$, $\ell \in \{x, \neg x\}$ and three propagation agents,
  all with label $\neg \ell$.
  Observe first that each unit in the house will be assigned to one of the two adjacent agents;
  otherwise the two adjacent agents will form a breaking pair with the unit.
  To break symmetry, assume that $s_\ell$ is the selection agent that is assigned, and suppose that there is a propagation agent with label $\ell$ that is assigned to a unit of the selection house.
  Then $s_{\neg\ell}$ is part of a breaking pair:
  In the reassignment, the house would lose one of the two copies of $\ell$; therefore its richness does not decrease, whereas the richness of $s_{\neg\ell}$ clearly increases.
  This proves the claim.

  From the claim, we can directly derive that each propagation agent with label $\ell$ is assigned to a unit in a connection house;
  otherwise it is part of a breaking pair.

  We next claim the following for each variable $x$:
  The connection agents are assigned to a unit in a clause house if and only if $s_x$ is assigned.
  Suppose first that $s_{x}$ is not assigned and a connection agent $a^t_x$, $t \in \bcks[3]$ is assigned to a unit in a clause house.
  Since any clause house can have a richness of at most three (carrying the labels corresponding to its variables), the richness of $a^t_x$ is also at most three.
  But if $s_x$ is not assigned, then $s_{\neg x}$ is assigned, and the propagation agents with label $x$ are assigned to the connection houses.
  So if $a^t_x$ is assigned to its neighbor $w^t_x$ in the connection house, the connection house carries labels $r$, $r'$, $\neg x$, and $x$ (from $a^t_x$).
  Therefore, $a^t_x$ and $w^t_x$ form a breaking pair.
  Suppose next that $s_x$ is assigned and ´a connection agent $a^t_x$, $t \in \bcks[3]$ is not assigned to a unit in a clause house.
  If $a^t_x$ is not assigned at all, then it will form a breaking pair with the unit in the clause house.
  Thus, we can assume that $a^t_x$ is assigned to $w^t_x$ in a connection house.
  Since $s_x$ is assigned, we can derive that $d^t_x$ is also assigned to the connection house.
  The connection house therefore carries labels $r$, $r'$, and two copies of label $x$, but no copy of label $\neg x$.
  But then, the negative agent $a^t_{\neg x}$ is part of a breaking pair; a contradiction.
  Therefore, the claim follows.

  Finally, we claim that for each clause $C = \{x, y, z\}$, there is exactly one unit that is assigned to a connection agent.
  Suppose that this is not true.
  Now, we distinguish between two cases.
  If $u_C^y$ is among the units that are assigned to a connection agent,
  then there are three clause agents that form a breaking pair when unassigned: the two agents with label $y$ and the one agent with label $x$ or $z$, depending on whether $u_C^x$ or $u_C^z$ is assigned to a connection agent.
  Since at least two of the four clause agents must be unassigned (otherwise $\assign$ is not a valid assignment), we have a breaking pair.
  If $u_C^y$ is not among the units that are assigned to a connection agent, then both $u_C^x$ and $u_C^z$ are assigned to selection agents by our assumption.
  We first observe that at least one of the clause agents with label $y$ is assigned; otherwise, both of these clause agents form a breaking pair.
  If both clause agents with label $y$ are assigned, then the two other clause agents are part of breaking pairs,
  since the richness of the clause house would not decrease from losing one of the two assigned copies of label $y$.
  If one clause agent with $y$ is unassigned, then it forms a breaking pair: The house may lose label $x$ or $z$, but since the house has another copy of each of these labels due to $u_C^x$ and $u_C^z$ being assigned to a connection agent, the richness of the house does not decrease.
  This proves the claim.

  Now, putting the claims together, we obtain that for each clause $C$, there is exactly one variable $x \in C$ for which a unit in the clause house is assigned to a connection agent.
  This connection agent is assigned to a unit in a clause house if and only if $s_x$ is assigned; therefore the variable assignment for $x$ is true.
  On the other side, for the other two variables, $y, z \in C$, there is no unit in the clause house that is assigned to a connection agent.
  Therefore, the corresponding connection agents are not assigned to a unit in a clause house, which is true if and only if $s_{\neg y}$ and $s_{\neg z}$ are assigned, which implies that the variable assignments for $y$ and $z$ are false.
  We conclude that the variable assignment satisfies exactly one variable in each clause; therefore $\phi$ is a \yes-instance.

  We now turn to the reduction for the Simpson index, which is based on \cref{con:agent-nph-na-ii-si}.
  The argumentation for the proof is almost identical as the proof above for Richness.
  To prove the correctness, we will make use of the following inequalities, which are easy to verify.
  \begin{equation}
    \label{eq:si3}
    \begin{aligned}
      \Si(1, 1, 1) &< \Si(3, 3, 1, 1) < \Si(4, 3, 3, 1) < \Si(3, 3, 2, 2) < \Si(3, 3, 3, 2) < \Si(1, 1, 1, 1)\\
      \Si(2, 1, 1) &< \Si(1, 1, 1) < \Si(2, 1, 1, 1) < \Si(2, 2, 1, 1) < \Si(2, 2, 2, 1) < \Si(1, 1, 1, 1)
   \end{aligned}
 \end{equation}
  
  \RD{}
  From a truth assignment witnessing $\phi$ as a \yes-instance, we obtain an assignment $\assign$ for $\HG$ as in the proof for Richness, with the addition that, for each variable $x$ and each $\ell \in \{x, \neg x\}$, $s'_\ell$ is assigned to $u'_x$ if $\ell$ evaluates to true under the truth assignment.
  We show that $\assign$ is stable by showing that none of the edges $e \in E \setminus \pi$ are breaking pairs because the diversity of the house would decrease or the diversity of the agent would not increase:
  \begin{itemize}
    \item If $\{s_\ell, u_x\} \notin \assign$ or $\{s'_\ell, u'_x\} \notin \assign$, then
      $\Si(\assign, \house_x) = \Si(3, 3, 3, 2) > \Si(4, 3, 2, 0) = \Si(\assign', \house_x)$.
    \item If $\{d^t_\ell, u^t_x\} \notin \assign$, then
      $\Si(\assign, d^t_\ell) = \Si(1, 1, 1, 1) > \Si(3, 3, 3, 2) = \Si(\assign', d^t_\ell)$.
    \item If $\{d^t_\ell, v^t_x\} \notin \assign$, then 
      $\Si(\assign, \house^t_x) = \Si(1, 1, 1, 1) > \Si(2, 1, 1) = \Si(\assign', \house^t_x)$.
    \item If $\{a^t_x, w^t_x\} \notin \assign$ or $\{a^t_{\neg x}, w^t_x\} \notin \assign$, then
      $\Si(\assign, \house^t_x) = \Si(1, 1, 1, 1) > \Si(2, 1, 1) = \Si(\assign', \house^t_x)$.
    \item If $\{a^t_x, u_C^x\} \notin \assign$, then  
      $\Si(\assign, a^t_x) = \Si(1, 1, 1, 1) > \Si(2, 2, 1, 1) = \Si(\assign', a^t_x)$.
    \item If $\{a_C^{x, r}, v_C^r\} \notin \assign$ for $r \in \{1, 2\}$ and $x \in C$, then
      $\Si(\assign, \house_C) = \Si(2, 1, 1, 1) > \Si(2, 2, 1) = \Si(\assign', \house_C)$.
  \end{itemize}

  \LD{}
  Suppose that $\assign$ is an agent-stable assignment.

  We first claim that for each variable $x$ there is a literal $\ell \in \{x, \neg x\}$ such that
  $s_\ell$, $s'_\ell$, and $d^t_{\neg \ell}$, $t \in \bcks[3]$ are assigned to selection units.
  From \eqref{eq:si3}, we can derive that $\Si(\assign, H_x) \le \Si(3, 3, 3, 2)$ since diversity of $H_x$ is maximized if the house obtains three copies of one label and two copies of the other label.
  Let $\mu \coloneqq \labelass{\assign'}{H_x}_\ell$ and $\mu' \coloneqq \labelass{\assign'}{H_x}_{\neg \ell}$.
  If $\mu = \mu'$, then one unit in $H_x$ is unassigned and adjacent to an unassigned agent, and the two form a breaking pair by \eqref{eq:si3}.
  Suppose first that $s_\ell$ and $s'_{\neg \ell}$ are assigned to selection units.
  If $\mu > \mu'$, i.e., $\mu \ge \mu'+1$, then $s_{\neg\ell}$ is part of a breaking pair:
  Clearly, the diversity of $s_{\neg\ell}$ increases in the resulting assignment $\assign'$.
  Moreover, since $\|\lambda(\assign, H_x)\|_1 = \|\lambda(\assign', H_x)\|_1$,
  \begin{align*}
    \Si(\assign', H_x) - \Si(\assign, H_x)
    & = \frac{\|\labelass{\assign}{H_x}\|_2^2}{\|\labelass{\assign}{H_x}\|_1} - \frac{\|\labelass{\assign'}{H_x}\|_2^2}{\|\labelass{\assign'}{H_x}\|_1}\\
    & = \frac{2 \cdot 3^2 + \mu^2 + {\mu'}^2 - \big(2 \cdot 3^2 + (\mu-1)^2 - (\mu'+1)^2\big)}{\|\labelass{\assign}{H_x}\|_1}\\
    & = \frac{\mu^2 + {\mu'}^2 - \big(\mu^2 - 2\mu + 1 - {\mu'}^2 + 2\mu' + 1\big)}{\|\labelass{\assign}{H_x}\|_1}\\
    & = \frac{2(\mu-\mu'-1)}{\|\labelass{\assign}{H_x}\|_1} \ge \frac{2(\mu'+1-\mu'-1)}{\|\labelass{\assign}{H_x}\|_1} \ge 0,
  \end{align*}
  that is, the diversity of $H_x$ does not decrease.
  If $\mu < \mu'$, then $s'_\ell$ is part of a breaking pair due to symmetric arguments.
  Therefore, we may assume that $s_\ell$ and $s'_\ell$ are assigned to selection units.
  Suppose next that there is a $t$ such that $d^t_{\neg \ell}$ is not assigned to a selection unit.
  Then $d^t_\ell$ is assigned to a selection unit, or we have a breaking pair (due to the same argument used for the case that $\mu=\mu'$).
  Then we have $\mu > \mu'$, and therefore $s_{\neg\ell}$ is part of a breaking pair, as argued above.
  This proves the claim.

  We next claim that for every clause $C = \{x, y, z\}$, $H_C$ contains exactly one unit assigned to a connection agent.
  Suppose this is not true.
  Assume first that no unit of $H_C$ is assigned to a connection agent.
  Then $\Si(\assign, H_C) \le \Si(2, 1, 1)$, since at most two clause agents are assigned to units in $H_C$.
  But then, there is a clause agent with a label distinct from the assigned agents, and this clause agent forms a breaking pair with a clause unit since the diversity of the house does not change.
  Thus, there are at least two units of $H_C$ that are assigned to a connection agent.
  Suppose first that $u_C^y$ is among them and say that $u_C^x$ is the second unit assigned to a connection agent.
  Then the clause agent $a_C^{z, 2}$ must be assigned; otherwise it is part of a breaking pair (even if $u_C^z$ is assigned to a connection agent). 
  But then, at least one of $a_C^{x,1}$ and $a_C^{y, 1}$ are unassigned and are part of a breaking pair.
  This is true as the diversity of $H_C$ without the two agents is $\Si(2, 1, 1, 1)$ (or $\Si(2, 2, 1, 1)$ if all three units are assigned to connection agents),
  which is smaller than the diversity with one of the two agents assigned to a unit of $H_C$.
  The argumentation for the case that $u_C^z$ being the second unit assigned to a connection agent is analogous.
  So suppose next that $u_C^x$ and $u_C^z$ are assigned, while $u_C^y$ is not assigned.
  Then one of the clause agents with label $y$ must be assigned; otherwise it is part of a breaking pair.
  Assume without loss of generality that $a_C^{y,1}$ is assigned.
  Then, with the same argumentation as above, one of $a_C^{y, 2}$ and $a_C^{z, 2}$ is unassigned and part of a breaking pair.
  This concludes the case distinction, and we arrive at a contradiction, which proves the claim.
  From the claim we can derive that $\Si(\assign, H_C) = \Si(2, 1, 1, 1)$.

  We next claim the following for each variable $x$:
  The connection agents $a^t_x$ are assigned to clause units if and only if $s_x$ and $s'_x$ are assigned.
  Suppose first that $s_x$ and $s'_x$ are not assigned.
  Then $s_{\neg x}$, $s'_{\neg x}$, and $d^t_{x}$ are assigned to selection units by the above claim.
  Moreover, $\Si(\assign, d^t_{\neg x}) \ge \Si(3, 3, 2, 2)$; otherwise $d^t_{\neg x}$ forms a breaking pair with selection unit $u^t_x$.
  This is only possible if $d^t_{\neg x}$ is assigned to $v^t_x$ and an agent with label $x$ is assigned to $w^t_x$; the only agent adjacent to $w^t_x$ with that label is $a^t_x$.
  Then $\Si(\assign, d^t_{\neg x}) = \Si(1, 1, 1, 1)$.
  Suppose next that $s_x$ and $s'_x$ are assigned.
  Then analogously, $d^t_x$ and $a^t_{\neg x}$ are assigned to the connection units; thus $a^t_x$ is not assigned to a connection unit.
  If $a^t_x$ is also not assigned to a clause unit, then it forms a breaking pair with the clause unit:
  By our above claim, the clause house has diversity $\Si(2, 1, 1, 1)$, and assigning $a^t_x$ to a clause unit would increase its diversity to $\Si(2, 2, 1, 1)$.

  We can now put the claims together as in the above proof for Richness, implying that $\phi$ is a \yes-instance.
\end{proof}

\begin{construction}[For \subcref{thm:AS:nph}{agent-nph-na:iii}, see~\cref{fig:agent-nph-na-iii}]
	\label{con:agent-nph-na-iii}
\begin{figure}
 \centering
 \begin{tikzpicture}
  \def\xr{1}
  \def\yr{1}
  \def\teps{0.25*\xr}
  \tikzstyle{unit}=[diamond, draw, scale=0.45]
  \tikzstyle{xunit}=[diamond, draw, densely dotted, thick, scale=0.45]
  \tikzstyle{agent}=[circle, fill, draw, scale=0.5]
  \tikzstyle{xagent}=[circle, draw, densely dotted, thick, scale=0.5]
  \tikzstyle{edge}=[-]
  \tikzstyle{house}=[-,thin,color=\houseColour]
  \tikzstyle{houselabel}=[color=\houseLabColour,font=\footnotesize]
  \tikzstyle{pi}=[-, line width=3pt, green!50!black, opacity=0.3]
  \def\labelr{\ensuremath{\{r,r'\}}}
  \def\labelt{\ensuremath{\{r\}}}
  \tikzset{every label/.style={font=\footnotesize}}

  \newcommandx{\drawhouse}[4][1=,3=n]{%
   \draw[-,thin,color=\houseColour] ($(#2)+(-1*\teps,1*\teps)$) to ($(#2)+(+1*\teps,1*\teps)$) to ($(#4)+(1*\teps,-1*\teps)$) to ($(#4)+(-1*\teps,-1*\teps)$) to cycle;
   \ifstrequal{#3}{n}{\node at ($(#2)$)[anchor=south,xshift=0,yshift=0.2*\yr cm,font=\footnotesize,color=\houseLabColour]{#1};}{}
   \ifstrequal{#3}{e}{\node at ($(#2)!0.5!(#4)$)[anchor=west,xshift=0.2*\xr cm,yshift=0*\yr cm,font=\footnotesize,color=\houseLabColour]{#1};}{}
   \ifstrequal{#3}{s}{\node at ($(#4)$)[anchor=north,xshift=0,yshift=-0.2*\yr cm,font=\footnotesize,color=\houseLabColour]{#1};}{}
   \ifstrequal{#3}{w}{\node at ($(#2)!0.5!(#4)$)[anchor=east,xshift=-0.2*\xr cm,yshift=0*\yr cm,font=\footnotesize,color=\houseLabColour]{#1};}{}
   \ifstrequal{#3}{sw}{\node at ($(#2)$)[anchor=north east,xshift=0.4*\xr cm,yshift=-0.2*\yr cm,font=\footnotesize,color=\houseLabColour]{#1};}{}
  }

  \begin{scope}
    \node[unit,label=180:{$v_x$}] (vx) at (-2.2*\xr, 0.0*\yr) {};
    \draw[house] (-2.8*\xr, 0.2*\yr) rectangle (-2.0*\xr, -0.2*\yr);
    \node[houselabel] at (-2.4*\xr, -0.5*\yr) {$H^s_x, 2\times\labelt$};
    \node[agent,label=90:{$s^f_x$}]          (sx)   at (-1.4*\xr,  0.0*\yr) {};

    \node[unit,label=180:{$u_{1,x}$}] (ux1) at ( 0.6*\xr,  0.8*\yr) {};
    \node[unit,label=90:{$u_x$}]   (ux)  at (-0.6*\xr,  0.0*\yr) {};
    \node[unit,label=180:{$u_x'$}] (uxp) at ( 0.6*\xr,  -0.8*\yr) {};
    \draw[house] (-0.85*\xr, 1.0*\yr) rectangle ( 0.85*\xr, -1.0*\yr);
    \node[houselabel] (lHx) at (0.0*\xr, -1.35*\yr) {$H_x,2\times\labelt$};

    \draw[edge] (sx) to (ux);
    \draw[edge] (sx) to (vx);

    \node[agent,label=090:{$a^t_{1,x}$}]        (ax1)  at ( 1.4*\xr,  1.60*\yr) {};
    \node[agent,label=090:{$a^t_{2,x}$}]        (ax2)  at ( 6.6*\xr,  -0.8*\yr) {};
    \node[agent,label=090:{$a^t_{3,x}$}]        (ax3)  at ( 6.6*\xr,  -2.4*\yr) {};

    \node[agent,label=090:{$d_x^t$}]        (dxt)  at ( 1.6*\xr,  -1.6*\yr) {};
    \node[agent,label=090:{$d_x^f$}]        (dxf)  at ( 3.6*\xr,  -1.6*\yr) {};

	\begin{scope}[xshift=7cm]
		\node[unit,label=90:{$u_{C}$}] (uc1) at (2.2*\xr,  1.6*\yr) {};
		\node[unit,label=90:{$v_{C}$}] (vc1) at ( 2.8*\xr, 1.6*\yr) {};
		\draw[house] (1.95*\xr, 2.2*\yr) rectangle ( 3.05*\xr, 1.0*\yr);
		\node[houselabel] (HC) at (2.4*\xr, 0.65*\yr) {$H_C,\emptyset$};
		\node[agent,label=000:{$a_C^{t}$}] (act1) at ( 3.6*\xr,  1.85*\yr) {};
		\node[agent,label=000:{$a_C^{f}$}] (acf1) at ( 3.6*\xr,  1.25*\yr) {};
		\node[color=gray,font=\footnotesize] (ay) at (1.4*\xr,  2.5*\yr) {$a_{i,y}^t$};
		\node[color=gray,font=\footnotesize] (az) at (1.4*\xr, 0.5*\yr) {$a_{j,z}^t$};
	\end{scope}

    \draw[edge] (ux1) to (ax1);
    \draw[edge] (vc1) to (act1);
    \draw[edge] (vc1) to (acf1);
    \draw[edge] (uxp) to (dxt);

    \node[unit,label=90:{$p_x$}] (px) at (2.2*\xr,  -1.6*\yr) {};
    \node[unit,label=90:{$q_x$}] (qx) at ( 2.8*\xr, -1.6*\yr) {};
    \draw[house] (1.95*\xr, -2.2*\yr) rectangle ( 3.05*\xr, -1.0*\yr);
    \node[houselabel] (HC) at (2.4*\xr, -2.55*\yr) {$H^{d}_x,\emptyset$};

    \node[unit,label=180:{$u_{2,x}$}] (ux2) at ( 5.6*\xr,  -0.8*\yr) {};
    \node[unit,label=90:{$u_x''$}]   (uxpp)  at (4.4*\xr,  -1.6*\yr) {};
    \node[unit,label=180:{$u_{3,x}$}] (ux3) at ( 5.6*\xr,  -2.4*\yr) {};
    \draw[house] (4.15*\xr, -0.55*\yr) rectangle ( 5.85*\xr, -2.65*\yr);
    \node[houselabel] (lHx) at (5.0*\xr, -2.9*\yr) {$H_x,2\times\labelt$};
  \end{scope}

  \draw[edge] (uc1) to (ax1);
  \draw[edge] (dxt) to (px);
  \draw[edge] (qx) to (dxf);
  \draw[edge] (dxf) to (uxpp);
  \draw[edge] (ux2) to (ax2);
  \draw[edge] (ux3) to (ax3);
  \draw[edge,dashed,gray] (uc1) to (ay);
  \draw[edge,dashed,gray] (uc1) to (az);

  \draw[edge,dashed,gray] (ax2)  to ++(0.75*\xr,0.0*\yr);

  \draw[edge,dashed,gray] (ax3)  to ++(0.75*\xr,0.0*\yr);

  \draw[pi] (sx) to (vx);
  \draw[pi] (ax1) to (uc1);
  \draw[pi] (vc1) to (acf1);
  \draw[pi] (dxt) to (px);
  \draw[pi] (dxf) to (qx);

  \draw[pi,dashed] (ax2)  to ++(0.75*\xr,0.0*\yr);
  \draw[pi,dashed] (ax3)  to ++(0.75*\xr,0.0*\yr);

 \end{tikzpicture}
 \caption{
   Illustration of \cref{con:agent-nph-na-iii} for \subcref{thm:AS:nph}{agent-nph-na:iii}
   with an exemplary variable gadget for variable $x$ (left)
   and an exemplary clause gadget for a clause $C = \{x, y, z\}$ (right).
   Agents are drawn as circles and carry labels $t$ or $f$; specified by the superscript in their name.
   Units are drawn as non-filled diamonds.
   Houses are displayed as orange boxes, carrying the name and label set written in orange.
   Gray dashed edges go to variable/clause gadgets that are not displayed.
   The highlighted edges show an assignment corresponding to a solution where $C$ is satisfied by $x$ being set to true.
 }
 \label{fig:agent-nph-na-iii}
\end{figure}

	Let $\phi$ be an instance of \prob{CPMX3SAT} with variables $x_1, \dots, x_N$ and clauses $C_1, \dots, C_M$.
	We construct a housing graph $\HGlong$ as follows.
	Our label set $\labelset$ contains the labels $r$, $t$, and $f$.
	By convention agents carry their label as super-script.

	For each variable $x$
	we add a variable gadget, consisting of four houses:
	the \emph{variable houses} $\house_{x} = \{u_x, u_{1,x}, u_x'\}$ and~$\house'_{x} = \{u_x'', u_{2,x}, u_{3,x}\}$, the \emph{intermediate house}~$H^d_x = \{p_x,q_x\}$ and the \emph{indicator house}
	$\house^s_{x} = \{v_x\}$.
	The variable houses and the indicator house contain label~$r$ twice.
	The intermediate house does not contain any label.
	We add a \emph{selection agent}~$s_x^f$ and three \emph{connection agents}~$a_{1,x}^t, a_{2,x}^t, a_{3,x}^t$.
	Further we add \emph{dummy agents}~$d_x^t,d_x^f$.
	The selection agent~$s_x^f$ is adjacent to~$v_x$ and~$u_x$.
	The connection agent~$a_{i,x}^t$ for~$i \in [3]$ is adjacent to~$u_{i,x}$.
	Dummy agent~$d_x^t$ is adjacent to~$u_x'$ and~$p_x$ while~$d_x^f$ is adjacent to~$q_x$ and~$u_x''$.

	For each clause $C$,
	we add a clause gadget, consisting of
	one \emph{clause house} $\house_C = \{u_C,v_C\}$, which contains no label,
	and two \emph{clause agents}~$a_C^t$ and~$a_C^f$.
	Both~$a_C^t$ and~$a_C^f$ are adjacent to~$v_C$.

	Finally, we connect the variable and clause gadgets.
	For each variable $x$, let $C_i$, $i \in \bcks[3]$, be the three clauses containing the literal $x$.
	Then, for each $i \in \bcks[3]$, make the connection agent $a_{i,x}^t$ adjacent to $u_{C_i}$.
\end{construction}

\begin{proof}[Proof of \subcref{thm:AS:nph}{agent-nph-na:iii}]
For both Richness and the Simpson index we reduce from \prob{CPMX3SAT} using \cref{con:agent-nph-na-iii} to obtain the housing graph $\HG$ from an instance $\phi$.
  In~$\HG$ each agent approves at most $2$ units, each unit is approved by at most $3$ agents, each house contains at most $3$ units and each house is approved by at most~$5$ agents.
  It remains to prove that there exists an assignment for $\phi$ in which exactly one variable per clause is set to true if and only if there is an agent-stable assignment $\assign$ for $\HGlong$.
  We will first prove the statement for Richness and then for the Simpson index.
  Since for Richness the multiplicity of labels is irrelevant in the following for a label vector~$\labelvec$ we consider the label set~$\{x \in \{r,t,f\}\mid \labelvec{}_x>0\}$ of labels appearing at least once in the label vector.

 \RD{}
 Suppose that $\phi$ is a \yes-instance, i.e., there is an assignment for $\phi$ such that in each clause, exactly one variable is true.
 If in this assignment variable~$x$ is set to true, then in the variable gadget assign~$s_x^f$ to~$v_x$, $d_x^t$ to~$p_x$ and~$d_x^f$ to~$q_x$.
 For~$i \in [3]$ assign~$a_{i,x}$ to~$u_C$, where~$C$ is one of the exactly three clauses~$x$ appears in and unique for every~$i$.
 If~$x$ is set to false, then assign~$s_x^f$ to~$u_x$, $d_x^t$ to~$u_x'$, $d_x^f$ to~$u_x''$ and~$a_{i,x}^t$ to~$u_{i,x}$ for~$i \in [3]$.
 For any clause~$C$ assign~$a_C^f$ to~$v_C$.
 Call this assignment~$\assign$.

 We now argue that~$\assign$ is $\Ri$-agent-stable.
 For any variable~$x$ the selection vertex~$s_x^f$ and dummy vertices~$d_x^t,d_x^f$ are not part of a breaking pair. If~$x$ is set to true,~$s_x^f$ is assigned to~$v_x$ and receives the label set~$\{f,r\}$ under~$\assign$ and would receive the same label set if it was instead assigned to the only other option~$u_x$ (as no agent is assigned to~$u_{1,x}$ or~$u'_x$).
 Dummy agents~$d_x^t$ and~$d_x^f$ are not part of a breaking pair as they receive the label set~$\{t,f\}$ under~$\assign$ and would receive~$\{t,r\}$ by switching to their only other option.
 If~$x$ is set to false, then~$s_x^f$ is assigned to~$u_x$ and receives the label set~$\{t,f,r\}$ (as~$a_{1,x}^t$ with label~$t$ is assigned to~$u_{1,x}$) and would receive the smaller label set~$\{f,r\}$ if it was assigned to~$v_x$ instead.
 Dummy agent~$d_x^t$ and~$d_x^f$ are not part of a breaking pair as they receive the label set~$\{t,f,r\}$ under~$\assign$ and would receive only their own label by switching to their only other option.

 Also connection vertices for variable~$x$ are not part of a breaking pair.
 If~$x$ is set to true, then any~$a_{i,x}$ is assigned to some~$u_C$ and receives the label set~$\{t,f\}$ (as~$a_C^f$ is assigned to~$u_C$).
 Instead being assigned to~$u_{i,x}$ it would receive the label set~$\{t,r\}$ achieving the same Richness.
 If~$x$ is set to false, then any~$a_{i,x}$ is assigned to~$u_{i,x}$ and receives label set~$\{t,f,r\}$ (as~$s_x^f$ is assigned~$u_x$ and~$d_x^f$ is assigned to~$u_x''$).
 Instead being assigned to~$u_C$ for some clause~$C$ would decrease the Richness of~$a_{i,x}$ as it would receive label set~$\{t,f\}$.

 Since~$\assign$ was constructed from a variable assignment satisfying~$\phi$ for every clause~$C=\{x,y,z\}$ there exist~$i \in [3]$ and~$w \in \{x,y,z\}$ such that~$u_C$ is assigned~$a_{i,w}^t$.
 Therefore~$a_C^t$, which remains unassigned under~$\assign$, is not part of a breaking pair, as assigning it to~$v_C$ would strictly decrease the Richness of~$\house_C$ since instead of the label set~$\{t,f\}$ it would receive~$t$ twice.
 Clearly~$a_C^f$ is never part of a breaking pair as it is always assigned to its only option.
 Having considered all vertices we therefore conclude that~$\assign$ is agent-stable.

  \LD{}
  Suppose that $\assign$ is a $\Ri$-agent-stable assignment.
  We first argue that for any variable~$x$ either all units of the variable houses~$H_x$ and~$H_x'$ are incident to edges in~$\assign$ or none of them are.
  To do so we consider the selection agent~$s_x^f$.
  It must be assigned in~$\assign$ as it otherwise forms a breaking pair with~$v_x$.
  We therefore consider two cases.
  First assume~$\{s_x^f,u_x\}\in\assign$.
  In this case~$\{u'_x, d_x^t\}\in\assign$ as~$d_x^t$ obtains a Richness value of three in this assignment instead of at most two when being assigned~$p_x$ (making such an assignment unstable).
  It follows that~$\{d_x^f,u''_x\}\in\assign$ as is obtains a Richness value of at least two in this assignment instead of one when being assigned to~$q_x$.
  We now have that under assignment~$\assign$ the vertex houses~$\house_x$ and~$\house'_x$ receive at least the labels~$r$ and~$f$.
  It follows that~$\{u_{i,x},a_{i,x}^t\}\in\assign$ for all~$i \in [3]$ as~$a_{i,x}^t$ obtains a Richness value of~3 in this assignment instead of at most two when being assigned~$u_C$ for some~$C$.
  Therefore in case~$\{s^f_x,u_x\}\in\assign$ then all units in~$\house_x$ and~$\house'_x$ are incident to edges in~$\assign$.
  Now for the second case assume~$\{s_x^f,v_x\}\in\assign$.
  In this case~$\{d_x^t,u'_x\}\notin\assign$ as otherwise~$s_x^f$ and~$u_x$ would form a breaking pair.
  This implies~$\{d_x^t,p_x\}, \{d_x^f,q_x\}\in\assign$ as otherwise~$d_x^t$ would form a breaking pair with~$u'_x$.
  We now have that under assignment~$\assign$ the vertex houses~$\house_x$ and~$\house_x'$ do not contain label~$f$.
  In this case~$\{u_{i,x},a_{i,x}^t\}\notin\assign$ for any~$i \in [3]$.
  Otherwise~$s_x^f$ and~$u_x$ or~$d_x^f$ and~$u_x'$ would form a breaking pair.
  Therefore in case~$\{s_x^f,v_x\}\notin\assign$ then no unit in~$H_x$ or~$H_x'$ is incident to an edge in~$\assign$.
  We conclude that either all units in~$H_x$ and~$H_x'$ are incident to edges in~$\assign$ or none of them are.
  Note that in case~$\{a_{i,x}^t,u_{i,x}\}\notin\assign$ then~$\{a_{i,x}^t,u_C\}\in\assign$ for some~$C$ as~$a_{i,x}^t$ would otherwise form a breaking pair with~$u_{i,x}$.

  We obtain a variable assignment by setting variable~$x$ to true in case~$\{s_x^f,v_x\}\in\assign$ and false otherwise.
  By the considerations above clearly for some clause~$C$ at most one variable can be set to true as~$u_C$ can be matched at most once in a valid solution.

  It therefore remains to show that for any clause~$C=\{x,y,z\}$ at least one variable is set to true, meaning the unit~$u_C$ is incident to an edge in~$\assign$.
  For that we first observe that~$\{a_C^f,v_C\}\in \assign$.
  If this was not the case then~$a_C^f$ and~$v_C$ would always form a breaking pair, since assigning them to each other strictly increases the Richness of~$a_C^f$ while it cannot decrease the Richness of~$H_C$ as~$a_C^f$ is the only neighbor of~$H_C$ carrying label~$f$.
  This allows us to argue that there must exist~$i \in [3]$ and~$w\in\{x,y,z\}$ such that~$\{a_{i,w}^t,u_C\}\in\assign$.
  If this was not the case then~$a_C^t$ and~$v_C$ would form a breaking pair, since assigning them to each other strictly increases the Richness of~$a_C^t$ while it cannot decease the Richness of~$H_C$ as~$a_C^t$ in this case contributes the unique label~$t$.

  In the variable assignment for~$\phi$ obtained from~$\assign$ it therefore holds that exactly one variable per clause is set to true, concluding the proof.\\

  We now consider the Simpson index.
  When specifying label vectors we consider labels~$r,t,f$ in that order and thus write~$(\labelvec{}_r,\labelvec{}_t,\labelvec{}_f)$.
  Table \cref{tab:simpson_3labels} shows the Simpson index for different label vectors to easily verify the claims in the proof.

  \begin{table}
	\centering
	\begin{tabular}{c c}
    \footnotesize
		label vector $\labelvec$ & $\Si(\labelvec)$\\\midrule
		$(0, 0, 0)$ & -2\\
		$(0, 0, 1)$ & -1.0\\
		$(0, 0, 2)$ & -1.0\\
		$(0, 1, 1)$ & -0.5\\
		$(0, 1, 2)$ & -0.556\\
	\end{tabular}\hspace{10em}
	\begin{tabular}{c c}
		label vector $\labelvec$ & $\Si(\labelvec)$\\\midrule
		$(0, 2, 2)$ & -0.5\\
		$(1, 1, 1)$ & -0.333\\
		$(1, 1, 2)$ & -0.375\\
		$(1, 2, 2)$ & -0.36\\
		$(2, 2, 2)$ & -0.333\\
	\end{tabular}
	\caption{For the reduction in \subcref{thm:AS:nph}{agent-nph-na:iii}, we list all possible Simpson indices for a label vector with three labels where at most two identical labels appear (ignoring symmetrical cases) rounded to three decimal places.
	}
	\label{tab:simpson_3labels}
	\end{table}

 \RD{}
 Suppose that $\phi$ is a \yes-instance.
 We construct assignment~$\assign$ as for Richness.

 We now argue that~$\assign$ is $\Si$-agent-stable.
 For any variable~$x$ the selection vertex~$s_x^f$ and dummy vertices~$d_x^t,d_x^f$ are not part of a breaking pair.
 If~$x$ is set to true,~$s_x^f$ is assigned to~$v_x$ and receives the label vector~$(2,0,1)$ under~$\assign$ and would receive the same label vector if it was instead assigned to the only other option~$u_x$ (as no agent is assigned to any~$u_{1,x}$ or~$u_x'$).
 Dummy agent~$d_x^t$ and~$d_x^f$ are not part of a breaking pair as they receive the label vector~$(0,1,1)$ under~$\assign$ and would receive~$(2,1,0)$ or~$(2,0,1)$ by switching to their only other option where~$\Si(2,1,0)=\Si(2,0,1)<\Si(0,1,1)$.
 If~$x$ is set to false, then~$s_x$ is assigned to~$u_x$ and receives the label vector~$(2,2,1)$ and would receive the label vector~$(2,0,1)$ if it was assigned to~$v_x$ instead, where~$\Si(2,0,1)<\Si(2,2,1)$.
 Similarly both~$d_x^t$ and~$d_x^f$ receive the label vector~$(2,2,1)$ under~$\assign$ and could receive a label vector of~$(0,1,0)$ or~$(0,0,1)$ by switching, where~$\Si(0,1,0)=\Si(0,0,1)<\Si(2,2,1)$.

 Also connection vertices for variable~$x$ are not part of a breaking pair.
 If~$x$ is set to true, then any~$a_{i,x}$ is assigned to some~$u_C$ and receives the label vector~$(0,1,1)$ (as~$a_C^f$ is assigned to~$u_C$).
 Instead being assigned to~$u_{i,x}$ it would receive the vector~$(2,1,0)$, where~$\Si(2,1,0)<\Si(0,1,1)$.
 If~$x$ is set to false, then any~$a_{i,x}$ is assigned to~$u_{i,x}$ and receives label vector~$(2,2,1)$ (as~$s_x^f$ is assigned~$u_x$ and~$d_x^f$ to~$u'_x$).
 Instead being assigned to~$u_C$ for some clause~$C$ would result in a label vector~$(0,1,1)$ and~$\Si(0,1,1)<\Si(2,2,1)$.

 Since~$\assign$ was constructed from a variable assignment satisfying~$\phi$ for every clause~$C=\{x,y,z\}$ there exist~$i \in [3]$ and~$w \in \{x,y,z\}$ such that~$u_C$ is assigned~$a_{i,w}^t$ (carrying label~$t$).
 Therefore~$a_C^t$, which remains unassigned under~$\assign$, is not part of a breaking pair, as assigning it to~$v_C$ would strictly decrease the Simpson index of~$\house_C$ since instead of the label vector~$(0,1,1)$ it would receive~$(0,2,0)$ and~$\Si(0,2,0)<\Si(0,1,1)$.
 Clearly~$a_C^f$ is never part of a breaking pair as it is always assigned to its only option.
 Having considered all vertices we therefore conclude that~$\assign$ is $\Si$-agent-stable.

  \LD{}
  Suppose that~$\assign$ is an $\Si$-agent-stable assignment.
  We first argue that for any variable~$x$ either all units of the variable houses~$H_x$ and~$H'_x$ are incident to edges in~$\assign$ or none of them are.
  To do so we consider the selection agent~$s_x^f$.
  It must be assigned in~$\assign$ as it otherwise forms a breaking pair with~$v_x$.
  We therefore consider two cases.
  First assume~$\{s_x^f,u_x\}\in\assign$.
  In this case~$\{u'_x, d_x^t\}\in\assign$ as~$d_x^t$ obtains label vector~$(2,\alpha,1)$ in this assignment  with~$\alpha \in \{1,2\}$ instead of~$(0,1,\beta)$ with~$\beta \in \{0,1\}$ when being assigned~$p_x$ where~$\Si(0,1,\beta)<\Si(2,\alpha,1)$ for all~$\alpha \in \{1,2\}, \beta \in \{0,1\}$ (making such an assignment unstable).
  It follows that~$\{d_x^f,u''_x\}\in\assign$ as is obtains a label vector~$(2,\alpha,1)$ for~$\alpha \in \{0,1,2\}$ in this assignment instead of~$(0,0,1)$ when being assigned to~$q_x$ where~$\Si(0,0,1)<\Si(2,\alpha,1)$ for all~$\alpha \in \{0,1,2\}$.
  We now have that under assignment~$\assign$ the vertex houses~$\house_x$ and~$\house'_x$ receive label~$r$ twice and label~$f$ once.
  It follows that~$\{u_{i,x},a_{i,x}^t\}\in\assign$ for all~$i \in [3]$ as~$a_{i,x}^t$ obtains label vector~$(2,\alpha,1)$ with~$\alpha\in\{1,2\}$ in this assignment instead of~$(0,1,1)$ (or worse~$(0,1,0)$ or~$(0,2,0)$) when being assigned~$u_C$ for some~$C$ where~$\Si(0,1,1)<\Si(2,\alpha,1)$ for all~$\alpha\in\{1,2\}$.
  Therefore in case~$\{s^f_x,u_x\}\in\assign$ then all units in~$\house_x$ and~$\house'_x$ are incident to edges in~$\assign$.
  Now for the second case assume~$\{s_x^f,v_x\}\in\assign$.
  In this case~$\{d_x^t,u'_x\}\notin\assign$.
  If it was then~$s_x^f$ and~$u_x$ would form a breaking pair as~$\Si(2,0,1)<\Si(2,\alpha,1)$ for all~$\alpha\in\{1,2\}$.
  This implies~$\{d_x^t,p_x\},\{d_x^f,q_x\}\in\assign$ as otherwise~$\{d_x^t,u'_x\}$ would form a breaking pair.
  That is because in case~$\{d_x^t,p_x\}\notin\assign$ then~$d_x^t$ is unassigned and receives the label vector~$(0,0,0)$.
  In case~$\{d_x^f,q_x\}\notin\assign$ then~$d_x^t$ (if assigned at all) receives the label vector~$(0,1,0)$.
  However, being assigned to~$u'_x$ it would receive the label vector~$(2,1,\alpha)$ for~$\alpha \in \{0,1,2\}$ and~$\Si(0,0,0)<\Si(0,1,0)<\Si(2,1,\alpha)$ for all~$\alpha \in \{0,1,2\}$.
  We now have that under assignment~$\assign$ the vertex houses~$\house_x$ and~$\house_x'$ do not contain label~$f$.
  In this case~$\{u_{i,x},a_{i,x}^t\}\notin\assign$ for any~$i \in [3]$.
  Otherwise~$s_x^f$ and~$u_x$ would form a breaking pair as~$\Si(2,0,1)<\Si(2,1,1)$~or~$d_x^f$ and~$u_x'$ would form a breaking pair as~$\Si(0,1,1)<\Si(2,\alpha,1)$ for~$\alpha\in\{1,2\}$.
  Therefore in case~$\{s_x^f,v_x\}\notin\assign$ then no unit in~$H_x$ or~$H_x'$ is incident to an edge in~$\assign$.
  We conclude that either all units in~$H_x$ and~$H_x'$ are incident to edges in~$\assign$ or none of them are.
  Note that in case~$\{a_{i,x}^t,u_{i,x}\}\notin\assign$ then~$\{a_{i,x}^t,u_C\}\in\assign$ for some~$C$ as~$a_{i,x}^t$ would otherwise form a breaking pair with~$u_{i,x}$.

  We obtain a variable assignment by setting variable~$x$ to true in case~$\{s_x^f,v_x\}\in\assign$ and false otherwise.
  By the considerations above clearly for some clause~$C$ at most one variable can be set to true as~$u_C$ can be matched at most once in a valid solution.

  It therefore remains to show that for any clause~$C=\{x,y,z\}$ at least one variable is set to true, meaning the unit~$u_C$ is incident to an edge in~$\assign$.
  For that we first observe that~$\{a_C^f,v_C\}\in \assign$.
  If this was not the case then~$a_C^f$ and~$v_C$ would form a breaking pair, since assigning them to each other strictly increases the Simpson index of~$a_C^f$ while it cannot decrease the Simpson index of~$H_C$ as~$\Si(0,\alpha,0)\leq\Si(0,\beta,1)$ for all~$\alpha \in \{0,1,2\}, \beta \in \{0,1\}$.
  This allows us to argue that there must exist~$i \in [3]$ and~$w\in\{x,y,z\}$ such that~$\{a_{i,w}^t,u_C\}\in\assign$.
  If this was not the case then~$a_C^t$ and~$v_C$ would form a breaking pair, since assigning them to each other strictly increases the Simpson index of~$a_C^t$ while it cannot decrease the Simpson index of~$H_C$ as~$\Si(0,0,1)=\Si(0,1,0)$.

  In the variable assignment for~$\phi$ obtained from~$\assign$ it therefore holds that exactly one variable per clause is set to true, concluding the proof.
\end{proof}

\begin{construction}[For \subcref{thm:AS:nph}{agent-nph-SiLa1}, see~\cref{fig:AS:NPh:Si:LA1}]
	\label{con:agent-nph-SiLa1}
	\begin{figure}[t!]
    \centering
    \begin{tikzpicture}[ucirc/.style={circle,inner sep=1pt,fill=black,draw=black},dbox/.style={\houseLabColour,draw=\houseColour,thick}]
		  \tikzstyle{pi}=[-, line width=3pt, green!50!black, opacity=0.3]
      \pgfmathsetmacro{\yA}{2}
      \pgfmathsetmacro{\yC}{-0.2}
      \pgfmathsetmacro{\yE}{-2.5}
      \pgfmathsetmacro{\agxDiff}{0.3}
      \pgfmathsetmacro{\agyDiff}{0.6}

      \coordinate (r0c0) at ( 0.00,\yA);
      \coordinate (r0c1) at ( 3.00,\yA);
      \coordinate (r0dots) at (6.00,\yA);
      \coordinate (r0c2) at (9.00,\yA);
      \coordinate (r1c0) at ( 1.50,\yC);
      \coordinate (r1c1) at ( 5.50,\yC);
      \coordinate (r1dots) at (9.50,\yC);
      \coordinate (r2c0) at (-0.25,\yE);
      \coordinate (r2c1) at ( 3.35,\yE);
      \coordinate (r2c2) at ( 6.75,\yE);
      \coordinate (r2c3) at ( 10.5,\yE);
			\coordinate (r2dots) at (13.00,\yE);
      \pgfmathsetmacro{\uoff}{0.08}

      \node[dbox] (hxh3t) at (r0c0) {$\house_1^b, (3,5)$};
      \node[ucirc] (hxh3u) at ($(hxh3t.south)+(0, \uoff)$) {};
			\addAgentN{ar1c1}{$(hxh3t.south east)+(\agxDiff, \uoff)$}{$a_{1}^b$}{hxh3u}
			\node[dbox] (hxh4t) at (r0c1) {$\house_2^b, (3,5)$};
      \node[ucirc] (hxh4u) at ($(hxh4t.south)+(0, \uoff)$) {};
			\addAgentN{ar1c2}{$(hxh4t.south east)+(\agxDiff, \uoff)$}{$a_{2}^b$}{hxh4u}
			\node at (r0dots) {…};
			\node[dbox] (hxh5t) at (r0c2) {$\house_{\abs{V'}-k}^b, (3,5)$};
      \node[ucirc] (hxh5u) at ($(hxh5t.south)+(0, \uoff)$) {};
			\addAgentN{ar1c3}{$(hxh5t.south east)+(\agxDiff, \uoff)$}{$a_{\abs{V'}-k}^b$}{hxh5u}

      \node[dbox] (hxtp) at (r1c0) {$\house_{v}, (0,4)$};
      \node[ucirc] (hxuh3p) at ($(hxtp.north)+( 0, -\uoff)$) {};
      \node[ucirc] (hxup)   at ($(hxtp.south west)+( \uoff,  \uoff)$) {};
      \node[ucirc] (hxudp)  at ($(hxtp.south)     +(     0,  \uoff)$) {};
      \node[ucirc] (hxusp)  at ($(hxtp.south east)+(-\uoff,  \uoff)$) {};
			
			\node (r1dos) at (r1dots) {…};

      \node[dbox] (hxtn) at (r1c1) {$\house_{v'}, (0,4)$};
      \node[ucirc] (hxuh3n) at ($(hxtn.north)+(0, -\uoff)$) {};
      \node[ucirc] (hxun)   at ($(hxtn.south east)+(-\uoff,  \uoff)$) {};
      \node[ucirc] (hxudn)  at ($(hxtn.south)     +(     0,  \uoff)$) {};
      \node[ucirc] (hxusn)  at ($(hxtn.south west)+( \uoff,  \uoff)$) {};

			\addAgentN[center]{ah3}{$(hxh3t.south)-(0,\agyDiff)$}{$a_{1}$}{hxh3u}[hxuh3p][hxuh3n][$(r1dos.north)$]
			\addAgentN[center]{ah4}{$(hxh4t.south)-(0,\agyDiff)$}{$a_{2}$}{hxh4u}[hxuh3p][hxuh3n][$(r1dos.north)$]
			\addAgentN[center]{ah5}{$(hxh5t.south)-(0,\agyDiff)$}{$a_{\abs{V'}-k}$}{hxh5u}[hxuh3p][hxuh3n][$(r1dos.north)$]

      \node[dbox] (hctn) at (r2c0) {$\house_{e=\{v,v''\}}, (6,9)$};
      \node[ucirc] (hcl1) at ($(hctn.north)+(-0.5,-\uoff)$) {};
      \node[ucirc] (hcl3) at ($(hctn.north)+( 0.5,-\uoff)$) {};
			\draw[densely dotted,thick] (hcl3) -- ($(hcl3)+(0,0.35)$);
      \node[ucirc] (hcl4)  at ($(hctn.east)+(-\uoff,0)$) {};

      \node[dbox] (hcbt) at (r2c1) {$\house_e^b, (16,19)$};
      \node[ucirc] (hcbu) at ($(hcbt.north west)+(\uoff,-\uoff)$) {};
      \node[ucirc] (hcbus) at ($(hcbt.south west)+(\uoff,\uoff)$) {};
      \addAgentN[center]{acb}{$(hcbt.north west)-(0.5,\uoff)$}{$a_e$}{hcbu}[hcl4]
      \addAgentN[center]{acbd}{$(hcbt.south west)-(0.5,-\uoff)$}{$a_e'$}{hcbus}[hcl4]

			\node[dbox] (hctnd) at (r2c2) {$\house_{e'=\{v,v'\}}, (6,9)$};
      \node[ucirc] (hcl1d) at ($(hctnd.north)+(-0.5,-\uoff)$) {};
      \node[ucirc] (hcl3d) at ($(hctnd.north)+( 0.5,-\uoff)$) {};
      \node[ucirc] (hcl4d)  at ($(hctnd.east)+(-\uoff,0)$) {};

      \node[dbox] (hcbtd) at (r2c3) {$\house_{e'}^b, (16,19)$};
      \node[ucirc] (hcbud) at ($(hcbtd.north west)+(\uoff,-\uoff)$) {};
      \node[ucirc] (hcbusd) at ($(hcbtd.south west)+(\uoff,\uoff)$) {};
      \addAgentN[center]{acbdd}{$(hcbtd.north west)-(0.5,\uoff)$}{$a_{e'}$}{hcbud}[hcl4d]
      \addAgentN[center]{acbddd}{$(hcbtd.south west)-(0.5,-\uoff)$}{$a_{e'}'$}{hcbusd}[hcl4d]
			
			\node at (r2dots) {…};
		
      \addAgentN[center]{axc}{$(hxtp.south west)-(\uoff,\agyDiff)$}{$a_v^{(1)}$}{hxup}[hcl1]
      \addAgentN[center]{axcd}{$(hxtp.south)-(0,\agyDiff)$}{$a_v^{(2)}$}{hxudp}
      \draw[densely dotted,thick] (axcd) -- ($(axcd)-(0,0.55)$);
			\addAgentN[center]{ah1s}{$(hxtp.south east)-(-\uoff,\agyDiff)$}{$a_v^{(3)}$}{hxusp}[hcl1d]

			\addAgentN[center]{axcn}{$(hxtn.south west)-(\uoff,\agyDiff)$}{$a_{v'}^{(1)}$}{hxusn}[hcl3d]
      \addAgentN[center]{axcdn}{$(hxtn.south)-(0,\agyDiff)$}{$a_{v'}^{(2)}$}{hxudn}
			\draw[densely dotted,thick] ($(axcdn.south east)-(0.2,-0.3)$) -- ($(axcdn)-(-1,0.45)$);
      \addAgentN[center]{ah1sn}{$(hxtn.south east)-(-\uoff,\agyDiff)$}{$a_{v'}^{(3)}$}{hxun}
			\draw[densely dotted,thick] ($(ah1sn.south east)-(0.2,-0.3)$) -- ($(ah1sn)-(-1,0.55)$);

			\draw[pi] (ar1c1) -- (hxh3u);
			\draw[pi] (ar1c2) -- (hxh4u);
			\draw[pi] (ar1c3) -- (hxh5u);
			\draw[pi] (ah3) -- (hxuh3n);
			\draw[pi] (ah4) -- ($(r1dos.north)$);
			\draw[pi] (ah5) -- ($(r1dos.north)$);
			\draw[pi] (axc) -- (hcl1);
			\draw[pi] (axcd) -- ($(axcd)-(0,0.55)$);
			\draw[pi] (ah1s) -- (hcl1d);
			\draw[pi] (axcn) -- (hxusn);
			\draw[pi] (axcdn) -- (hxudn);
			\draw[pi] (ah1sn) -- (hxun);
			\draw[pi] (acb) -- (hcbu);
			\draw[pi] (acbd) -- (hcbus);
			\draw[pi] (acbdd) -- (hcbud);
			\draw[pi] (acbddd) -- (hcbusd);
    \end{tikzpicture}
    \caption{
    Illustrative example for the reduction from the \NP-hard \prob{Independent Set in Cubic Graphs} to $\Si$-\prob{Agent-Stable Assignment}.
		The label set consists of two labels $l_A$ and $l_H$, each agent has label $l_A$ and the first entry of a label vector in each house corresponds to $l_A$. 
		The highlighted edges show an assignment corresponding to an independent set containing $v$ but not $v'$.
	 }
    \label{fig:AS:NPh:Si:LA1}
  \end{figure}
	
	Let $(G'=(V',E'), k)$ be an instance of \prob{Independent Set in Cubic Graphs}, where $G'$ is a cubic graph (i.e.~each vertex is of degree exactly three) and $1\leq k\leq \abs{V'}$ is an integer.
	We construct a housing graph $\HGlong$ as follows.
	We set the label set to $L=\brcs{l_A, l_H}$ and the agent set to $A=A_V\cup A_V^d\cup A_V^p\cup A_E^b$,
	where $A_V=\bigcup_{v \in V'} A_v$ with $A_v= \{a_v^{(1)},a_v^{(2)},a_v^{(3)}\}$ is the set of \emph{vertex agents},
	$A_V^d=\{a_i: i\in\bcks[\abs{V'}-k]\}$ is the set of \emph{deactivator agents},
	$A_V^p=\{a_i^b: i\in\bcks[\abs{V'}-k]\}$ is the set of \emph{deactivator pusher agents},
	and $A_E^b=\bigcup_{e\in E'}\{a_e, a_e'\}$ is the set of \emph{edge breaker agents}.
	Each agent has label $l_A$, i.e.~$\forall a\in A: \labelvec[a]=(1,0)$.

	In addition, we add, for each edge $e=\brcs{y,v}\in E'$, the \emph{edge house} $\house_{e}=\brcs{u_{e,y}, u_{e,v}, u_{e}^b}$ with $\labelvec[\house_e]=(6,9)$ and the \emph{edge breaker house} $\house_{e}^b=\brcs{u_{e,b}, u_{e,b}'}$ with $\labelvec[\house_e^b]=(16,19)$.
	For each $v\in V'$, we add a \emph{vertex house} $H_v=\brcs{u_v^{(1)}, u_v^{(2)}, u_v^{(3)}, u_{v,b}}$ with $\labelvec[\house_v]=(0,4)$
	and, for each $i\in\bcks[\abs{V'}-k]$, we add the $\emph{deactivator pusher house}$ $H_i^b=\{u_{i,b}\}$ with $\labelvec[H_i^b]=(3,5)$, where unit $u_{i,b}$ is adjacent to $a_i^b\in A_V^p$ and $a_i\in A_V^d$.
	For each $i\in\bcks[\abs{V'}-k]$, $a_i$ is also adjacent to $u_{v,b}\in H_v$ for each $v\in V'$.
	For each $v\in V'$ and $a_v^{(i)}\in A_v$, $a_v^{(i)}$ is adjacent to unit $u_v^{(i)}\in H_v$ and to one of the three units $\{u_{e,v}: v\in e\}$ so that no two agents approve the same unit.
	Finally, for each $e\in E'$, both edge breaker agents $a_e$ and $a_e'$ are adjacent to $u_e^b\in H_e$ and, in addition, $a_e$ is adjacent to $u_{e,b}\in H_e^b$ and $a_e'$ is adjacent to $u_{e,b}'\in H_e^b$.
\end{construction}

\begin{proof}[Proof of \subcref{thm:AS:nph}{agent-nph-SiLa1}]
	We reduce from the \NP-hard~\cite{Fleischner_2010} problem \prob{Independent Set in Cubic Graphs}
	and obtain a housing graph $\HG$ from an instance $(G'=(V',E'), k)$ of \prob{Independent Set in Cubic Graphs} using \cref{con:agent-nph-SiLa1},
	which can clearly be computed in polynomial time.
	\NewDocumentCommand{\upd}{m}{u(\assign,\{#1\})}%
	In the following, let, for a given assignment $\assign$ and $\{a,u\}\in E$, $\upd{a,u} \ceq \{ \{a, u\} \} \cup \assign \setminus \{\{a, \assign(a)\}, \{\assign(u), u\}\}$.
	The possible labels assigned by an assignment $\assign$ to a house $\house\in \Hset$ are listed in \cref{tab:simpsVals}, together with the Simpson value thereof.
	It remains to prove that $(G'=(V',E'), k)$ has an independent set of size at least $k$ if and only if there is an agent-stable assignment $\pi$ for $\HG$.

	\RD{} Let $V^*$ be an independent set of size $k$.
	For each $v\in V^*$, we assign each agent from $A_v$ to the unit in one of the edge houses it approves and,
	for each $e\in E'$, we assign $a_e$ to $u_{e,b}\in H_e^b$ and $a_e'$ to $u_{e,b}'\in H_e^b$.
	For each $v\in V'\setminus V^*$, we assign each agent from $A_v$ to the unit it approves in $H_v$ and one agent from $A_V^d$ to $u_{v,b}\in H_v$ so that no two agents from $A_V^d$ share a unit.
	Thus, all agents from $A_V^d$ are assigned to a vertex house as $\abs{V'\setminus V^*}=\abs{V'}-k$.
	Finally, we assign each $a_i^b\in A_V^p$ to $u_{i,b}\in H_i^b$.
	This leads to an agent-stable assignment $\assign$:

	No agent from $A_V^p$ can improve, as it only approves the unit it is assigned to.
	No agent $a$ assigned to a vertex house can improve, as it is assigned to a vertex house that has all its unit assigned and hence $\Si(\assign, a)=\Si((4,4))=-0.5$, which is the best an agent can achieve (see \cref{tab:simpsVals}).
	No agent $a\in A_E^b$ can improve:
	it is assigned to the only unit it approves in an edge breaker house,
	which has all its units assigned in $\assign$ so that $\Si(\assign, a)=\Si((18,19))\approx -0.50037$.
	Additionally, the only other option for $a$ would be the unit $u$ the agent approves in one of the edge houses, but as each edge house has at most one agent assigned to it in $\assign$ due to $V^*$ being an independent set, it holds that $\Si(\upd{a,u}, a)\leq \Si((8,9))\approx - 0.50173$ and hence $a$ cannot improve.
	Finally, no vertex agent $a$ assigned to an edge house can improve, $\Si(\assign, a)=\Si((7,9))\approx -0.50781$ (as the edge house has only this agent assigned to one of its units in $\assign$, as $V^*$ is an independent set) and
	as the other option would be the one unit $u$ that the agent approves in one of the vertex houses, but as this vertex house has no agents assigned to its units in $\assign$, it holds that $\Si(\upd{a,u}, a)=\Si((1,4))=- 0.68 < \Si(\assign, a)$.

	\LD{}
	Let $\assign$ be an agent-stable assignment.
	First, note that all agents need to be assigned to a unit, as each house prefers to have more agents assigned to its units (see \cref{tab:simpsVals}), a house does not care which agent gets a unit, as each agent has the same label, and as each agent prefers to be assigned over being unassigned.
	Thus, each agent $a_i^b\in A_V^p$ is assigned to the only unit in $H_i^b$
	and hence each deactivator agent $a_i\in A_V^d$ needs to be assigned to a vertex house.
	This vertex house needs to have all the other three units assigned to the three vertex agents that approve one of these units:
	Assume towards a contradiction that this is not the case, then it holds that $\Si(\assign, a_i)\leq -0.5102<-0.50617\approx\Si(\upd{a_i, u_{i,b}}, a_i)$ so that $\{a_i,u_{i,b}\}$ is agent-breaking, a contradiction.
	Thus, there is a $V''\subseteq V'$ with $\abs{V''}=\abs{V'}-k$ so that, for each $v\in V''$, all agents from $A_v$ are assigned to a unit in vertex house $H_v$ and so that each deactivator agent is assigned to a unit in a vertex house $H_v$ with $v\in V''$.
	For the remaining vertices $V^*\ceq V'\setminus V''$ with $\abs{V^*}=k$, we have the following:
	For each $v\in V^*$, all agents from $A_v$ are assigned to the unit in an edge house they approve:
	Assume towards a contradiction that such an agent $a_v^{(i)}$ is assigned to $u_v^{(i)}\in H_v$.
	As no deactivator agent is assigned to $u_{v,b}\in H_v$, $\Si(\assign, a_i)\leq -0.5102$, but $\Si(\upd{a_i, u_{e,v}}, a_i) \geq -0.50781$ with $u_{e,v}$ being the unit of an edge house $a_i$ approves, so that $\{a_i, u_{e,v}\}$ is agent-breaking, a contradiction.
	Finally, each edge house $H_e$ has at most one vertex agent assigned to one of its units:
	Assume towards a contradiction that this is not the case and let $a\in A_E^b$ be an agent approving $u_e^{b}$, but which is not assigned to this unit and hence assigned to a unit in $H_e^b$.
	Then $\Si(\assign, a) \leq -0.50036$, but $\Si(\upd{a, u_{e}^b}, a) = -0.5$, so that $\{a, u_{e}^b\}$ is agent-breaking, a contradiction.

	Therefore, there are exactly $k$ vertices $V^*$ so that, for each such vertex $v$, each edge house representing an edge $e$ with $v\in e$ has a vertex agent $a_v^{(i)}\in A_v$ assigned to one of its units.
	As each edge house has at most one vertex agent assigned to its units, $V^*$ is an independent set in $G'$.
\end{proof}
}

\begin{figure}[t!]
    \centering
    \begin{tikzpicture}[ucirc/.style={circle,inner sep=1pt,fill=black,draw=black},dbox/.style={\houseLabColour,draw=\houseColour,thick}]
		  \tikzstyle{pi}=[-, line width=3pt, green!50!black, opacity=0.3]
      \pgfmathsetmacro{\yA}{1.2}
      \pgfmathsetmacro{\yC}{-0.2}
      \pgfmathsetmacro{\yE}{-2.2}
      \pgfmathsetmacro{\agxDiff}{0.3}
      \pgfmathsetmacro{\agyDiff}{0.2}

      \coordinate (r0c0) at ( 0.00,\yA);
      \coordinate (r0dots) at (2.20,\yA);
      \coordinate (r0c2) at (4.40,\yA);
      \coordinate (r1c0) at ( 0.00,\yC);
      \coordinate (r1c1) at ( 3.00,\yC);
      \coordinate (r1dots) at (6.00,\yC);
      \coordinate (r2c0) at (0.50,\yE);
      \coordinate (r2c1) at ( 4.10,\yE);
      \coordinate (r2c2) at ( 7.50,\yE);
      \coordinate (r2c3) at ( 11.24,\yE);
			\coordinate (r2dots) at (13.75,\yE);
      \pgfmathsetmacro{\uoff}{0.08}

      \node[dbox] (hxh3t) at (r0c0) {$\house_1^b, (3,5)$};
      \node[ucirc] (hxh3u) at ($(hxh3t.south)+(0, \uoff)$) {};
			\addAgentN{ar1c1}{$(hxh3t.south east)+(\agxDiff, \uoff)$}{$a_{1}^b$}{hxh3u}
			\node at (r0dots) {…};
			\node[dbox] (hxh5t) at (r0c2) {$\house_{\abs{V'}-k}^b, (3,5)$};
      \node[ucirc] (hxh5u) at ($(hxh5t.south)+(0, \uoff)$) {};
			\addAgentN{ar1c3}{$(hxh5t.south east)+(\agxDiff, \uoff)$}{$a_{\abs{V'}-k}^b$}{hxh5u}

      \node[dbox] (hxtp) at (r1c0) {$\house_{v}, (0,4)$};
      \node[ucirc] (hxuh3p) at ($(hxtp.north)+( 0, -\uoff)$) {};
      \node[ucirc] (hxup)   at ($(hxtp.south west)+( \uoff,  \uoff)$) {};
      \node[ucirc] (hxudp)  at ($(hxtp.south)     +(     0,  \uoff)$) {};
      \node[ucirc] (hxusp)  at ($(hxtp.south east)+(-\uoff,  \uoff)$) {};
			
			\node (r1dos) at (r1dots) {…};

      \node[dbox] (hxtn) at (r1c1) {$\house_{v'}, (0,4)$};
      \node[ucirc] (hxuh3n) at ($(hxtn.north)+(0, -\uoff)$) {};
      \node[ucirc] (hxun)   at ($(hxtn.south east)+(-\uoff,  \uoff)$) {};
      \node[ucirc] (hxudn)  at ($(hxtn.south)     +(     0,  \uoff)$) {};
      \node[ucirc] (hxusn)  at ($(hxtn.south west)+( \uoff,  \uoff)$) {};

			\addAgentN[north]{ah3}{$(hxh3t.south)-(0,\agyDiff)$}{$a_{1}$}{hxh3u}[hxuh3p][hxuh3n][$(r1dos.north)$]
			\node[anchor=north] at ($(hxh3t.south)-(-2.2,\agyDiff)$) {…};
			\addAgentN[north]{ah5}{$(hxh5t.south)-(0,\agyDiff)$}{$a_{\abs{V'}-k}$}{hxh5u}[hxuh3p][hxuh3n][$(r1dos.north)$]

      \node[dbox] (hctn) at (r2c0) {$\house_{e=\{v,v''\}}, (6,9)$};
      \node[ucirc] (hcl1) at ($(hctn.north west)+(\uoff,-\uoff)$) {};
      \node[ucirc] (hcl3) at ($(hctn.north east)-(\uoff,\uoff)$) {};
			\draw[densely dotted,thick] (hcl3) -- ($(hcl3)+(0,0.40)$);
      \node[ucirc] (hcl4)  at ($(hctn.east)+(-\uoff,0)$) {};

      \node[dbox] (hcbt) at (r2c1) {$\house_e^b, (16,19)$};
      \node[ucirc] (hcbu) at ($(hcbt.north west)+(\uoff,-\uoff)$) {};
      \node[ucirc] (hcbus) at ($(hcbt.south west)+(\uoff,\uoff)$) {};
      \addAgentN[center]{acb}{$(hcbt.north west)-(0.5,\uoff)$}{$a_e$}{hcbu}[hcl4]
      \addAgentN[center]{acbd}{$(hcbt.south west)-(0.5,-\uoff)$}{$a_e'$}{hcbus}[hcl4]
		
      \addAgentN[north]{axc}{$(hxup)-(0,\agyDiff)$}{$a_v^{(1)}$}{hxup}[hcl1]
      \addAgentN[north]{axcd}{$(hxudp)-(0,\agyDiff)$}{$a_v^{(2)}$}{hxudp}
      \draw[densely dotted,thick] (axcd) -- ($(axcd)-(0,0.6)$);
			\addAgentN[north]{ah1s}{$(hxusp)-(0,\agyDiff)$}{$a_v^{(3)}$}{hxusp}
			\draw[densely dotted,thick] (ah1s) -- ($(ah1s)-(0,0.6)$);

			\addAgentN[north]{axcn}{$(hxusn)-(0,\agyDiff)$}{$a_{v'}^{(1)}$}{hxusn}
			\draw[densely dotted,thick] (axcn) -- ($(axcn)-(0,0.6)$);
      \addAgentN[north]{axcdn}{$(hxudn)-(0,\agyDiff)$}{$a_{v'}^{(2)}$}{hxudn}
			\draw[densely dotted,thick] (axcdn) -- ($(axcdn)-(0,0.6)$);
      \addAgentN[north]{ah1sn}{$(hxun)-(0,\agyDiff)$}{$a_{v'}^{(3)}$}{hxun}
			\draw[densely dotted,thick] (ah1sn) -- ($(ah1sn)-(0,0.6)$);

			\draw[pi] (ar1c1) -- (hxh3u);
			\draw[pi] (ar1c3) -- (hxh5u);
			\draw[pi] (ah3) -- (hxuh3n);
			\draw[pi] (ah5) -- ($(r1dos.north)$);
			\draw[pi] (axc) -- (hcl1);
			\draw[pi] (axcd) -- ($(axcd)-(0,0.6)$);
			\draw[pi] (axcn) -- (hxusn);
			\draw[pi] (axcdn) -- (hxudn);
			\draw[pi] (ah1s) -- ($(ah1s)-(0,0.6)$);
			\draw[pi] (ah1sn) -- (hxun);
			\draw[pi] (acb) -- (hcbu);
			\draw[pi] (acbd) -- (hcbus);
    \end{tikzpicture}
    \caption{
    Illustrative example for the reduction for \subcref{thm:AS:nph}{agent-nph-SiLa1}.
		The highlighted edges show an assignment corresponding to an independent set containing $v$ but not $v'$.
	 }
    \label{fig:AS:NPh:Si:LA1:main}
  \end{figure}

	\begin{table}
		\centering
		\begin{booktabs}{colspec={@{}ccS[table-format=+1.5,group-digits = false]@{}}}
			Type & $\labelvec$ & {{{$\Si(\labelvec)$}}}\\\midrule
			$H_i^b$ & $ (3, 5) $ & -0.53125 \\
			$H_i^b$ & $ (4, 5) $ & -0.50617 \\\midrule[dashed]
			$H_v$   & $ (0, 4) $ & -1 \\
			$H_v$   & $ (1, 4) $ & -0.68 \\
			$H_v$   & $ (2, 4) $ & -0.55556 \\
			$H_v$   & $ (3, 4) $ & -0.51020 \\
			$H_v$   & $ (4, 4) $ & -0.5
		\end{booktabs}\hspace{4em}
		\begin{booktabs}{colspec={@{}ccS[table-format=+1.5,group-digits = false]@{}}}
			Type & $\labelvec$ & ${{{\Si(\labelvec)}}}$\\\midrule
			$H_e$   & $ (6, 9) $ & -0.52 \\
			$H_e$   & $ (7, 9) $ & -0.50781 \\
			$H_e$   & $ (8, 9) $ & -0.50173 \\
			$H_e$   & $ (9, 9) $ & -0.5 \\\midrule[dashed]
			$H_e^b$ & $ (16, 19) $ & -0.50367 \\
			$H_e^b$ & $ (17, 19) $ & -0.50154 \\
			$H_e^b$ & $ (18, 19) $ & -0.50037
		\end{booktabs}
    \caption{Label vectors $\labelvec$ for the house types for \subcref{thm:AS:nph}{agent-nph-SiLa1}, and their $\Si$ values (rounded to five decimal places).}
		\label{tab:simpsVals}
	\end{table}

\begin{proof}[Proof Sketch for \subcref{thm:AS:nph}{agent-nph-SiLa1}]
	We reduce from the \NP-hard~\cite{Fleischner_2010} \prob{Cubic Independent Set} problem,
  where, given a graph $G' = (V', E')$ in which each vertex has degree three and $k \in \NN$,
  the question is whether there is a set $V^* \subseteq V'$ of at least $k$ pairwise non-adjacent vertices.
	We construct a housing graph $\HG$ as follows (see \cref{fig:AS:NPh:Si:LA1:main}):
	Set $L=\brcs{l_A, l_H}$, with $l_A$ as the first entry of a label vector, and $A=A_V\cup A_V^d\cup A_V^p\cup A_E^b$,
	with
	$A_V^d=\brcs{a_i: i\in\bcks[\abs{V'}-k]}$,
	$A_V^p=\brcs{a_i^b: i\in\bcks[\abs{V'}-k]}$,
	$A_E^b=\bigcup_{e\in E'}\brcs{a_e, a_e'}$,
	and the \emph{vertex agents} $A_V=\bigcup_{v \in V'} \{a_v^{(1)},a_v^{(2)},a_v^{(3)}\}$.
	Each agent has label $l_A$, i.e.~$\forall a\in A: \labelvec[a]=(1,0)$.

	For each edge $e=\brcs{y,v}\in E'$,
	we add house $\house_{e}^b=\{u_{e,b}, u_{e,b}'\}$ with $\labelvec[\house_e^b]=(16,19)$ and
	the \emph{edge house} $\house_{e}=\{u_{e,y}, u_{e,v}, u_{e}^b\}$ with $\labelvec[\house_e]=(6,9)$.
	For each $v\in V'$, we add a \emph{vertex house} $H_v=\{u_v^{(1)}, u_v^{(2)}, u_v^{(3)}, u_{v,b}\}$ with $\labelvec[\house_v]=(0,4)$
	and, for each $i\in\bcks[\abs{V'}-k]$, we add $H_i^b=\{u_{i,b}\}$ with $\labelvec[H_i^b]=(3,5)$, where unit $u_{i,b}$ is adjacent to $a_i^b\in A_V^p$ and $a_i\in A_V^d$.
	For each $i\in\bcks[\abs{V'}-k]$ and $v \in V'$, $a_i$ is also adjacent to $u_{v,b}\in H_v$.
	For each $v\in V'$ and $a_v^{(i)}\in A_V$, $a_v^{(i)}$ is adjacent to unit $u_v^{(i)}\in H_v$ and to one of the three units $\{u_{e,v}: v\in e\}$ so that no two agents from $A_V$ approve the same unit.
	Finally, for each $e\in E'$, $a_e$ is adjacent to $u_{e,b}\in H_e^b$ and $u_e^b\in H_e$,
  $a_e'$ to $u_{e,b}'\in H_e^b$ and $u_e^b\in H_e$.

	The correctness of the reduction is based on observations which can be derived with the help of \cref{tab:simpsVals}:

	All agents must be assigned because: Each house prefers to have more of label $l_A$, does not care which agent gets a unit, and each agent prefers to be assigned.
	Thus, each agent $a_i^b\in A_V^p$ is assigned to $u_{i,b}\in H_i^b$
	and hence each $a_i\in A_V^d$ to a unit of a vertex house $H_v$.
	This $\house_v$ needs to have all the other units assigned, so
	$\labelass{\assign}{\house_v}=(4,4)$,
	otherwise $\{a_i,u_{i,b}\}$ is agent-breaking.
	Thus, there is a $V''\subseteq V'$ with $\abs{V''}=\abs{V'}-k$ so
	each vertex agent $a_v^{(i)}\in A_V$ with $v\in V''$ is assigned to $u_v^{i}\in H_v $ and each $a_i\in A_V^d$ is assigned to a $u_{v,b}\in H_v$ with $v\in V''$.
	For each remaining $v\in V^*\ceq V'\setminus V''$ with $\abs{V^*}=k$,
	each vertex agent $a_v^{(i)}$ is assigned to an edge house, as it prefers this over being assigned to a vertex house whose units are not all assigned.
	Finally, at most one vertex agent is assigned to each $H_e$,
	otherwise both $a_e$ and $a_e'$ want to be assinged to $u_e^b\in H_e$.
\end{proof}
Note that any agent-perfect assignment (which exists) is agent-stable for $\Ri$ for the constructed housing graph, as each house always has the largest possible $\Ri$ value of $2=\abs{L}$.

In contrast, Unit-Stable Assignment is \NP-hard for both $\Ri$ and $\Si$ if $\abs{L_A} = 1$ (and many other parameter restrictions).
\begin{restatable}[\appref{thm:US:nph}]{theorem}{USnph}
  \label{thm:US:nph}
  For $D\in\brcs{\Ri, \Si}$, $D$-\prob{Unit-Stable Assignment} is \NP-hard, 
  even if 
  \begin{romanenumerate}
  \item $\maxH=\abs{\labelset_\agents} = 1, \abs{\labelset}=2$;\label{item:US:nph:1unit2labs}%
  \item $h= \maxNa = \maxNu = 3$;\label{item:US:nph:3houses}
  \item $\maxNa = 2$, $\maxNu = 1$, $\maxH = \abs{\labelset}=5$.\label{item:US:nph:Nu1}
  \end{romanenumerate}
\end{restatable}

\NewDocumentCommand{\labcirc}{}{\raisebox{-0.1em}{\tikz{\draw (0, 0) circle[radius=0.4em];}}}
\NewDocumentCommand{\labdiamond}{}{\raisebox{-0.1em}{\tikz{\draw (0, 0) -- (-0.4em, 0.4em) -- (0, 0.8em) -- (0.4em, 0.4em) -- cycle;}}}
\NewDocumentCommand{\labsquare}{}{\raisebox{-0.1em}{\tikz{\draw (0, 0) -- (0.8em, 0) -- (0.8em, 0.8em) -- (0, 0.8em) -- cycle;}}}
\NewDocumentCommand{\labtriangle}{}{\raisebox{-0.1em}{\tikz{\draw (0, 0) -- (0.8em, 0) -- (0.4em, 0.8em) -- cycle;}}}
\NewDocumentCommand{\labtriangledow}{}{\raisebox{-0.1em}{\tikz{\draw (0, 0) -- (0.8em, 0) -- (0.4em, -0.8em) -- cycle;}}}
\appendixproof{thm:US:nph}
{
	\USnph*

\NewDocumentCommand{\houseBox}{m m m m o}{
	\node(h#1l) at (#2) {#3};
	\node(h#1u) at ($(#2)-(0,0.5)$) {#4};
	\draw[draw=\houseColour,thick] ($0.5*(h#1l)+0.5*(h#1u)-(13pt,18pt)$) rectangle ($0.5*(h#1l)+0.5*(h#1u)+(13pt,18pt)$);
	\IfValueT{#5}{
		\node[anchor=east] at ($0.5*(h#1l.west)+0.5*(h#1u.west)-(3pt,0)$) {$#5\times$};
	}
}
\begin{construction}[For \subcref{thm:US:nph}{US:nph:1unit2labs}, see~\cref{fig:US:NPh:1flat}]
\label{con:US:nph:1unit2labs}
\begin{figure}[t!]
	\centering
	\begin{tikzpicture}
		\houseBox{6}{3,-4}{$\brcs{l_2}$}{``$u_i$''}[3(\abs{V'}-k) - \abs{E'}]
		\node(r1) at (-2.5,-1.5) {…};
		\draw[lightgray] (r1) -- (h6u);
		\node(a1) at (1,-1) {$a_{e,y}: \brcs{l_1}$};
		\draw[lightgray] (a1) -- (h6u);
		\node(a2) at (1,-2) {$a_{e,v}: \brcs{l_1}$};
		\draw[lightgray] (a2) -- (h6u);
		\node(a3) at (5,-1) {$a_{e',y}: \brcs{l_1}$};
		\draw[lightgray] (a3) -- (h6u);
		\node(a4) at (5,-2) {$a_{e',w}: \brcs{l_1}$};
		\draw[lightgray] (a4) -- (h6u);
		\node(a5) at (9,-1) {$a_{e'',y}: \brcs{l_1}$};
		\draw[lightgray] (a5) -- (h6u);
		\node(a6) at (9,-2) {$a_{e'',x}: \brcs{l_1}$};
		\draw[lightgray] (a6) -- (h6u);
		\houseBox{1}{-2,1}{$\emptyset$}{``$v$''}[3]
		\draw (h1u) -- (-2,0);
		\draw (h1u) -- (-2.5,0);
		\houseBox{0}{3,1}{$\emptyset$}{``$y$''}[3]
		\houseBox{2}{8,1}{$\emptyset$}{``$x$''}[3]
		\draw (h2u) -- (7,0);
		\draw (h2u) -- (7.5,0);
		\node at (10,0.75) {…};
		\houseBox{3}{-1,-1.5}{$\brcs{l_2}$}{$u_e$}
		\houseBox{4}{3,-1.5}{$\brcs{l_2}$}{$u_{e'}$}
		\houseBox{5}{7,-1.5}{$\brcs{l_2}$}{$u_{e''}$}	
		\draw (a1) -- (h0u);
		\draw (a1) -- (h3u);
		\draw (a2) -- (h1u);
		\draw (a2) -- (h3u);
		\draw (a3) -- (h0u);
		\draw (a3) -- (h4u);
		\draw (a4) -- (h4u);
		\draw (a5) -- (h0u);
		\draw (a5) -- (h5u);
		\draw (a6) -- (h2u);
		\draw (a6) -- (h5u);
	\end{tikzpicture}
	\caption{Illustrative example for the reduction from the \NP-hard~\cite{Fleischner_2010} \prob{Independent Set in Cubic Graphs} to \prob{Unit-Stable Assignment}, leading to $\abs{\house} = 1$ for each $\house\in\Hset$ and $\abs{\labelset} = 2$. Each house is represented by an orange rectangle. ``$n\times$'' a dashed house represents $n$ houses each with the same label and one unit and all these units are approved by the same agents.}
	\label{fig:US:NPh:1flat}
\end{figure}
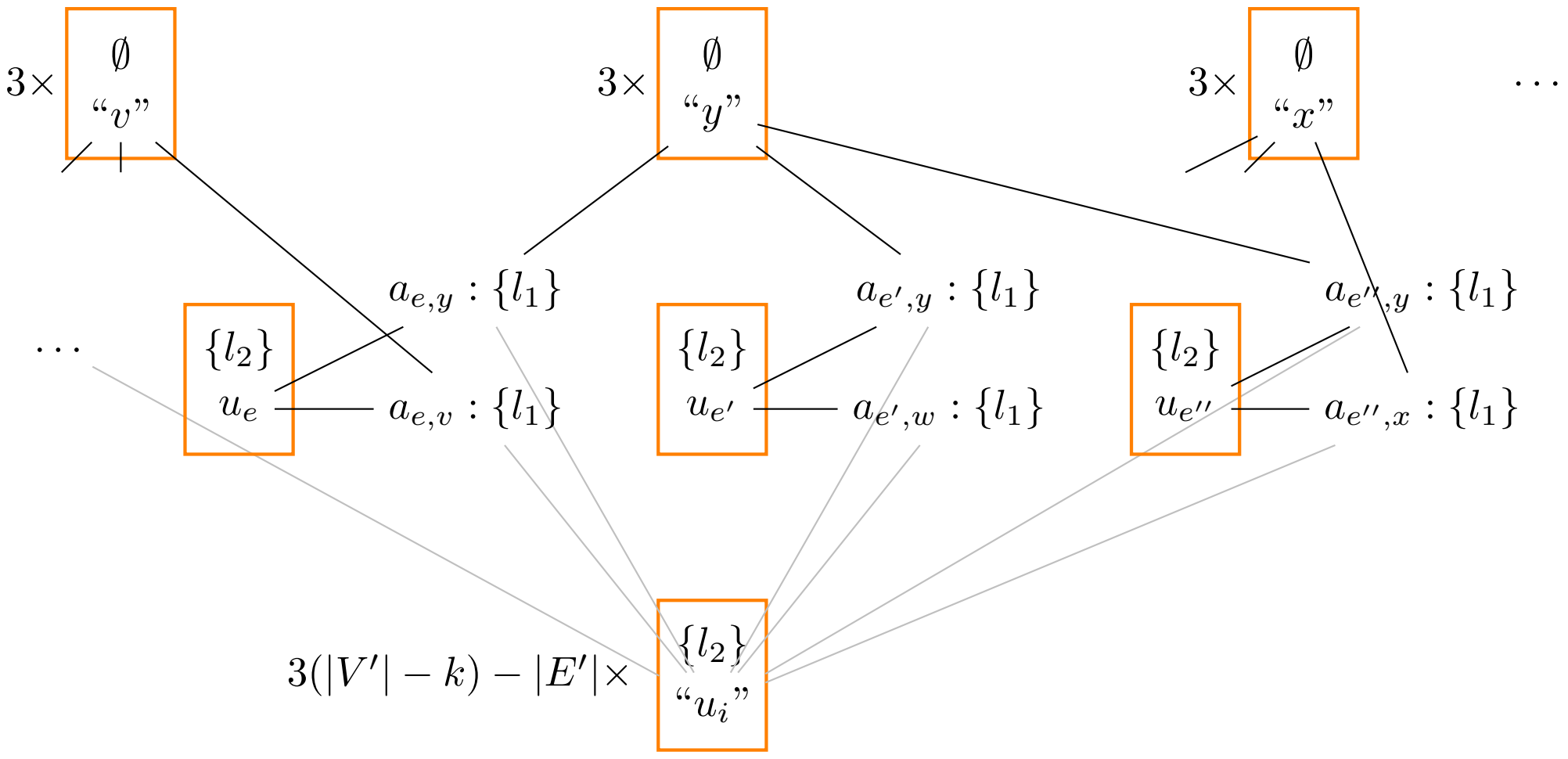
	Compared to \cref{con:AS:nph:1unit2labs}, we change the agents to units and vice versa and change the labeling slightly:
	The agents from \cref{con:AS:nph:1unit2labs} are now units, each of which is in a different house, and each house contains exactly one unit.
	Thus, we now have edge houses $\Hset_E$ with label $l_2$, indifferent houses $\Hset_R$ with label $l_2$, and vertex houses $\Hset_V$ with no label (in contrast to the vertex agents in \cref{con:AS:nph:1unit2labs}, where they have label $l_1$).
	Similarly, the units from \cref{con:AS:nph:1unit2labs} are now agents, each of which has label $l_1$.
	As each house contains one unit, we use house and unit interchangeably in the following.

	More formally: Let $(G'=(V',E'), k)$ be an instance of \prob{Independent Set in Cubic Graphs}, where $G'$ is a cubic graph and $1\leq k\leq \abs{V'}$ is an integer.
	Recall from \cref{con:AS:nph:1unit2labs} that, for
	a cubic graph, we have $\abs{E'}=\frac{3\abs{V'}}{2}$ edges overall and that there can be no independent set if $\frac{\abs{V'}}{2} < k$,
	so that we assume $k \leq \frac{\abs{V'}}{2}$ in the following.
	We construct a housing graph $\HG$ as follows.
	We set the label set to $L=\brcs{l_1, l_2}$ and the house set to $\Hset=\Hset_V\cup \Hset_E\cup \Hset_R$,
	where $\Hset_V=\bigcup_{v \in V'} \Hset_v$ with $\Hset_v= \{H_v^{(1)},H_v^{(2)},H_v^{(3)}\}$ is the set of \emph{vertex houses} in which each house has one unit and no label (i.e.~$\forall \house \in \Hset_V: \labelvec[\house]=(0,0)$),
	$\Hset_E = \brcs{\house_e: e\in E'}$ is the set of \emph{edge houses} in which each house has one unit and the label $l_2$ (i.e.~$\forall \house\in \Hset_E: \labelvec[\house]=(0,1)$),
	and $\Hset_R=\brcs{\house_i: i\in\bcks[3(\abs{V'}-k)-\abs{E'}]}$ is the set of \emph{indifferent houses} in which each house has one unit and the label $l_2$ (i.e.~$\forall \house\in \Hset_R: \labelvec[\house]=(0,1)$; note that the number of indifferent houses is nonnegative, as $3(\abs{V'}-k)-\abs{E'} = 3(\frac{\abs{V'}}{2}-k) \geq 0$). 
	In addition, we add, for each edge $e=\brcs{y,v}\in E'$, the agents $a_{e,y}$ and $a_{e,v}$, each with label $l_1$.
	An agent $a_{e,x}$ approves any unit that is part of any house in $\Hset_R$, the unit of $\house_e \in \Hset_E$, and all units that are part of any of the three houses in $\Hset_x$.
\end{construction}

\begin{proof}[Proof of \subcref{thm:US:nph}{US:nph:1unit2labs}]
	We reduce from the \NP-hard~\cite{Fleischner_2010} problem \prob{Independent Set in Cubic Graphs}
	and obtain a housing graph $\HG$ from an instance $(G'=(V',E'), k)$ of \prob{Independent Set in Cubic Graphs} using \cref{con:US:nph:1unit2labs},
	which can clearly be computed in polynomial time.
	Note that there are two labels overall and that each house has only one unit, so that we will use house and unit interchangeably in the following.
	It remains to prove that $(G'=(V',E'), k)$ has an independent set of size at least $k$ if and only if there is a unit-stable assignment $\pi$ for $\HG$.
	
	\RD{} Let $V^{**}$ be an independent set of size at least $k$.
	We consider $V^*\subseteq V^{**}$ of size exactly $k$, which is clearly an independent set as well.
	For each $v\in V^*$, we assign each of the three agents from $\brcs{a_{e,v}: v\in e}$ arbitrarily to one of the three houses in $\Hset_v$ so that no two agents share a unit.
	After this, for each $e=\brcs{y,v}\in E'$, at most one agent from $\brcs{a_{e,y}, a_{e,v}}$ is already assigned to a unit due to $V^*$ being an independent set.
	Thus, we can and do assign, for each $e=\brcs{y,v}\in E'$, one arbitrary unassigned agent from $\brcs{a_{e,y}, a_{e,v}}$ to edge house $\house_e$.
	After this, $\abs{E'} + 3k $ of the overall $2\abs{E'}=3\abs{V'}$ agents are assigned to units,
	leaving $3(\abs{V'}-k)-\abs{E'}$ agents unassigned.
	We assign these agents to the $3(\abs{V'}-k)-\abs{E'}$ indifferent houses in $\Hset_R$ arbitrarily so that no two agents share a unit.
	After this, each agent is assigned to exactly one unit, and we have a unit-stable assignment $\assign$:
	A house assigned to an agent cannot improve by getting a different agent, as each agent has the same label $l_1$.
	The unassigned houses are exactly the vertex houses from $\bigcup_{x \notin V^*} \Hset_x \subseteq \Hset_V$.
	Suppose towards a contradiction that there is a unit-breaking $\brcs{a, u}$ with an unassigned vertex unit $u\in \Hset_V$.
	Let $\assign' = \{ \brcs{a,u} \} \cup \assign \setminus \{\{a, \assign(a)\}\}$.
	Note that $H(\assign(a))\in \Hset_E\cup \Hset_R$, $\labelass{\assign}{H(\assign(a))} = \labelass{\assign}{a}$, and $\labelass{\assign'}{H(\assign'(a))} = \labelass{\assign'}{a}$.
	Thus, $\Ri(\assign, a) = \Ri((1,1)) = 2 > \Ri(\assign', a) = \Ri((1,0)) = 1$ and $\Si(\assign, a) = \Si((1,1)) = -\frac{1}{2} > \Si(\assign', a)  = \Si((1,0)) = -1$, and hence $\brcs{a, u}$ is not unit-breaking, a contradiction.
	
	\LD{}
	Let $\assign$ be a unit-stable assignment.
	Then all houses from $\Hset_V\cup \Hset_E$ are assigned to an agent,
	as each of these houses has the label $l_2$ that differs from the agents' label $l_1$, in contrast to the units from $\Hset_V$ which have no label, so that each agent clearly prefers to be assigned to a house from $\Hset_V\cup \Hset_E$ and each house from $\Hset_V\cup \Hset_E$ prefers to have an agent assigned, as $\Ri((1,1)) = 2 > \Ri((1,0))=1$ and $\Si((1,1)) = -\frac{1}{2} > \Si((1,0)) = -1$.
	Hence, $3\abs{V'} - \abs{E'} - (3(\abs{V'}-k) - \abs{E'})=3k$ unassigned agents remain overall for the vertex houses from $\Hset_V$ and at most one unassigned agent from $\brcs{a_{e,y}, a_{e,v}}$ for each edge $e=\brcs{y,v}\in E'$.
	Each of these agents is assigned to a vertex house from $\Hset_V$ in $\assign$,
	as the diversity of a vertex house which has no label increases when assigning an agent with label $l_1$ to its unit from $\Ri((0,0))=0$ and $\Si((0,0))$ to $\Ri((1,0)) = 1$ and $\Si((1,0)) = -1$, which is also the case for the agent that would be unassigned otherwise.

	If, for some vertex $v\in V'$, at least one of the three houses in $\Hset_v$ approving all three agents $\brcs{a_{e,v}: v\in e}$
	gets an agent, each of these three houses gets an agent:
	Assume towards a contradiction that there is a $v\in V'$ with $\house,\house'\in \Hset_v$, $\house$ assigned to an agent $a$, and $\house'$ with unit $u'$ unassigned in $\assign$.
	Let $\assign' = \{ \brcs{a, u'} \} \cup \assign \setminus \{\{a,\assign(a)\}\}$.
	Then it holds that $\labelass{\assign}{a} = \labelass{\assign'}{a}$ and hence $\Ri(\assign, a)=\Ri(\assign', a) = \Ri((1,0)) = 1$, $\Si(\assign, a)=\Si(\assign', a) = \Si((1,0)) = -1$ (i.e.~the diversity does not worsen for the agent in $\assign'$ compared to $\assign$) and
	$\Ri(\assign, \house') = \Ri((0,0))  <\Ri(\assign', \house') = \Ri((1,0)) = 1$, and $\Si(\assign, \house')= \Si((0,0)) < \Si(\assign', \house') = \Si((1,0)) = -1$.
	Thus, $\brcs{a, u'}$ is unit-breaking in $\assign$, a contradiction to $\assign$ being unit-stable.
	Therefore, there are exactly $k$ vertices so that, for each vertex $x$ of these vertices, all three vertex houses from $\Hset_x$ get different agents and hence, for each edge $e$ of the three edges with $x\in e$, $a_{e,x}$ is assigned to one house from $\Hset_x$.
	As, additionally, at most one agent per edge $e=\brcs{v,w}$ of the two agents $a_{e,v}$ and $a_{e,w}$ representing the edge is given to a house in $\Hset_V$ (as each edge house from $\Hset_E$ gets an agent),
	these $k$ vertices $\brcs{v\in V': \forall \house \in \Hset_v \text{ an agent is assigned to its unit in }\pi}$ form an independent set in $G'$.
\end{proof}

\begin{construction}[For \subcref{thm:US:nph}{US:nph:3houses}, see~\cref{fig:US:NPh:3houses}]
\label{con:US:nph:3houses}
\NewDocumentCommand{\numInfo}{m m}{
	\draw[decorate, decoration={brace, amplitude=5pt}]
        (#1.north east) -- (#1.south east)
        node[midway, right=3pt] {#2};
}
\begin{figure}[t!]
	\centering
	\begin{tikzpicture}
	\node(hvt) at (6,2) {$\house_v$, $4N+1$ different labels};
	\node(hvu1) at (0,1.5) {$u_x^{(1)}$};
	\node(hvu2) at (4,1.5) {$u_x^{(2)}$};
	\node(hvu3) at (8,1.5) {…};
	\node(hvus) at (12,1.5) {$u_v^*$};
	\draw[draw=\houseColour,thick] ($(hvu1.west|-hvu1.south)+(0pt,-3pt)$) rectangle ($(hvus.south east|-hvt.north)+(0pt,0pt)$);
	\node(ax) at (0,0.5) {$a_x: \brcs{l_{x}}$};
	\node(anxd) at (2,0.5) {$a'_{\neg x}: \brcs{l_{x}'}$};
	\node(axd) at (4,0.5) {$a'_x: \brcs{l_{x}'}$};
	\node(anx) at (6,0.5) {$a_{\neg x}: \brcs{l_{x}}$};
	\node(ano) at (8,0.5) {…};
	\draw (ax) -- (hvu1);
	\draw (anxd) -- (hvu1);
	\draw (axd) -- (hvu2);
	\draw (anx) -- (hvu2);
	\node(astar) at (12,0.5) {$a^*: \brcs{l^*}$};
	\draw (astar) -- (hvus);
	\node(hbt) at (7,-0.5) {$\house_b$, $4N-1$ different labels};
	\node(hbu1) at (2,-1) {$u_1$};
	\node(hbu2) at (5,-1) {$u_2$};
	\node(hbu3) at (6.5,-1) {…};
	\numInfo{hbu3}{Overall only $2N+2$ many}
	\node(hbus) at (12,-1) {$u_b^*$};
	\draw[draw=\houseColour,thick] ($(hbu1.west|-hbu1.south)+(0pt,-3pt)$) rectangle ($(hbus.south east|-hbt.north)+(0pt,0pt)$);
	\draw (astar) -- (hbus);
	\node(af1) at (2,-2) {$a_{C=\{x,y,z\}}: \brcs{l_{C}}$};
	\node(af2) at (5,-2) {$a'_{C=\{x,y,z\}}: \brcs{l'_{C}}$};
	\node(afo) at (7,-2) {…};
	\draw (af1) -- (hbu1);
	\draw (af2) -- (hbu2);
	\numInfo{afo}{Overall $\frac{8N}{3}$ many}
	\node(hct) at (4,-3.5) {$\house_c$, $1$ different label};
	\node(hcu1) at (0,-3) {$u^{C}_x$};
	\node(hcu2) at (3,-3) {$u^{C}_y$};
	\node(hcu3) at (6,-3) {$u^{C}_z$};
	\node(hcuo) at (8,-3) {…};
	\draw[draw=\houseColour,thick] ($(hcu1.west|-hcu1.north)+(0pt,3pt)$) rectangle ($(hct.south-|hcuo.east)+(0pt,0pt)$);
	\draw (af1) -- (hcu1);
	\draw (af1) -- (hcu2);
	\draw (af2) -- (hcu2);
	\draw (af2) -- (hcu3);
	\draw (ax) -- (hcu1);
	\end{tikzpicture}
	\caption{
		Illustrative example for the reduction from the \NP-hard \prob{(2,2)-3SAT} to \prob{Unit-Stable Assignment}, leading to 3 houses, each represented by an orange rectangle.}
	\label{fig:US:NPh:3houses}
\end{figure}
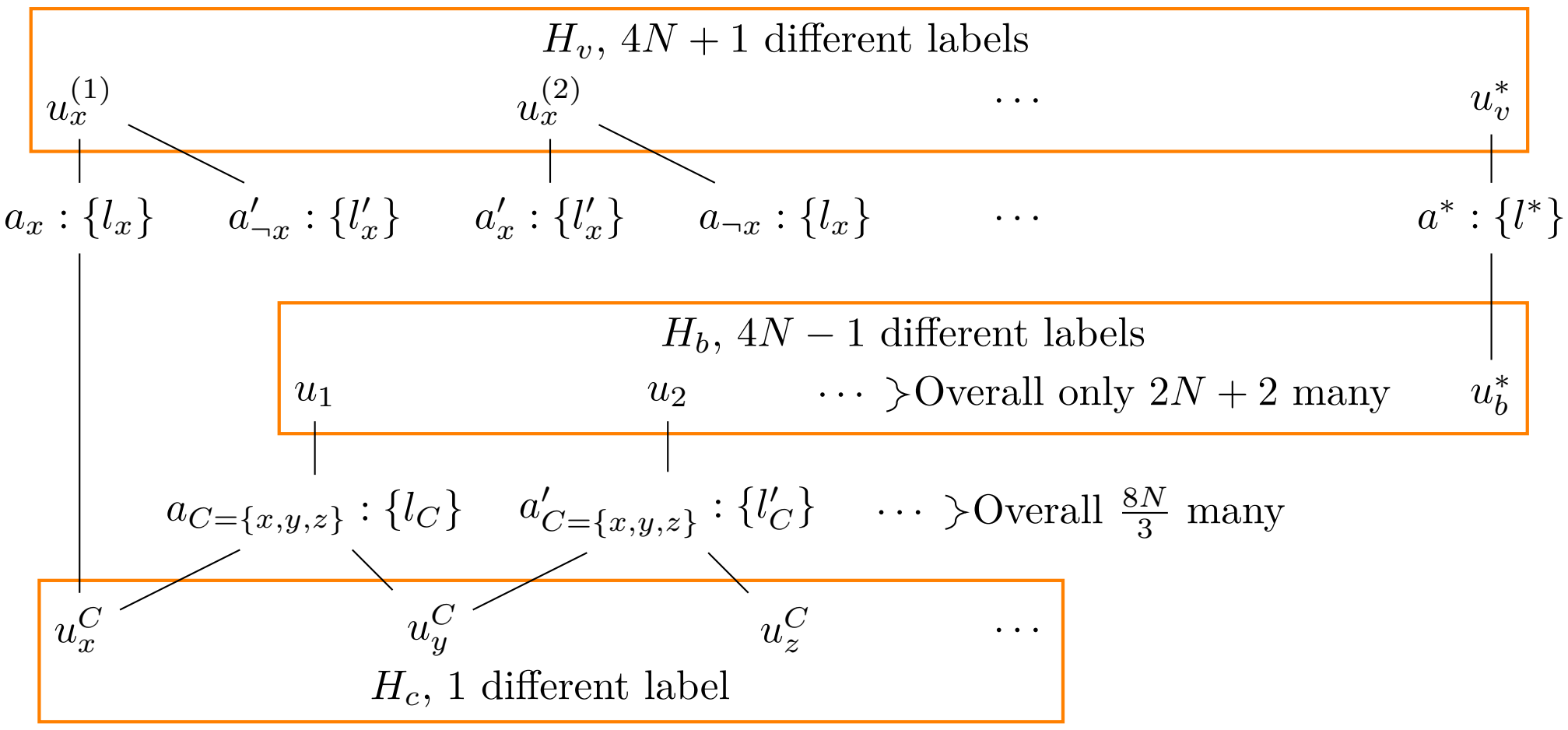
	Let $\phi$ be an instance of \prob{(2,2)-3SAT} with variables $x_1, \dots x_N$ and clauses $C_1, \dots, C_{\frac{4N}{3}}$.
	We construct a housing graph $\HG$ as follows.
	Our label set $\labelset$ contains labels $l_x, l_{x'}$ for each variable $x$, labels $l_C, l'_C$ for each clause $C$, label $l^*$, and $4N+1$ unique labels from $L_u=\brcs{l_i: i\in\bcks[4N+1]}$.

	We add one \emph{variable house} $H_v$ which carries each unique label from $L_u$ once, has one unit $u^*_v$ and, for each variable $x$, two units $u_x^{(1)}$ and $u_x^{(2)}$.
	We add one \emph{clause house} $H_c$ which carries only label $l_1\in L_u$ and has, for each clause $C = \{\ell_1, \ell_2, \ell_3\}$, three units $u^C_{\ell_1},u^C_{\ell_2},u^C_{\ell_3}$.
	As the last house, we add a \emph{breaker house} $H_b$ which carries the labels from $\brcs{l_i: i\in\bcks[4N-1]}\subsetneq L_u$ and which has units $\brcs{u_i: i\in\bcks[2N+2]}\cup\brcs{u^*_b}$.

	For each variable $x$, we add four \emph{literal agents} connecting $H_v$ and $H_c$:
	\begin{itemize}
		\item agent $a_x$ with label $l_x$ and adjacent to $u_x^{(1)}\in H_v$ and $u^{C_i}_{x}\in H_c$, where $C_i$ is an arbitrary clause of the two clauses containing $x$,
		\item agent $a_x'$ with label $l_x'$ and adjacent to $u_x^{(2)}\in H_v$ and $u^{C_j}_{x}\in H_c$ with $x\in C_j, C_j\neq C_i$,
		\item agent $a_{\neg x}'$ with label $l_x'$ and adjacent to $u_x^{(1)}\in H_v$ and $u^{C_o}_{\neg x}\in H_c$, where $C_o$ is an arbitrary clause of the two clauses containing $\neg x$, and
		\item agent $a_{\neg x}$ with label $l_x$ and adjacent to $u_x^{(2)}\in H_v$ and $u^{C_p}_{\neg x}\in H_c$ with $\neg x\in C_p, C_p\neq C_o$.
	\end{itemize}
	In addition, we add, for each clause $C=\brcs{\ell_1,\ell_2,\ell_3}$, two \emph{filler agents}: $a_C$ with unique label $l_C$ and adjacent to $u_{\ell_1}^C, u_{\ell_2}^C$, and $a_C'$ with unique label $l_C'$ and adjacent to $u_{\ell_2}^C, u_{\ell_3}^C$.
	We fix an arbitrary subset $A_b$ of size $2N +2$ of all these $2\frac{4N}{3}=\frac{8N}{3}$ filler agents overall to connect $H_c$ with $H_b$:
	Each of these agents from $A_b$ are, in addition, adjacent to a unit in $H_b\setminus\brcs{u_b^*}$ in such a way that each unit in $H_b\setminus\brcs{u_b^*}$ is adjacent to exactly one agent from $A_b$.
	In addition, we add the \emph{final breaker agent} $a^*$ with label $l^*$, adjacent to $u^*_b\in H_b$ and $u^*_v\in H_v$ and hence connecting $H_b$ with $H_v$.
\end{construction}

In the proof of \subcref{thm:US:nph}{US:nph:3houses}, we will exploit the following about our diversity indices:
\begin{lemma}\label{lem:ULabByReplaceBettDiv}
	For both $\Ri$ and $\Si$, adding a label that is currently not present by removing a label occurring at least twice increases the diversity:
	Let $\labelvec \in \Nzero^\labelset$ with $\labelvec[][l] = 0$ and $\labelvec[][l'] \geq 2$ for $l,l'\in \labelset$, and $\labelvec[*][] \in \Nzero^\labelset$ with $\labelvec[*][l] = 1, \labelvec[*][l'] = \labelvec[][l'] - 1$ and $\forall l''\in\labelset\setminus\{l,l'\}: \labelvec[*][l''] = \labelvec[][l'']$.
	Then $D(\labelvec[*][])>D(\labelvec[][])$ for $D\in\{\Ri, \Si\}$.
\end{lemma}
\begin{proof}
	Clearly, $\Ri(\labelvec[*][]) = \Ri(\labelvec[][])+1$.
  For $\Si$, let $y=\Vert \labelvec[][] \Vert_1^2$ and $x=\Vert \labelvec[][] \Vert_2^2$.
	Then 
  \[
    \Si(\labelvec[*][])=-\frac{x-(\labelvec[][l'])^2+(\labelvec[][l']-1)^2+1}{y}>\Si(\labelvec[][])=-\frac{x}{y},
  \]
  as $-(\labelvec[][l'])^2+(\labelvec[][l']-1)^2+1=-2\labelvec[][l']+2 <0$.
\end{proof}

\begin{lemma}\label{lem:optiDiv}
	If it needs to hold for a $\labelvec \in \Nzero^\labelset$ that $1\leq \Vert \labelvec[][] \Vert_1\leq y$ with $1\leq \abs{\labelset}\leq y$ (e.g.~because a house carries $o$ labels and $y-o$ units), the
	highest diversity under these conditions is reached for both $\Ri$ and $\Si$ if $\Vert \labelvec[][] \Vert_1= y$ and if there is a subset $\labelset'\subseteq \labelset$ of size $y$ so that $\forall l\in \labelset': \labelvec[][l]=1$ and $\forall l\in \labelset\setminus\labelset': \labelvec[][l]=0$.
\end{lemma}
\begin{proof}
	Suppose that there is a diversity-optimal $\labelvec[*][]$ so that there is a label $l\in\labelset$ so that $\labelvec[*][l]\geq 2$ and hence there is a label $l'\in\labelset$ so that $\labelvec[*][l'] = 0$.
	Due to \cref{lem:ULabByReplaceBettDiv}, there is another label vector with higher diversity, a contradiction to $\labelvec[][*]$ being diversity-optimal.
	Thus, it needs to hold that $\forall l\in \labelset: \labelvec[*][l]\leq 1$ for a diversity-optimal $\labelvec[*][l]$.
	Therefore, if $\Vert \labelvec[][] \Vert_1 = k$, the highest diversity is reached if $k$ labels occur once and all other zero times, so that $\Ri(\labelvec[][])=k$ and $\Si(\labelvec[][])=-\frac{1}{k}$.
	As $k$ and $-\frac{1}{k}$ become larger with larger $k\in\mathbb{N}$,
	the highest diversity is reached if $y$ labels occur once and all other occur zero times.
\end{proof}

\begin{proof}[Proof of \subcref{thm:US:nph}{US:nph:3houses}]
	We reduce from \prob{(2,2)-3SAT} and obtain a housing graph $\HG$ from a formula $\phi$ using \cref{con:US:nph:3houses},
	which can clearly be computed in polynomial time.
	Note that
	there are three houses,
	each agent approves at most $3$ units,
	and each unit is approved by at most $3$ agents.
	It remains to prove that $\phi$ is satisfiable if and only if there is a unit-stable assignment $\pi$ for $\HG$.

	\RD{}
	Suppose that $\phi$ is satisfiable.
	We construct an assignment $\assign$ as follows.
	If variable $x$ is set to true, we assign $a'_{\neg x}$ to $u_x^{(1)}\in H_v$ and $a_{\neg x}$ to $u_x^{(2)}\in H_v$.
	Otherwise, we assign $a_{x}$ to $u_x^{(1)}\in H_v$ and $a_{x}'$ to $u_x^{(2)}\in H_v$.
	In both cases, we assign $a^*$ to $u_v^*$.
	Thus, $\Ri(\assign, H_v) = 6N + 2$ and $\Si(\assign, H_v) = -\frac{1}{6N + 2}$.

	For each clause $C = \{\ell_1, \ell_2, \ell_3\}$, we pick a satisfied literal.
	Let it be, without loss of generality, $\ell_1$.
	We assign the filler agents $a_C, a_C'$ arbitrarily to units $u^C_{\ell_2}$ and $u^C_{\ell_3}$ (so that both units get an agent)
	and we assign to $u^C_{\ell_1}$ the unique agent of the two literal agents $a_{\ell_1}, a_{\ell_1}'$ that approves this unit---note that this agent has not been assigned to a unit in $H_v$, as only agents representing literals that evaluate to false are assigned to units in $H_v$.
	Therefore, $H_c$ contains $4N+1$ labels in $\assign$ and $\Ri(\assign, H_c) = 4N+1$ and $\Si(\assign, H_c) = -\frac{1}{4N + 1}$.

	Thus, no unassigned agents remain for $H_b$ which therefore only has the labels it already carries and hence $\Ri(\assign, H_b) = 4N-1$ and $\Si(\assign, H_b) = -\frac{1}{4N - 1}$.

	This assignment is unit-stable:
	$H_v$ and $H_c$ cannot improve their diversity due to \cref{lem:optiDiv}, as they already achieve the highest possible one by having an agent assigned to each unit with a label different from the labels the house carries and different from the labels the other agents assigned to a unit of the house have.
	For the breaker house $H_b$, assume that there is a unit-breaking pair $\brcs{a, u}$ with $u\in H_b$ and let $\assign' = \{ \brcs{a, u} \} \cup \assign \setminus \{\{a,\assign(a)\}\}$ so that $\labelass{\assign'}{a} = \labelass{\assign'}{H_b}$.
	
	If $a$ being a filler agent from $A_b$ (the agents of which all have a unique label),
	$\labelass{\assign}{a} = \labelass{\assign}{H_c}$ and hence
	$\Ri(\assign, a) = 4N + 1  > \Ri(\assign', a) = 4N$, and $\Si(\assign, a)= -\frac{1}{4N+1} > \Si(\assign', a) = -\frac{1}{4N}$, a contradiction to $\brcs{a, u}$ being unit-breaking, as $a$ is worse off in $\assign'$.
	If $a=a^*$ and hence $u=u_b^*$,
	$\labelass{\assign}{a} = \labelass{\assign}{H_v}$ and hence
	$\Ri(\assign, a) = 6N + 2  > \Ri(\assign', a) = 4N$, and $\Si(\assign, a)= -\frac{1}{6N+2} > \Si(\assign', a) = -\frac{1}{4N}$, again a contradiction. 
	Thus, there is no unit-breaking pair and the assignment is unit-stable.

	\LD{}
	Let $\assign$ be a unit-stable assignment.
	First, note that, due to \cref{lem:optiDiv}, $\Ri(\assign, H_b)\leq 6N+2,\Si(\assign, H_b)\leq -\frac{1}{6N+2}$
	and $\Ri(\assign, H_c)\leq 4N+1,\Si(\assign, H_c)\leq -\frac{1}{4N+1}$.

	\emph{First claim:} We first claim that $H_v$ has $6N+1$ distinct labels overall in $\assign$ and hence, for each $x$, each label from $\{l_x, l_x'\}$ occurs once and therefore either both $a_x$ and $a_x'$ are assigned and $a_{\neg x}$ and $a_{\neg x}'$ are not assigned to a unit in $H_v$ or vice versa.
	Suppose towards a contradiction that there is an $l_x$ or $l'_x$ not occurring in $H_v$ in $\assign$.
	Let it be $l_x$ in this and the next paragraph ($l_x'$ works analogous by replacing $l_x$ with $l_x'$, $a'_{\neg x}$ with $a_x$ and vice versa, $a'_x$ with $a_{\neg x}$ and vice versa).
	Then the units $u_x^{(1)},u_x^{(2)}$ are either given to $a_{\neg x}'$ and $a_{x}'$, respectively, or one of these two units is unassigned.
	If both units are assigned to $a_{\neg x}'$ and $a_{x}'$ or unit $u_x^{(1)}$ is unassigned,
	consider the pair $\{a_x, u_x^{(1)}\}$ and $\assign' = \{ \{a_x, u_x^{(1)}\} \} \cup \assign \setminus \{\{\assign(u_x^{(1)}), u_x^{(1)}\}, \{a_x, \assign(a_x)\}\}$;
	otherwise (i.e.~$u_x^{(2)}$ is unassigned and $u_x^{(1)}$ is assigned), consider $\{a_{\neg x}, u_x^{(2)}\}$ and $\assign' = \{ \{a_{\neg x}, u_x^{(2)}\} \} \cup \assign \setminus \{\{a_{\neg x}, \assign(a_{\neg x})\}\}$.
	In both cases, we have the following, with $a\in\{a_x, a_{\neg x}\}$:

	It holds due to \cref{lem:UniqLabIncrDiv} and \cref{lem:ULabByReplaceBettDiv} that $D(\assign', H_v)> D(\assign, H_v$ for $D\in\brcs{\Ri,\Si}$.
	In addition, $a$ is also not worse off in $\assign'$ than in $\assign$:
	If $a$ is unassigned in $\assign$, it clearly prefers $\assign'$ over $\assign$.
	Otherwise, $a$ is assigned to a unit in $H_v$ and $\Ri(\assign, a)\leq 4N+1,\Si(\assign, a)\leq -\frac{1}{4N+1}$.
	For $\labelass{\assign'}{H_v}$,
	let $a$ be the number of variables $x$ so that one label from $\{l_x,l_{x'}\}$ occurs once and the other zero times,
	$b$ be the number of variables $x$ so that one label from $\{l_x,l_{x'}\}$ occurs twice and the other zero times,
	and $c$ the number of variables so that each label from $\{l_x,l_{x'}\}$ occurs once.
	Then $\Ri(\assign, a)\leq 4N+1\leq \Ri(\assign', a) = 4N+1 + a+b+2c$.
	For $\Si$, let $x=4N+1, y=a+2b+2c$, then the following holds:
	\begin{align*}
		\Si(\assign', a) = -\frac{x + y+2b}{(x+y)^2} \geq {}& \Si(\assign, a) = -\frac{1}{x} \iff x^2+xy+2bx \leq (x+y)^2 \\
		\iff 0  \leq {}& xy+y^2-2bx = y^2+x(y-2b) = y^2+x(a+2c), 
	\end{align*}
	which is true, as $x,y,a,c$ are nonnegative. Thus, there is a unit-breaking pair, a contradiction.
	Hence, for each $x$, each label from $\{l_x, l_x'\}$ occurs once.

	Furthermore, the final breaker agent $a^*$ needs to be assigned to $u_v^*$.
	Suppose towards contradiction that $a^*$ is not assigned to $u_v^*$ in $\assign$.
	If $a^*$ is unassigned in $\assign$, then clearly $\{a^*, u_v^*\}$ is unit-breaking.
	If $a^*$ is assigned in $\assign$, then it is assigned to $u_b^*$ and hence consider $\assign' = \{ \{a^*, u_v^*\} \} \cup \assign \setminus \{\{ a^*, u_b^*\}\}$.
	$H_v$ prefers $\assign'$ over $\assign$ due to \cref{lem:UniqLabIncrDiv}, and
	$\Ri(\assign', a^*)=6N+2 \geq \Ri(\assign, a^*)=\Ri(\assign, H_b)$ and
	$\Si(\assign', a^*)=-\frac{1}{6N+2} \geq \Si(\assign, a^*)=\Si(\assign, H_b)$.
	Thus, $\{a^*, u_v^*\}$ is unit-breaking, a contradiction.
	This proves the claim.

	\emph{Second claim:} Next, we claim that $H_b$ has no agents assigned to its units.
	Because of the first claim, we know that $a^*$ is not assigned to $u_b^*$ in $H_b$.
	Suppose towards a contradiction that $i$ of the other $2N+2$ units of $H_b $ are assigned to agents, with $0<i\leq 2N+2$.
	As each unit is approved by exactly one agent from $A_b$ and no two agents from $A_b$ have the same label, it follows that $\Ri(\assign,H_b)=4N-1+i$ and $\Si(\assign,H_b)=-\frac{1}{4N-1+i}$.
	First, assume that $i<2N+2$ and 
	let $a\in A_b$ be an agent adjacent to an unassigned unit $u\in H_b$.
	Clearly, $\{a,u\}$ is unit-breaking if $a$ is unassigned in $\assign$.
	If $a$ is assigned, it is assigned to a unit in $H_c$.
	Consider $\assign' = \{ \{a, u\} \} \cup \assign \setminus \{\{ a, \assign(a)\}\}$.
	Then $D(\assign', H_b)>D(\assign, H_b)$ for $D\in\{\Ri,\Si\}$ due to \cref{lem:UniqLabIncrDiv} and $\Ri(\assign', a)=4N-1+i+1\geq 4N+1\geq \Ri(\assign, a), \Si(\assign', a)=-\frac{1}{4N-1+i+1}\geq -\frac{1}{4N+1} \geq \Si(\assign, a)$.
	Thus, $\{a, u\}$ is unit-breaking, a contradiction.
	If $i=2N+2$ and hence all agents from $A_b$ are assigned to units in $H_b$, consider $\assign'= \{ \{a^*, u_b^*\} \} \cup \assign \setminus \{\{ a^*, u_v^*\}\}$.
	Then $\Ri(\assign', a^*)=6N+2 = \Ri(\assign, a), \Si(\assign', a)=-\frac{1}{6N+2}= \Si(\assign, a)$ and
	$D(\assign', H_b)> D(\assign, H_b)$ due to \cref{lem:UniqLabIncrDiv}, so that $\{a^*, u_b^*\}$ is unit-breaking, a contradiction.
	This proves the second claim.

	\emph{Third claim:} Next, we claim that all agents from $A_b$ need to be assigned to a unit in $H_c$. Suppose towards a contradiction that there is an unassigned $a\in A_b$ adjacent to $u\in H_b$ and consider $\assign'=\{ \{a, u\} \} \cup \assign$. Then $a$ clearly prefers $\assign'$ and $H_b$ prefers $\assign'$ due to \cref{lem:UniqLabIncrDiv}, a contradiction to $\assign$ being unit-stable.
	This proves this third claim.

	\emph{Fourth claim:}
	Finally, we claim that $H_c$ needs to have $4N+1$ unique labels.
	Assume towards a contradiction that $H_c$ does not have that many unique labels.
	Recall that all agents from $A_b$ need to be assigned to units in $H_c$ due to the third claim and hence $\forall a\in A_b: \labelass{\assign}{a} = \labelass{\assign}{H_c}$,
	and consider $\brcs{a, u}$ with $a\in A_b$ approving $u\in H_b$, and
	let $\assign' = \{ \{a, u\} \} \cup \assign \setminus \{\{ a,\pi(a)\}\}$.
	Then $D(\assign', H_b)>D(\assign, H_b)$ for $D\in\{\Ri,\Si\}$ due to \cref{lem:UniqLabIncrDiv}, so that $H_b$ is better off, but the question remains whether $a$ is not worse off.
	If only $4N-i$ units of $H_c$ with $i\geq 1$ are assigned to agents, $\Ri(\assign, a)= 4N+1-i \leq \Ri(\assign', a)=4N$ and $\Si(\assign, H_c)\leq - \frac{1}{4N+1-i}$ due to \cref{lem:optiDiv} and thus $\Si(\assign, H_c) \leq - \frac{1}{4N}=\Si(\assign', a)$, so that $\{a, u\}$ is unit-breaking, a contradiction.
	If all $4N$ units of $H_c$ are assigned to agents, note that each label can occur at most twice.
	Thus, let $i$ be the number of labels occurring twice in $H_c$ in assignment $\assign$ (with $i\geq 1$ due to the assumption) and $4N+1-2i$ the number of labels occurring once. Then $\Ri(\assign, H_c)= 4N+1-i$ and $\Si(\assign, H_c)=-\frac{4N+1+2i}{(4N+1)^2}$.
	Then
	$\Ri(\assign', a)= 4N\geq \Ri(\assign, a)= 4N+1-i$ and
	$\Si(\assign', a)=-\frac{1}{4N} > \Si(\assign, a)=-\frac{4N+1+2i}{(4N+1)^2}$, as
	\begin{align*}
		-\frac{1}{4N} > -\frac{4N+1+2i}{(4N+1)^2}
	\iff{}&	(4N+1)^2 = 16N^2+8N+1  < 16N^2+4N+8Ni\\
	\iff{}& 1 < -4N+8Ni,
	\end{align*}
	which is true as $-4N+8Ni\geq -4N+8N = 4N > 1$.
	Thus, $\{a, u\}$ is unit-breaking in this case as well, a contradiction.
	This proves this fourth claim.

	We construct a variable assignment for $\phi$ from $\assign$ by setting a variable $x$ to false if $a_x$ and $a_x'$ are assigned to units in $H_v$ and $a_{\neg x}$ and $a_{\neg x}'$ are not assigned to units in $H_v$, and to true if $a_{\neg x}$ and $a_{\neg x}'$ are assigned to units in $H_v$ and $a_x$ and $a_x'$ are not assigned to units in $H_v$---note that one of the two cases is true due to the first claim.
	Let $A_o = \{a_{\ell}, a'_{\ell}: \ell \text{ is set to true}\}$ be the set of agents that are not assigned to $H_v$ and hence are true in the constructed variable assignment.
	Due to the fourth claim, each unit of $H_c$ is assigned to an agent in $\pi$.
	Therefore, for each clause $C=\{\ell_1,\ell_2,\ell_3\}$, each unit from $\{u_{\ell_1}^C, u_{\ell_2}^C, u_{\ell_3}^C\}$ is assigned to an agent.
	As there are only two filler agents per clause, one agent from $A_o$ is assigned to one of the three units and hence one literal of $\{\ell_1,\ell_2,\ell_3\}$ evaluates to true.
	Therefore, every clause $C=\{\ell_1,\ell_2,\ell_3\}$ is satisfied by our constructed variable assignment.
\end{proof}

\begin{construction}[For \subcref{thm:US:nph}{US:nph:Nu1}, see~\cref{fig:US:NPh:Nu1}]
\label{con:US:nph:Nu1}
\NewDocumentCommand{\houseBoxI}{m m m m}{
	\node(#1t) at (#2) {#3};
	\node(#1u) at ($(#2)-(0,0.5)$) {#4};
	\draw[draw=\houseColour,thick] ($(#1t.north-|#1t.west)+(0pt,0pt)$) rectangle ($(#1u.south-|#1t.east)+(0pt,0pt)$);
}
\NewDocumentCommand{\addAgent}{m m m m o}{
	\node(#1) at (#2) {#3};
	\draw (#1) -- (#4);
	\IfValueT{#5}{
		\draw (#1) -- (#5);
	}
}
\begin{figure}[t!]
	\centering
	\begin{tikzpicture}
	\houseBoxI{hxh3}{0,2}{$\house_{x,3}, \{\labdiamond, \labtriangle, \labtriangledow\}$}{$u_{x,3}$}
	\houseBoxI{hxh1}{3,2}{$\house_{x,1}, \{\labdiamond\}$}{$u_{x,1}$}
	\houseBoxI{nhxh3}{10,2}{$\house_{\neg x,3}, \{\labdiamond, \labtriangle, \labtriangledow\}$}{$u_{\neg x,3}$}
	\houseBoxI{nhxh1}{7,2}{$\house_{\neg x,1}, \{\labdiamond\}$}{$u_{\neg x,1}$}
	\node(hxtp) at (3,-1) {$\house_{x}, \{\}$};
	\node(hxuh3p) at (0,-1.5) {$u_{x,b}''$};
	\node(hxuh1p) at (1,-1.5) {$u_{x,b}'$};
	\node(hxup) at (2,-1.5) {$u_{x}$};
	\node(hxudp) at (3,-1.5) {$u_{x}'$};
	\node(hxusp) at (4,-1.5) {$u_{x}^*$};
	\draw[draw=\houseColour,thick] ($(hxtp.north-|hxuh3p.west)+(0pt,0pt)$) rectangle ($(hxuh3p.south-|hxusp.east)+(0pt,0pt)$);
	\node(hxtn) at (7,-1) {$\house_{\neg x}, \{\}$};
	\node(hxuh3n) at (10 ,-1.5) {$u_{\neg x,b}''$};
	\node(hxuh1n) at (9,-1.5) {$u_{\neg x,b}'$};
	\node(hxun) at (8,-1.5) {$u_{\neg x}$};
	\node(hxudn) at (7,-1.5) {$u_{\neg x}'$};
	\node(hxusn) at (6,-1.5) {$u_{\neg x}^*$};
	\draw[draw=\houseColour,thick] ($(hxtn.north-|hxusn.west)+(0pt,0pt)$) rectangle ($(hxusn.south-|hxuh3n.east)+(0pt,0pt)$);
	\addAgent{ah3}{0,0}{$a_{x,3}: \{\labcirc\}$}{hxh3u}[hxuh3p]
	\addAgent{ah1}{2,0}{$a_{x,1}: \{\labsquare\}$}{hxh1u}[hxuh1p]
	\addAgent{ah3n}{10,0}{$a_{\neg x,3}: \{\labcirc\}$}{nhxh3u}[hxuh3n]
	\addAgent{ah1n}{8,0}{$a_{\neg x,1}: \{\labsquare\}$}{nhxh1u}[hxuh1n]
	\addAgent{ah1s}{5,-2.5}{$a_x^*: \{\labdiamond\}$}{hxusp}[hxusn]
	\addAgent{axc}{1,-2.5}{$a_x: \{\labtriangle\}$}{hxup}
	\addAgent{axcd}{3,-2.5}{$a_x': \{\labtriangledow\}$}{hxudp}
	\addAgent{axcn}{9,-2.5}{$a_{\neg x}: \{\labtriangle\}$}{hxun}
	\addAgent{axcdn}{7,-2.5}{$a_{\neg x}': \{\labtriangledow\}$}{hxudn}
	\node(hctn) at (0,-4) {$\house_{C_1=\{\ell_1,\ell_2,\ell_3\}}, \{\}$};
	\node(hcl1) at (-1 ,-4.5) {$u^{C_1}_{\ell_1}$};
	\node(hcl2) at (0,-4.5) {$u^{C_1}_{\ell_2}$};
	\node(hcl3) at (1,-4.5) {$u^{C_1}_{\ell_3}$};
	\node(hcb) at (2,-4.5) {$u^{C_1}_b$};
	\draw[draw=\houseColour,thick] ($(hctn.north-|hcl1.west)+(0pt,0pt)$) rectangle ($(hcl1.south-|hcb.east)+(0pt,0pt)$);
	\houseBoxI{hcb}{4,-4}{$\house_{C_1, b}, \{\}$}{$u_{C_1,b}$}
	\addAgent{acb}{3,-5.5}{$a_{C_1,b}: \{\labdiamond\}$}{hcbu}[hcb]
	\addAgent{acl1}{-1,-5.5}{$a_{\ell_1}$}{hcl1}
	\addAgent{acl2}{0,-5.5}{$a_{\ell_2}$}{hcl2}
	\addAgent{acl3}{1,-5.5}{$a_{\ell_3}$}{hcl3}
	\node(hctnt) at (7,-4) {$\house_{C_2=\{\ell_1,\ell_4,\ell_5\}}, \{\}$};
	\node(hcl1t) at (6 ,-4.5) {$u^{C_2}_{\ell_1}$};
	\node(hcl2t) at (7,-4.5) {$u^{C_2}_{\ell_4}$};
	\node(hcl3t) at (8,-4.5) {$u^{C_2}_{\ell_5}$};
	\node(hcbt) at (9,-4.5) {$u^{C_2}_b$};
	\draw[draw=\houseColour,thick] ($(hctnt.north-|hcl1t.west)+(0pt,0pt)$) rectangle ($(hcl1t.south-|hcbt.east)+(0pt,0pt)$);
	\houseBoxI{hcbt}{11,-4}{$\house_{C_2, b}, \{\}$}{$u_{C_2,b}$}
	\addAgent{acbt}{10,-5.5}{$a_{C_2,b}: \{\labdiamond\}$}{hcbtu}[hcbt]
	\addAgent{acl1t}{6,-5.5}{$a_{\ell_1}'$}{hcl1t}
	\addAgent{acl2t}{7,-5.5}{$a_{\ell_4}$}{hcl2t}
	\addAgent{acl3t}{8,-5.5}{$a_{\ell_5}$}{hcl3t}
	\end{tikzpicture}
	\caption{
		Illustrative example for the reduction from the \NP-hard \prob{(2,2)-3SAT} to \prob{Unit-Stable Assignment}, leading to each unit being approved by one agent. A house is represented by an orange rectangle.}
	\label{fig:US:NPh:Nu1}
\end{figure}
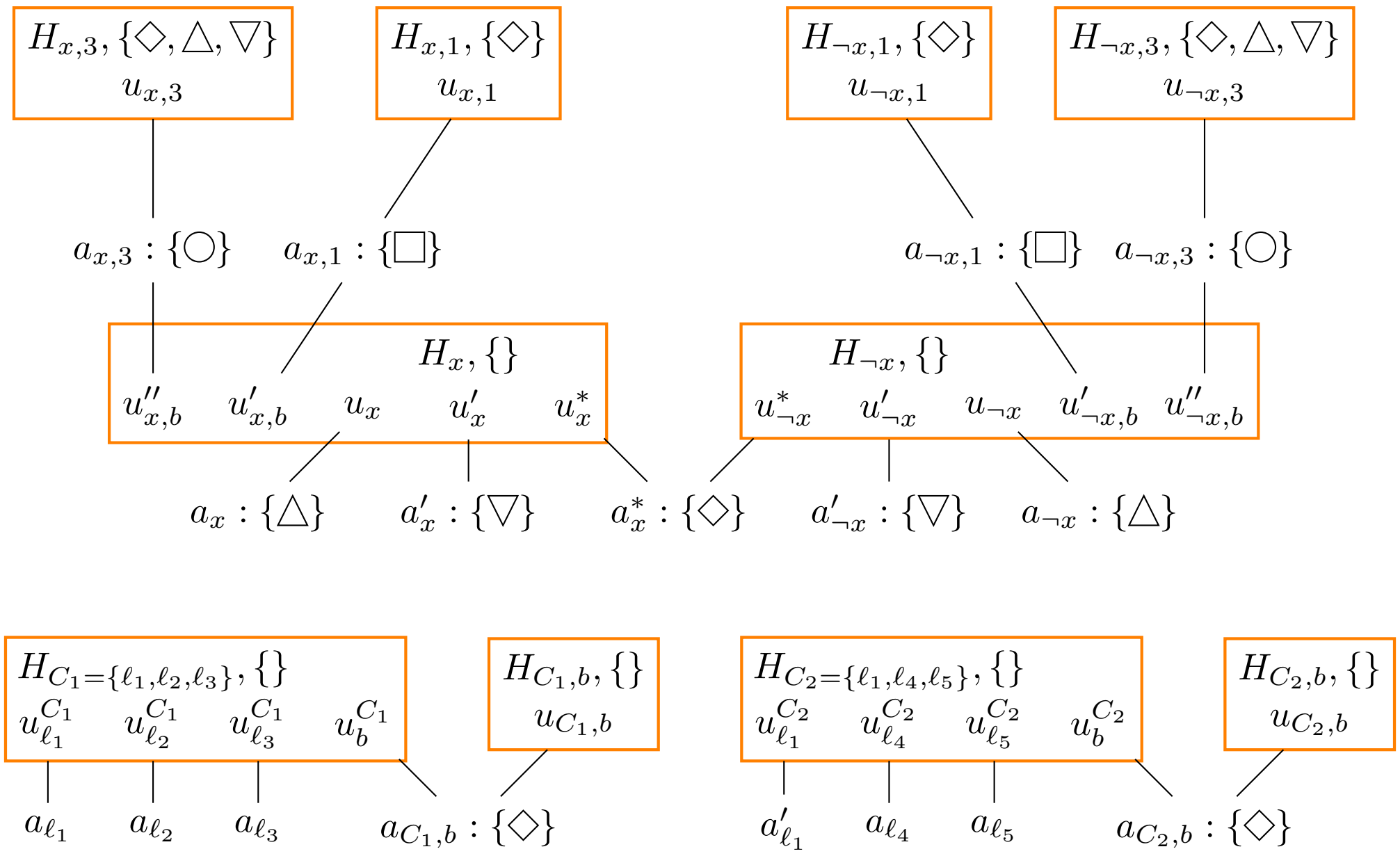
	Let $\phi$ be an instance of \prob{(2,2)-3SAT} with variables $x_1, \dots x_N$ and clauses $C_1, \dots, C_{\frac{4N}{3}}$,
	from which
	we construct a housing graph $\HG$ as follows.
	
	We set our label set $\labelset$ to $\{\labdiamond, \labsquare, \labcirc, \labtriangle, \labtriangledow\}$.
	For each variable $x$,
	we add a variable gadget, consisting of six houses:
	the \emph{selection houses} $\house_{x} = \{u_{x,b}'', u_{x,b}', u_x, u_x',u_x^*\}$ and $\house_{\neg x} = \{u_{\neg x,b}'', u_{\neg x,b}', u_{\neg x}, u_{\neg x}',u_{\neg x}^*\}$ carrying no label (i.e.~$\labelvec[\house_{x}]=\labelvec[\house_{\neg x}]=\emptyset$),
	and four \emph{literal competitor houses}
	$\house_{\ell,3} = \{u_{\ell,3}\}$
	with $\labelvec[\house_{\ell,3}]=\brcs{\labdiamond, \labtriangle, \labtriangledow}$
	and $\house_{\ell,1} = \{u_{\ell,1}\}$ with $\labelvec[\house_{\ell,1}] = \{\labdiamond\}$, with $\ell\in\{x,\neg x\}$.
	For each $\ell \in \{x, \neg x\}$, we also add the \emph{literal breaking agent} $a_{\ell, 3}$ with $\labelvec[a_{\ell, 3}] = \{\labcirc\}$ and adjacent to $u_{\ell, 3}\in \house_{\ell,3}$ and to $u_{\ell,b}''\in H_{\ell}$,
	and the \emph{literal breaking agent} $a_{\ell, 1}$ with $\labelvec[a_{\ell, 1}]=\{\labsquare\}$ and adjacent to $u_{\ell, 1}\in \house_{\ell,1}$ and to $u_{\ell,b}'\in H_{\ell}$.
	Furthermore, for each variable $x$, we add one \emph{variable breaking agent} $a_x^*$ with $\labelvec[a_x^*]=\{\labdiamond\}$ and connecting $H_{x}$ and $H_{\neg x}$, as it is adjacent to $u_x^*\in H_x$ and to  $u_{\neg x}^*\in H_{\neg x}$.

	For each clause $C = \{\ell_1, \ell_2, \ell_3\}$,
	add a clause gadget, consisting of \emph{clause house} $\house_C = \{u_{\ell_1}^{C}, u_{\ell_2}^{C}, u_{\ell_3}^{C}, u_b^C\}$ and the \emph{clause competitor house} $H_{C,b}=\{u_{C,b}\}$ with $\labelvec[\house_C]=\labelvec[\house_{C,b}]=\emptyset$.
	A \emph{clause breaker agent} $a_{C,b}$ with $\labelvec[a_{C,b}]=\{\labdiamond\}$ connects $\house_C$ with $H_{C,b}$, as it is adjacent to $u_{C,b} \in H_{C,b}$ and to $u_b^C\in \house_C$.

	Finally, we connect the variable and clause gadgets.
	For each literal $\ell$, let $C_i$ and $C_j$ be the two clauses containing the literal $\ell$ with $i<j$.
	Then, we add two \emph{literal agents} $a_{\ell}$ with $\labelvec[a_{\ell}]=\{\labtriangle\}$ and adjacent to $u_{\ell}\in \house_{\ell}$ and to $u_{\ell}^{C_i}$, and $a_{\ell}'$ with $\labelvec[a_{\ell}']=\{\labtriangledow\}$ and adjacent $u_{\ell}'\in \house_{\ell}$ and to $u_{\ell}^{C_j}$.
\end{construction}

\begin{proof}[Proof of \subcref{thm:US:nph}{US:nph:Nu1}]
	We reduce from \prob{(2,2)-3SAT} and obtain a housing graph $\HG$ from a formula $\phi$ using \cref{con:US:nph:Nu1},
	which can clearly be computed in polynomial time.
	Note that
	each unit is approved by one agent, each agent approves two units,
	at most five agents approve a unit of any given house, and there are five labels.

	Before we prove the correctness, note the following fact that we will exploit later:
	For each house $H_C$, $\Ri(\assign, H_C)\geq 2$
	and $\Si(\assign, H_c)> -1$ if $a_{C,b}$ is assigned to $u_{b}^C$ and at least one literal agent is assigned to one of the units of $\house_C$ in an assignment $\assign$, which we prove next.
	Note that $\labelass{\assign}{H_c}_{\labsquare} = \labelass{\assign}{H_c}_{\labcirc}=0$, as no agent with such a label approves a unit in $H_c$,
	and $\labelass{\assign}{H_c}_{\labdiamond} = 1$ due to $a_{C,b}$.
	Regarding $\labtriangle$ and $\labtriangledow$, there are several cases if at least one literal agent is assigned to a unit in $\house_C$:
	\begin{itemize}
		\item $\labelass{\assign}{H_c}_{l_1} = i\geq 1$ and $\labelass{\assign}{H_c}_{l_2} =0 $ with $l_1,l_2\in\{\labtriangle,\labtriangledow\}$ and hence $\Ri(\assign, H_c)=2 \geq 2$ and $\Si(\assign, H_c)=-\frac{i^2+1}{(i+1)^2} > -1$,
		\item $\labelass{\assign}{H_c}_{l_1} = 2$ and $\labelass{\assign}{H_c}_{l_2} =1$ with $l_1,l_2\in\{\labtriangle,\labtriangledow\}$ and hence $\Ri(\assign, H_c)=3 \geq 2$ and $\Si(\assign, H_c)=-\frac{4+1+1}{16} > -1$, or
		\item $\labelass{\assign}{H_c}_{\labtriangle} = \labelass{\assign}{H_c}_{\labtriangledow} =1$ and hence $\Ri(\assign, H_c)=3 \geq 2$ and $\Si(\assign, H_c)=-\frac{1}{3} > -1$.
	\end{itemize}
	Thus, $\Ri(\assign, H_c)\geq 2$ and $\Si(\assign, H_c)> -1$ holds under these conditions, later referred to as the \emph{basic observation}.
	In the following, we call a house \emph{full} if and only if each unit of the house is assigned to the only agent approving it, and \emph{empty} if no unit is assigned to an agent.

	\RD{}
	Suppose that $\phi$ is satisfiable.
	We construct an assignment $\assign$ as follows.
	If variable $x$ is set to true, we make $\house_{\neg x}$, $\house_{x,3}$, $\house_{x,1}$ full and let $\house_x$, $\house_{\neg x,3}$, $\house_{\neg x,1}$ be empty.
	Analogously, if variable $x$ is set to false,
	we make $\house_{x}$, $\house_{\neg x,3}$, $\house_{\neg x,1}$ full and let $\house_{\neg x}$, $\house_{x,3}$, $\house_{x,1}$ be empty.
	Thus, if literal $\ell$ is true and $\neg \ell$ false,
	$\Ri(\assign, H_{\neg \ell}) = 5, \Si(\assign, H_{\neg \ell}) = -\frac{1}{5}$,
	$\Ri(\assign, H_{\ell,1})=2, \Si(\assign, H_{\ell,1})=-\frac{1}{2}$,
	$\Ri(\assign, H_{\ell,3})=4, \Si(\assign, H_{\ell,1})=-\frac{1}{4}$,
	$\Ri(\assign, H_{\neg \ell,1}) =  1, \Si(\assign, H_{\neg \ell,1})=-1$,
	$\Ri(\assign, H_{\neg \ell,3}) = 3, \Si(\assign, H_{\neg \ell,3}) = -\frac{1}{3}$, and
	$\Ri(\assign, H_{\ell}) = 0, \Si(\assign, H_{\ell})= -2$.
	For each clause $C = \{\ell_1, \ell_2, \ell_3\}$, let $C_f\subseteq C$ be the satisfied literals and hence $\abs{C_f}\geq 1$.
	For each $\ell\in C_f$, we assign the one literal agent that approves this unit to $u_{\ell}^C \in H_C$---note that this agent has not been assigned to a unit in $H_{\ell}$, as only agents representing literals that evaluate to false are assigned to units in $H_{\ell}$.
	In addition, we assign $a_{C,b}$ to $u_b^C\in H_C$.
	Thus, no unassigned agents remain for $H_{C,b}$ which therefore has no label and hence $\Ri(\assign, H_{C,b}) = 0$ and $\Si(\assign, H_{C,b}) = -2$.

	This assignment is unit-stable:
	For each literal $\ell$ that evaluates to false, we have the following.
	$H_{\ell}$ is full and cannot improve its diversity due to \cref{lem:optiDiv}.
	$\{a_{\ell, 3}, u_{\ell, 3}\}$ and $\{a_{\ell, 1}, u_{\ell, 1}\}$ are not unit-breaking, as $\assign(a_{\ell,3})\in H_{\ell},\assign(a_{\ell,1})\in H_{\ell}$ and thus
	$\Ri(\assign, a_{\ell,3})=\Ri(\assign, a_{\ell,1})=5,
	\Si(\assign, a_{\ell,3})=\Si(\assign, a_{\ell,1})=-\frac{1}{5}$, but it holds for any assignment $\pi'$ that $\Ri(\assign', H_{\ell,3})\leq 4, \Si(\assign', H_{\ell,3})\leq -\frac{1}{4}$ and $\Ri(\assign', H_{\ell,1})\leq 2, \Si(\assign', H_{\ell,1})\leq -\frac{1}{2}$ due to \cref{lem:optiDiv}, so that $a_{\ell, 3}$ and $a_{\ell, 1}$ do not want to leave their assigned unit.

	For each literal $\ell$ that evaluates to true, we have the following:
	$H_{\ell, 1}$, $H_{\ell, 3}$ and $\house_{\neg \ell}$ are full and cannot improve their diversity due to \cref{lem:optiDiv}.
	For $H_{\ell}$, which is empty, an agent cannot be taken from another unit without decreasing the agents' diversity:
	Suppose towards a contradiction that there is a unit-breaking $\{a,u\}$ with $u\in H_{\ell}$ and let $\pi'=\{\{a,u\}\} \cup \pi\setminus\{\{a,\pi(a)\}\}$.
	Then $\Ri(\assign', a)=1$ and $\Si(\assign', a)= -1$.
	If $\pi(a) \in \house_{\ell,1}$, $\Ri(\assign, a)=2>1$ and $\Si(\assign, a)= -\frac{1}{2}> -1$;
	if $\pi(a) \in \house_{\ell,3}$, $\Ri(\assign, a)=4>1$ and $\Si(\assign, a)= -\frac{1}{4}> -1$;
	if there is a clause $C$ so that $\pi(a) \in \house_{C}$, $\Ri(\assign, a)\geq 2>1$ and $\Si(\assign, a)> -1$ due to the basic observation from the beginning;
	if $\pi(a) \in \house_{\neg \ell}$, $\Ri(\assign, a)=5>1$ and $\Si(\assign, a)=-\frac{1}{5}> -1$ as $\house_{H_{\neg \ell}}$ is full.

	For each of $H_{\neg \ell, 3}$ and $H_{\neg \ell, 1}$, which are empty as well, the only agent that approves the one unit of the house cannot be taken from $\house_{\neg \ell}$, as $\Ri(\assign, \house_{\neg \ell})=5, \Si(\assign, \house_{\neg \ell})=-\frac{1}{5}$, but $\Ri(\assign', \house_{\neg \ell, 3})\leq 4, \Si(\assign', \house_{\neg \ell, 3})\leq -\frac{1}{4}$ and $\Ri(\assign', \house_{\neg \ell, 1})\leq 2, \Si(\assign', \house_{\neg \ell, 1})\leq -\frac{1}{2}$ for any assignment $\assign'$ due to \cref{lem:optiDiv}.

	For each clause $C$, $\house_{C,b}$ is empty and $\{a_{C_b}, u_{C,b}\}$ is not unit-breaking.
	Suppose towards a contradiction that it is unit-breaking and consider $\assign' = \{ \{a_{C_b}, u_{C,b}\} \} \cup \assign \setminus \{\{a_{C,b},u_b^C\}\}$.
	Recall that $\assign(a_{C,b})\in \house_C$.
	Thus, $\Ri(\assign, a)\geq 2 > \Ri(\assign', a) = 1$ and $\Si(\assign, a)> -1 = \Si(\assign', a)$ due to the basic observation, a contradiction.
	
	Finally, there is also no clause $C$ so that there is a unit-breaking $\{a_{\ell},u\}$ with $\ell \in C, \assign(a)\in \house_{\ell}$, and $u\in \house_C$.
	Suppose towards a contradiction that there is such a unit-breaking pair.
  As $\assign(a)\in\house_{\ell}$,
	$\Ri(\assign, a) = 5, \Si(\assign, a)= -\frac{1}{5}$, but $\Ri(\assign', a)=\Ri(\assign', \house_C)\leq 4$ and
	$\Si(\assign', a)=\Si(\assign', \house_C)\leq -\frac{1}{4}$ due to \cref{lem:optiDiv}, a contradiction to $\{a,u\}$ being unit-breaking.

	Thus, there is no unit-breaking pair and the assignment is unit-stable.

	\LD{}
	Let $\assign$ be a unit-stable assignment.
	First, we claim that, for each variable $x$, either $\house_{x}$ is full and $\house_{\neg x}$ is empty or vice versa.
	In \cref{tab:usNPHNu1:breakers} we specify, for a given literal $\ell$, a unit-breaking pair consisting of an agent from $\{a_{\ell,3}, a_{\ell,1}\}$ that exists if $\house_{\ell}$ is not empty or full, but does not if $\house_{\ell}$ is empty or full.
	Next, note for a variable $x$ that $\house_{x}$ and $\house_{\neg x}$  cannot both be full as they both have a unit only approved by $a_x^*$.
	In addition, both $\house_{x}$ and $\house_{\neg x}$ cannot be empty, because then $\{a_x^*, u_x^*\}$ is unit-breaking, because $a_x^*$ prefers being assigned over being unassigned and $\house_{x}$ prefers to have a label than to have no label due to \cref{lem:UniqLabIncrDiv}.
	Therefore, either $\house_{x}$ is full and $\house_{\neg x}$ is empty or the other way around.
	This proves the first claim.
	\begin{table}
		\begin{tabular}{cc}
			$\labelass{\assign}{\house_{\ell}}$ & Breaking Pair \\\midrule
			\{\} & -\\
			\{$\labsquare$\} & \{$a_{\ell,1},u_{\ell,1}$\}\\
			\{$\labcirc$\} & \{$a_{\ell,3},u_{\ell,3}$\}\\
			\{$\labdiamond$\} & \{$a_{\ell,1},u_{\ell,b}'$\}\\
			\{$\labtriangle$\} & \{$a_{\ell,1},u_{\ell,b}'$\}\\
			\{$\labtriangledow$\} & \{$a_{\ell,1},u_{\ell,b}'$\}\\
			\{$\labsquare$, $\labcirc$\} & \{$a_{\ell,3},u_{\ell,3}$\}\\
			\{$\labsquare$, $\labdiamond$\} & \{$a_{\ell,1},u_{\ell,1}$\}\\
			\{$\labsquare$, $\labtriangle$\} & \{$a_{\ell,1},u_{\ell,1}$\}\\
			\{$\labsquare$, $\labtriangledow$\} & \{$a_{\ell,1},u_{\ell,1}$\}\\
			\{$\labcirc$, $\labdiamond$\} & \{$a_{\ell,3},u_{\ell,3}$\}\\
		\end{tabular}\hfill
		\begin{tabular}{cc}
			$\labelass{\assign}{\house_{\ell}}$ & Breaking Pair \\\midrule
			\{$\labcirc$, $\labtriangle$\} & \{$a_{\ell,3},u_{\ell,3}$\}\\
			\{$\labcirc$, $\labtriangledow$\} & \{$a_{\ell,3},u_{\ell,3}$\}\\
			\{$\labdiamond$, $\labtriangle$\} & $\{a_{\ell, 1}, u_{\ell,b}'\}$ \\
			\{$\labdiamond$, $\labtriangledow$\} & $\{a_{\ell, 1}, u_{\ell,b}'\}$ \\
			\{$\labtriangle$, $\labtriangledow$\} & $\{a_{\ell, 1}, u_{\ell,b}'\}$ \\
			\{$\labsquare$, $\labcirc$, $\labdiamond$\} & \{$a_{\ell,3},u_{\ell,3}$\}\\
			\{$\labsquare$, $\labcirc$, $\labtriangle$\} & \{$a_{\ell,3},u_{\ell,3}$\}\\
			\{$\labsquare$, $\labcirc$, $\labtriangledow$\} & \{$a_{\ell,3},u_{\ell,3}$\}\\
			\{$\labsquare$, $\labdiamond$, $\labtriangle$\} & \{$a_{\ell,3},u_{\ell,b}''$\}\\
			\{$\labsquare$, $\labdiamond$, $\labtriangledow$\} & \{$a_{\ell,3},u_{\ell,b}''$\}\\
			\{$\labsquare$, $\labtriangle$, $\labtriangledow$\} & \{$a_{\ell,3},u_{\ell,b}''$\}
		\end{tabular}\hfill
		\begin{tabular}{cc}
			$\labelass{\assign}{\house_{\ell}}$ & Breaking Pair \\\midrule
			\{$\labcirc$, $\labdiamond$, $\labtriangle$\} & \{$a_{\ell,3},u_{\ell,3}$\}\\
			\{$\labcirc$, $\labdiamond$, $\labtriangledow$\} & \{$a_{\ell,3},u_{\ell,3}$\}\\
			\{$\labcirc$, $\labtriangle$, $\labtriangledow$\} & \{$a_{\ell,3},u_{\ell,3}$\}\\
			\{$\labdiamond$, $\labtriangle$, $\labtriangledow$\} & \{$a_{\ell,3},u_{\ell,b}''$\}\\
			\{$\labsquare$, $\labcirc$, $\labdiamond$, $\labtriangle$\} & \{$a_{\ell,3},u_{\ell,3}$\}\\
			\{$\labsquare$, $\labcirc$, $\labdiamond$, $\labtriangledow$\} & \{$a_{\ell,3},u_{\ell,3}$\}\\
			\{$\labsquare$, $\labcirc$, $\labtriangle$, $\labtriangledow$\} & \{$a_{\ell,3},u_{\ell,3}$\}\\
			\{$\labsquare$, $\labdiamond$, $\labtriangle$, $\labtriangledow$\} & \{$a_{\ell,3},u_{\ell,b}''$\}\\
			\{$\labcirc$, $\labdiamond$, $\labtriangle$, $\labtriangledow$\} & \{$a_{\ell,3},u_{\ell,3}$\}\\
			\{$\labsquare$, $\labcirc$, $\labdiamond$, $\labtriangle$, $\labtriangledow$\} & -\\
			&
		\end{tabular}
		\caption{For \cref{con:US:nph:Nu1}, we specify, for a given literal $\ell$ and each possible $\labelass{\assign}{\house_{\ell}}$, a unit-breaking pair consisting of an agent from $\{a_{\ell,3}, a_{\ell,1}\}$ and the units they approved, if there is one.
		}
		\label{tab:usNPHNu1:breakers}
	\end{table}

	\emph{Second claim:} Next, we claim that, for each clause $C$, clause house $\house_C$ has at least agent $a_{C,b}$ assigned to $u_b^C$ and one variable agent to one of its other units.
	Assume towards a contradiction that this is not the case.
	\begin{itemize}
		\item If $\house_{C}$ has no agent assigned to it, $\{a_{C,b}, u_b^C\}$ is unit-breaking, as $\house_{C}$ prefers to have a label over having no label due to \cref{lem:UniqLabIncrDiv} and either $a_{C,b}$ is unassigned and prefers to be assigned or $a_{C,b}$ is assigned to $u_{C,b}$.
		In the latter case, $a_{C,b}$ is not worse off when getting $u_b^C$ instead, as both houses carry no labels and have no other agents assigned to them.
		\item If $\house_{C}$ has only agent $a_{C,b}$ assigned to it, $\{a_{C,b}, u_{C,b}\}$ is unit-breaking, as $\house_{C,b}$ prefers to have a label over having no label due to \cref{lem:UniqLabIncrDiv} and $a_{C,b}$ is not worse off when getting $u_b^C$ instead, as both houses carry no labels and have no other agents assigned to them.
		\item If $a_{C,b}$ is not assigned to $u_b^C$, but at least one variable agent is assigned to one of $\house_{C}$'s units, $\{a_{C,b}, u_b^C\}$ is unit-breaking.
		Let $\assign'=\{\{a_{C,b}, u_b^C\}\}\cup \assign \setminus\{\{a_{C,b}, u_{C,b}\}\}$ if $a_{C,b}$ is assigned to a unit in $\assign$, and $\assign'=\{\{a_{C,b}, u_b^C\}\}\cup \assign$ otherwise.
		$\house_{C}$ prefers $\assign'$ over $\assign$, as it prefers to add a label not present yet due to \cref{lem:UniqLabIncrDiv}.
		$a_{C,b}$ is also not worse off with $\assign'$ than with $\assign$:
		$\Ri(\assign', H_c)=\Ri(\assign', a_{C,b})\geq 2$ and $\Si(\assign', H_c)=\Si(\assign', a_{C,b})> -1$ due to the basic observation from the beginning.
		As $\Ri(\assign, a_{C,b})=1$ and $\Si(\assign', a_{C,b})=-1$, $\{a_{C,b}, u_b^C\}$ is unit-breaking.
	\end{itemize}
	This proves the second claim.

	We construct a variable assignment for $\phi$ from $\assign$ by setting a variable $x$ to false if $a_x$ and $a_x'$ are assigned to units in $H_x$ and $a_{\neg x}$ and $a_{\neg x}'$ are not assigned to units in $H_{\neg x}$, and to true if $a_{\neg x}$ and $a_{\neg x}'$ are assigned to units in $H_{\neg x}$ and $a_x$ and $a_x'$ are not assigned to units in $H_{x}$---note that one of the two cases is true due to the first claim.
	Let $A_o = \{a_{\ell}, a'_{\ell}: \ell \text{ is set to true}\}$ be the set of literal agents that are not assigned to a house $\house_x$ or $\house_{\neg x}$ and hence are true in the constructed variable assignment.
	Due to the second claim, for each clause $C=\{\ell_1,\ell_2,\ell_3\}$, at least one unit is assigned to a literal agent from $A_o$ in $\pi$ and at least one literal of $\{\ell_1,\ell_2,\ell_3\}$ consequently evaluates to true.
	Therefore, every clause $C=\{\ell_1,\ell_2,\ell_3\}$ is satisfied by our constructed variable assignment.
\end{proof}
}

\section{Tractability for Agent and Unit Stability}%
\label{sec:p}
\appendixsection{sec:p}

The restrictions for which we can prove tractability fall into two categories:
Restrictions in which the question whether a stable assignment exists can be reduced to some variant of matching,
and restrictions in which a stable assignment always exists.
The latter case always breaks down to a case where we can consider each house separately and thus, we can use observations and results for \mutual{} stability.

Again, agent stability comes first, then unit stability.

\newcounter{aspenum}
\begin{restatable}[\appref{thm:AS:p}]{theorem}{ASp}
  \label{thm:AS:p}
  $D$-\prob{Agent-Stable Assignment} is polynomial-time solvable if
  \begin{romanenumerate}
    \item $D = \Ri$ and 
		$\abs{L_A}=1$; \label{item:AS:p:la}
    \item $D \in \{\Ri, \Si\}$ and
		$\abs{L}=1$; \label{item:AS:p:l}
    \item $D \in \{\Ri, \Si\}$
    and
		$\maxH =1, \abs{L_\Hset} = 0$; \label{item:AS:p:lh}
    \item $D = \Ri$ and
		$\maxNa=1$. \label{item:AS:p:Na}
  \end{romanenumerate}
  \setcounter{aspenum}{\value{enumi}}
  Moreover, an agent-stable assignment exists for all diversity indices $D$ and can be found in polynomial time if
  \begin{romanenumerate}
    \setcounter{enumi}{\value{aspenum}}
    \item $D \in \{\Ri, \Si\}$ and
		$\maxNu=1$. \label{item:AS:p:Nu}
  \end{romanenumerate}
\end{restatable}

Before focusing on cases \eqref{item:AS:p:la} and \eqref{item:AS:p:Na} in detail, we give some intuition for the remaining results.
\subcref{thm:AS:p}{AS:p:l} uses that $D(\lambda) = D(\lambda')$ for all $\lambda \neq \textbf{0} \neq \lambda'$; therefore, an assignment is agent-stable if and only if it is agent-perfect.
\subcref{thm:AS:p}{AS:p:lh} is based on the same trick: Here, no agent can get more than its own label; thus the same equivalence holds.
\subcref{thm:AS:p}{AS:p:Nu} follows from adapting \cref{prop:ex-strongly-stable}'s greedy algorithm by in each iteration filling up
the selected house in an unharmful~way.

We now prove the $\Ri$-pendant to \subcref{thm:AS:nph}{agent-nph-SiLa1}.

\begin{proof}[Proof Sketch of \subcref{thm:AS:p}{AS:p:la}]
	As each agent has the same label,
	a house $H$ does not care which agents exactly are assigned, since
	$\Ri(\assign, H)$ is either $|\supp(\labelvec[H])|$ or $|\supp(\labelvec[H]+\labelvec[a])|$. 
  For every $a \in A$, we say that a house $H$ approved by $a$
	is \emph{most preferred} by $a$ if there is no other house $H'$ approved by $a$ such that $ |\supp(\labelvec[H']+\labelvec[a])| > |\supp(\labelvec[H]+\labelvec[a])|$.
  Based on this, $\assign$ is agent-stable with respect to $\Ri$ if and only if every agent is assigned to a most preferred house:
	Then, no agent can clearly improve,
	but otherwise, i.e.~if an agent $a$ is not assigned to a most preferred house, $\{a,u\}$ is agent-breaking with $u\in \house$ and $H$ being most preferred by~$a$.
  Such an assignment can be found in polynomial time (if it exists).
\end{proof}

\appendixproof{thm:AS:p}{}

\toappendix{
\ASp*

\begin{proof}[Proof of \subcref{thm:AS:p}{AS:p:la}]
  Let $\HGlong$ be a housing graph with $L_A = \{\ell\}$.
  For every agent $a \in A$ and two houses $H, H' \in \Hset$ that are approved by $a$,
  we say that $a$ prefers $H$ over $H'$
  if $|\supp(\labelvec[H]+\labelvec[a])| > |\supp(\labelvec[H']+\labelvec[a])|$.
  A house $H$ is most preferred for $a$ if $a$ approves $H$ and there is no house $H'$ which $a$ prefers over $H$.
  Clearly, the set of most preferred houses can be computed in polynomial time for every agent.
  We claim that $\assign$ is agent-stable (with respect to $\Ri$) if and only if every agent is assigned to a most preferred agent.
  Clearly, finding such an assignment (if it exists) can be done in polynomial time.

 \RD{}
 Let $\assign$ be agent-stable.
 Assume towards a contradiction that there is an agent~$a$ that is assigned to a house $H'$ that is not most preferred.
 Let~$H$ be a house most preferred by~$a$ and let~$u\in H$ such that~$\{a,u\}\in E$.
 Let~$\pi'=\pi\setminus\{\{a,\pi(a)\},\{\pi(u),u\}\} \cup \{\{a,u\}\}$.
 Since~$H$ is most preferred,
 we have that $\Ri(\pi', a) = |\supp(\labelvec[H]+\labelvec[a])| > |\supp(\labelvec[H']+\labelvec[a])| = \Ri(\pi, a)$.
 Moreover,
 we have that~$\Ri(\pi',H)=|\supp(\labelvec[H]+\labelvec[a])|\geq \Ri(\pi,H)$.
 Thus, 
 $\{a,u\}$ is agent-breaking, 
 a contradiction.
 
 \LD{}
 If every agent is assigned to one of its most preferred houses,
 no agent~$a$ can improve by changing under~$\Ri$.
\end{proof}

\begin{proof}[Proof of \subcref{thm:AS:p}{AS:p:l}]
 We claim that an instance~$I$ of \Si-\prob{Agent-Stable Assignment} with only one label is a \yes-instance if and only if there is an assignment that assigns every agent with at least one neighbor to a unit.
 Note that \Si{} equals $-1$ if there is only one label,
 no matter of how often it appears.
 
 \RD{}
 Let~$\pi$ be an agent-stable assignment under \Si.
 Suppose towards a contradiction that there is an agent~$a$ with a neighbor~$u$ not assigned to any unit by~$\pi$.
 We claim that~$(a,u)$ is an agent-breaking pair under \Si.
 If~$u$ is also unassigned,
 then the statement is clear since increasing the multiplicity of a label in a set with no other labels leaves the \Si{} unchanged.
 If~$u$ is assigned to some~$a'\neq a$,
 then switching~$a'$ against~$a$ has no effect to~$H(u)$ 
 (since they have the same label).
 It follows that $\pi$ is not agent-stable under \Si,
 a contradiction.
 
 \LD{}
 Let~$\pi$ be an assignment that assigns every agent with at least one neighbor to a unit.
 We claim that~$\pi$ is agent-stable.
 Since there is no house with $\Si$ better than $-1$ under any assignment,
 no agent can improve by switching the unit.
\end{proof}

\begin{proof}[Proof of \subcref{thm:AS:p}{AS:p:lh}]
  We claim that an assignment is agent-stable if and only if it is agent-perfect.
  Finding such an assignment, if it exists, can be done in polynomial time. 

  \LD{}
  Let $\assign$ be an agent-perfect assignment.
  Then $D(\assign,a) > D(\mathbf{0})$ for each agent $a$, which is the maximum diversity achievable in the housing graph;
  therefore $a$ is not part of any breaking pair.

  \RD{}
  Suppose that $\assign$ is not agent-perfect.
  Then there is an unassigned agent $a$.
  Since there are no isolated vertices, there is a unit $u \in N(a)$.
  Then $\{a, u\}$ is agent-breaking.
\end{proof}
}

We now focus on \subcref{thm:AS:p}{AS:p:Na}.
If each agent approves only one unit, then 
$\{N(H):\house\in\Hset\}$ is a partition of~$A$.
Therefore, the subinstances $\HG_{\house}=(G_{\house}, \{\house\}, \Lambda_{\house})$ with~$G_H\ceq (N(H)\uplus H,E_H)$, $E_H\ceq \{e\in E: |e\cap (N(H)\cup H)|=2\}$, and $\Lambda_{\house}$ preserving the house and agent labeling are not overlapping.
\toappendix
{
\begin{restatable}{lemma}{lemNaO}%
	\label{lem:Na1}
	For an instance with $\Pi \in \{\text{agent}, \text{unit}\}$ and $\maxNa = 1$ we have the following:
	If each subinstance $\HG_{\house}$ has a $\Pi$-stable assignment $\assign_{\house}$, then $\assign = \bigcup_{\house\in\Hset} \assign_{\house}$ is a $\Pi$-stable assignment for the input instance.
	If the input instance has a $\Pi$-stable assignment $\assign'$, then $\{e\in \assign': e\cap N(H)=1\}$ is a $\Pi$-stable assignment for a $\HG_{\house}$.
\end{restatable}
  \begin{proof}
	First, assume towards a contradiction that each subinstance $\HG_{\house}$ has a $\Pi$-stable assignment $\assign_{\house}$ and that $\assign = \bigcup_{\house\in\Hset} \assign_{\house}$ is not a $\Pi$-stable assignment for the input instance.
	Let $\{a,u\}$ be the unit-breaking pair and let $\house$ be the house with 
	$u\in \house$.
	Consider $\assign'=\{\{a,u\}\}\cup \assign\setminus\{\{a,\assign(a)\},\{\assign(u), u\}\}$ and
	$\assign'_{\house}=\{\{a,u\}\}\cup \assign_{\house}\setminus\{\{a,\assign_{\house}(a)\},\{\assign_{\house}(u), u\}\}$.
	Note that 
	$\labelass{\assign}{\house} = \labelass{\assign_{\house}}{\house}$
	and $\labelass{\assign'}{\house} = \labelass{\assign'_{\house}}{\house}$.
  Thus, $D(\assign', \house) = D(\assign'_{\house}, \house) > D(\assign, \house) =D(\assign_{\house}, \house)$,
	a contradiction to $\assign_{\house}$ being a unit-stable assignment for subinstance $\HG_{\house}$.

	The proof of the second statement is analogous:
	Assume that the input instance has a $\Pi$-stable assignment $\assign$ and that there is a house $\house$ so that $\assign_{\house}=\{e\in \assign: e\cap N(\house)=1\}$ is not a $\Pi$-stable assignment for $\HG_{\house}$.
	Let $\{a,u\}$ be the unit-breaking pair and
	consider $\assign'=\{\{a,u\}\}\cup \assign\setminus\{\{a,\assign(a)\},\{\assign(u), u\}\}$ and
	$\assign'_{\house}=\{\{a,u\}\}\cup \assign_{\house}\setminus\{\{a,\assign_{\house}(a)\},\{\assign_{\house}(u), u\}\}$.
	Note that 
	$\labelass{\assign}{\house} = \labelass{\assign_{\house}}{\house}$
	and $\labelass{\assign'}{\house} = \labelass{\assign'_{\house}}{\house}$.
	Thus, $D(\assign', \house) = D(\assign'_{\house}, \house) > D(\assign, \house) =D(\assign_{\house}, \house)$,
	a contradiction to $\assign$ being a unit-stable assignment for $\HG_{\house}$.
\end{proof}
}
Thus, 
we can solve each subinstance separately and the input instance has a stable assignment if and only if every subinstance has a stable assignment.
To solve the subinstances, we need two reduction rules which only hold for $\Ri$.
The first one identifies pairs that are safe to be assigned.

\begin{restatable}[\appref{rr:onetoone}]{rrule}{rrOnetoone}
 \label{rr:onetoone}
 If there is a unit~$u$ with $N(u)=\{a\}$,
 then delete $u$ and~$a$, and add $a$'s label to $H(u)$.
\end{restatable}
\toappendix
{
  \phantomsection
  \label{proof:rr:onetoone}
	\rrOnetoone*
\begin{proof}
 In every stable assignment,
 $a$ is assigned to $u$ since the agent only improves and the house cannot be worse off.
 So, 
 for any stable assignment~$\pi$ for the input instance~$I$,
 let~$\pi'\ceq \pi\setminus \{\{a,u\}\}$ be the assignment for the obtained instance~$I'$.
 Conversely,
 for any stable assignment $\pi'$ for~$I'$
 let $\pi\ceq \pi'\cup \{\{a,u\}\}$ be the assignment for $I$.
 By construction,
 the label sets of all houses are the same under~$\pi$ for~$I$ and~$\pi'$ for~$I'$,
 and all agents and units except for~$a$ and~$u$ are assigned the same way.
 Thus,
 every breaking pair for~$\pi$ in~$I$
 is also a breaking pair for~$\pi'$ in~$I'$,
 and vice versa.
\end{proof}
}

Whenever it is clear that agents are exchangeable from a unit's perspective 
(since either their labels appear twice or are already in the house),
then we have a trivial \no-instance.

\begin{restatable}[\appref{rr:oneperagenttrivialno}]{rrule}{rrOneperagenttrivialno}
 \label{rr:oneperagenttrivialno}
 If there is a unit~$u$ with~$|N(u)|\geq 2$ 
 such that, for all agents~$a\in N(u)$, it holds that
 (i) there is another agent~$a'\in N(u)$ with the same label as~$a$, or
 (ii) the label of~$a$ is contained in~$H(u)$,
 then 
 return \no.
\end{restatable}
\toappendix
{
  \phantomsection\label{proof:rr:oneperagenttrivialno}
	\rrOneperagenttrivialno*
\begin{proof}
 We show that every such assignment is not agent-stable.
 Let~$\pi$ be an arbitrary assignment.
 If no agent of~$N(u)$ is assigned,
 then, 
 since each agent in $N(u)$ only neighbors~$u$,
 $(a,u)$ is agent-breaking for every~$a\in N(u)$.
 Let~$a\in N(u)$ be assigned to~$u$ by~$\pi$.
 In case~(i),
 $(a',u)$ is agent-breaking since~$a'$ is unmatched and the house is not worse off by the switch.
 In case (ii),
 for every other agent~$a'\in N(u)$,
 $(a',u)$ is agent-breaking since switching out~$a$ does not decrease the number of unique labels for~$H(u)$.
\end{proof}
}

\begin{proof}[Proof Sketch of \subcref{thm:AS:p}{AS:p:Na}]
 Assume that \cref{rr:onetoone,rr:oneperagenttrivialno} 
 are inapplicable.
 Then each unit $u$ either has no neighbors (in which case we ignore it),
 or there is an agent~$a\in N(u)$ with a label unique among~$N(u)$ and not contained in the label set of~$H(u)$.
 For each house $H \in \Hset$, we construct 
 an auxiliary bipartite graph $G'_H = (V'\uplus L', F)$.
 Herein, $L'$ contains the labels of all agents
 that approve a unit from $H$ but whose label is not contained in $H$'s label set,
 $V'$ contains a vertex $v_u$ corresponding to $N(u)$ for each $u \in H$,
 and $\{v_u, \ell\} \in F$ if there is \emph{exactly one} agent~$a\in N(u)$ with label~$\ell$.
 In the appendix, we prove that $G'_H$ contains a
 perfect matching if and only if there is a stable assignment for~$H$.
 The proof then follows from the above separation property.
\end{proof}

\toappendix
{
 \begin{proof}[Proof of \subcref{thm:AS:p}{AS:p:Na}]
  If each agent approves only one unit, then  $\{N(H):\house\in\Hset\}$ is a partition of~$A$.
  Therefore, the subinstances $\HG_{\house}=(G_{\house}, \{\house\}, \Lambda_{\house})$ with~$G_H\ceq (N(H)\uplus H,E_H)$, $E_H\ceq \{e\in E: |e\cap (N(H)\cup H)|=2\}$, and $\Lambda_{\house}$ preserving the house and agent labeling are not overlapping.
  Using \cref{lem:Na1} we can solve the subinstances individually.
  Assume that \cref{rr:onetoone,rr:oneperagenttrivialno}
 are inapplicable.
 Then each unit $u$ either has no neighbors (in which case we ignore it),
 or there is an agent~$a\in N(u)$ with a label unique among~$N(u)$ and not contained in the label set of~$H(u)$.
 We construct for each house $H \in \Hset$
 an auxiliary bipartite graph $G'_H = (V'\uplus L', F)$.
 Herein, $L'$ contains the labels of all agents
 that approve a unit from $H$ but whose label is not contained in $H$'s label set,
 $V'$ contains a vertex $v_u$ corresponding to $N(u)$, for each $u \in H$,
 and $\{v_u, \ell\} \in F$ if there is \emph{exactly one} agent~$a\in N(u)$ with label~$\ell$.
 We prove that $G'_H$ contains a
 perfect matching if and only if there is a stable assignment for~$H$.

 \RD{}
 Let~$\pi$ be an agent-stable assignment.
 Then for every unit~$u\in H$,
 one agent~$\assign(u)$ from~$N(u)$ is assigned to~$u$.
 Note that there is no other agent~$a'\in N(u)$ with the same label as~$\assign(u)$,
 as otherwise~$\{a',u\}$ forms a breaking pair;
 thus,
 the edge~$\{v_u,\lambda(\assign(u))\}$ exists.
 We claim that~$\{\{v_u,\lambda(\assign(u))\}: u\in H\}$ is a perfect matching.
 Suppose not,
 that is,
 there is label~$\ell'\in L'$ that is
 (a) not matched,
 or (b) matched more than once.
 Let~$N(u)$ the/an agent group with label~$\ell'$.
 Let~$a'$ denote this agent.
 If (a) is true,
 then~$(a',u)$ is a breaking pair since~$\ell'$ is unique and hence~$H$ is not worse off with the switch.
 If (b) is true,
 then there is an agent~$a''$ in~$N(u)$ forming a breaking pair,
 since~$H$ does not lose~$\ell'$ from its labels by switching out~$a'$.
 
 \LD{}
 Let~$M=\{\{v_u,\ell_u)\}: u\in H\}$ be a perfect matching.
 We construct an assignment $\assign$ as follows.
 For each $\{v_u, \ell_u\} \in M$,
 we add $\{a_u, u\}$ to $\assign$, where $a_u \in N(u)$ is the unique agent with $\lambda(a_u)=\ell_u$.
 Suppose that $\assign$ is not agent-stable,
 and let~$u\in H$ and~$a\in N(u)$ form a breaking pair~$\{a,u\}$.
 This implies that~$H$ is not worse off by losing the label of~$a_u$ in favor of the label of~$a$.
 This is only possible if the label of~$a$ is not yet in~$H$
 (contradicting that all label vertices are matched in~$M$)
 or the label of~$a_u$ still exists when $a_u$ gets unassigned
 (contradicting that $M$ is a matching).
 \end{proof}
}

We leave open whether \subcref{thm:AS:p}{AS:p:Na} can be lifted to $\Si$.

\toappendix{
\begin{proof}[Proof of \subcref{thm:AS:p}{AS:p:Nu}]
  We adapt the greedy algorithm from \cref{prop:ex-strongly-stable}:
  in each iteration~$i$, 
  with~$H_i$ being the house of maximum diversity realized by assignment~$\assign_i$,
  for every unit~$u\in H_i$ being unassigned,
  assign the unique agent~$a\in N(u)$ to~$u$ whenever since does not decrease the diversity compared to~$D(\pi_i,H_i)$.
  This results in an assignment~$\pi_i'$ such that~$D(\pi_i',H_i)=D(\pi_i,H_i)$
  and for every unit~$u\in H_i$ unassigned by~$\pi_i'$ it holds true
  that assigning its unique agent~$a\in N(u)$ to~$u$ decreases~$H_i$'s diversity.
  Note that, since every unit has at most one neighbor, the number of agents is at most the number of units.
  Therefore, every agent is assigned in the computed assignment $\assign^*$.

  Suppose there is a breaking pair $\{a, u\}$.
  Say that $a$ was assigned to $H_i$ in step $i$ and $H(u) = H_j$ was considered in step~$j$.
  Note that~$i\neq j$ since~$a$ cannot improve by switching units in the same house.
  If $i < j$, then $\{a,u\}$ being a breaking pair contradicts the fact that the algorithm selected $H_i$ before $H_j$.
  If $i > j$, then $H_j$ was selected before $H_i$.
  Since $a$ was not assigned in step $j$, this means that assigning~$a$ to a unit in~$H_j$ decreases~$H_j$'s diversity, 
  a contradiction to $\{a,u\}$ being a breaking pair.

  Computing such an assignment can be done in polynomial time due to \cref{lem:ri-max,lem:ri-max}. 
\end{proof}
}
Finally, we state the tractability results for unit stability.
\newcounter{uspenum}
\begin{restatable}[\appref{thm:US:p}]{theorem}{USp}
  \label{thm:US:p}
  $D$-\prob{Unit-Stable Assignment} is polynomial-time solvable if
  \begin{romanenumerate}
    \item $D \in \{\Ri, \Si\}$ and
		$\abs{L}=1$;\label{item:US:p:l}%
    \item $D$ is any diversity index and
		$\maxH=1, \abs{L_\Hset}=0$;\label{item:US:p:lh}%
    \item $D \in \{\Ri, \Si\}$ and
		$\maxNH = 1$.\label{item:US:p:Nh}%
  \end{romanenumerate}
  \setcounter{uspenum}{\value{enumi}}
  Moreover, a unit-stable assignment exists for all diversity indices $D$ and can be found in polynomial time if
  \begin{romanenumerate}
    \setcounter{enumi}{\value{uspenum}}
    \item $D \in \{\Ri, \Si\}$ and
		$h=1$; \label{item:US:p:h}
    \item $D \in \{\Ri, \Si\}$ and
		$\maxNa=1$. \label{item:US:p:Na}
  \end{romanenumerate}
\end{restatable}

\subcref{thm:US:p}{US:p:lh} makes use of the same observations that we used for \subcref{thm:AS:p}{AS:p:l} and (\ref{item:AS:p:lh}):
an assignment is unit-stable if and only if it is unit-perfect.
The idea is similar for \subcref{thm:US:p}{US:p:l},
yet here we seek an agent-house matching that is perfect regarding all houses with initially empty label sets.
The setting for \subcref{thm:US:p}{US:p:Nh} allows a partitioning of $\Hset$ such that all houses in a part have the same (unique) agent that approves their units.
Each part can be solved separately.

As for \subcref{thm:US:p}{US:p:h},
if there is only one house $H$, then any assignment $\assign^*$ maximizing $D(\assign^*, H)$ is unit-stable, as a unit-breaking pair would lead to an assignment with higher diversity.
We can use \cref{lem:ri-max,lem:si-max} to find $\assign^*$ efficiently.

Lastly, if $\maxNa=1$, we can use the above separation property
and check if each subinstance $\HG_\house$ has a unit-stable assignment.
With \subcref{thm:US:p}{US:p:h}, this proves \subcref{thm:US:p}{US:p:Na}.

We remark that the last two results reveal another difference between agent stability and unit stability:
There is not always an agent-stable assignment if each agent approves one unit (consider two agents approving the same unit).
Moreover, $D$-\prob{Agent-Stable Assignment} is \NP-hard even if there is only one house (\subcref{thm:AS:nph}{AS:nph:1house}).

\appendixproof{thm:US:p}{}

\toappendix{
\USp*
\begin{proof}[Proof of \subcref{thm:US:p}{US:p:l}]
	Let $\HGlong$ be the given housing graph with label set $L=\{l\}$ and
	let $\Hset'=\{\house\in \Hset: \labelvec[\house][l]=0, \abs{N(\house)}\geq 1\}$ be the set of all houses that carry no label and that have at least one unit approved by at least one agent.
	The \emph{basic observation} is that
	each of the diversity indices has only two possible values:
	if, for a given label vector $\labelvec$, $\labelvec[][l] = 0$,
  then $\Ri(\labelvec) = 0$ and $\Si(\labelvec) = -2$;
	if $\labelvec[][l] = i \geq 1$,
  then $\Ri(\labelvec) = 1$ and $\Si(\labelvec) = -\frac{i^2}{i^2}=-1$.
	Based on this, we prove that an assignment $\assign$ is unit-stable if and only if each house $\house\in \Hset'$ has at least one agent assigned to one of its units, i.e.~$\labelass{\assign}{\house}_l \geq 1$:

	\RD{}
	Assume that there is a unit-stable assignment $\assign$ and a house $\house\in\Hset'$ with $\labelass{\assign}{\house}_l=0$.
	Then there is an agent $a$ approving $u\in\house$.
	For $\assign'=\{\{a,u\}\}\cup \assign\setminus\{\{a, \assign(a)\}\}$,
	it holds that $\Ri(\assign', \house)=1>\Ri(\assign, \house)=0, \Si(\assign', \house)=-1>\Si(\assign, \house)=-2$, and $\Ri(\assign', a)=1\geq \Ri(\assign, a), \Si(\assign', a)=-1\geq \Si(\assign, a)$ due to the basic observation.
	Thus, $\{a,u\}$ is unit-breaking, a contradiction.

	\LD{}
	Assume that there is an assignment $\assign$ so that $\labelass{\assign}{\house}_l\geq 1$ for each house $\house\in \Hset'$ and that $\assign$ is not unit-stable.
	Then there is a unit-breaking $\{a,u\}$.
	Thus, $N(\house(u))\geq 1$.
	For $\assign'=\{\{a,u\}\}\cup\assign\setminus\{\{a, \assign[a]\},\{\assign[u],u\}\}$,
	$D(\assign', u)>D(\assign, u)$
	and hence $\Ri(\assign, u)=0, \Si(\assign, u)=-2$, and $\labelass{\assign}{\house(u)}_l=0$ due to the basic observation.
	However, either $\house(u)$ carries a label so that $\labelass{\assign}{\house(u)}_l\geq 1$ or $\house(u)\in \Hset'$ so that $\labelass{\assign}{\house}_l\geq 1$ due to the assumption, a contradiction.
	
	Consequently, we only need to check whether there is an assignment $\assign$ so that
	$\forall \house\in\Hset': \labelass{\assign}{\house}_l \geq 1$.
	For this, note that there is an assignment $\assign$ so that $\forall \house\in\Hset': \labelass{\assign}{\house}_l \geq 1$ if and only if there is an assignment $\assign'$ so that $\forall \house\in\Hset': \labelass{\assign'}{\house}_l = 1$:
	if $\labelass{\assign}{\house}_l\geq 1$, we can remove $\labelass{\assign}{\house}_l-1$ arbitrary agents from the units of $\house$ they are assigned to in $\assign$, leading to an assignment $\assign'$ with $\labelass{\assign'}{\house}_l= 1$.

	We claim that there is an assignment $\assign'$ so that $\forall \house\in\Hset': \labelass{\assign'}{\house}_l = 1$ if and only if the following auxiliary bipartite graph $G' = (V'=A\uplus \Hset', E'=\{ \{a,\house\}: \house\in\Hset', \exists u\in H: \{a,u\} \in E\})$ has a matching of cardinality $\abs{\Hset'}$ (which can be checked in polynomial time):

	\RD{} 
	Let $\assign'$ be an assignment so that $\forall \house\in\Hset': \labelass{\assign'}{\house}_l = 1$ and initially let $M=\{\}$.
	Then, for each house $\house\in\Hset'$, there is exactly one $\brcs{a,u}\in E$ such that $\brcs{a,u}\in \assign'$ and
	$u\in \house$.
	Thus, $\{a, \house\}\in E'$, which we add to $M$, leading to $\abs{\Hset'}$ edges being picked in $M$ overall:
	this $M$ is a matching for $G'$ of cardinality $\abs{\Hset'}$, as it contains, for each house in $\Hset'$, exactly one edge containing the house and as each agent is assigned to at most one unit in $\assign'$ and, hence, to most one house in $M$.

	\LD{}
	Let $M\subseteq E'$ be matching with $\abs{M}=\abs{\Hset'}$ and initially let $\assign=\{\}$.
	Thus, for each $\house\in\Hset'$, there is exactly one agent $a$ such that $\{a,\house\}\in E'$ and $\{a,\house\}\in M$ and hence there is a $u\in \house$ so that $\brcs{a,u}\in E$.
	Therefore, we add $\{a,u\}$ to $\pi$, so that for each house $\house\in\Hset'$, exactly one of its units is assigned to an agent, and each agent is assigned to at most one unit, as $M$ is a matching.
\end{proof}

\begin{proof}[Proof of \subcref{thm:US:p}{US:p:lh}]
  We claim that an assignment is unit-stable if and only if it is unit-perfect.
  Finding such an assignment, if it exists, can be done in polynomial time. 

  \LD{}
  Let $\assign$ be a unit-perfect assignment.
  Then, $D(\assign, u) > D(\mathbf{0})$ for each agent $u$, which is the maximum diversity achievable in the housing graph;
  therefore, no unit is part of a breaking pair.

  \RD{}
  Suppose that $\assign$ is not unit-perfect.
  Then there is an unassigned agent $u$.
  Since there are no isolated vertices, there is an agent $a \in N(u)$.
  Then $\{a, u\}$ is agent-breaking.
\end{proof}

\begin{proof}[Proof of \subcref{thm:US:p}{US:p:Nh}]
 If $\max_{H\in \Hset} |N(H)|=1$,
 then there is a partition~$\Hset_1,\dots,\Hset_q$ of~$\calH$
 such that all houses in a part neighbor the same agent.
 Thus,
 we can solve each resulting instance individually
 in polynomial time, since there is only one agent in each subinstance
 and 
 $D$-\prob{Unit-Stable Assignment} for $D\in\brcs{\Ri, \Si}$ 
 is polynomial-time solvable for every constant number of agents.
\end{proof}

\begin{proof}[Proof of \subcref{thm:US:p}{US:p:h}]
 If there is only one house $H$, then any assignment $\assign^*$ maximizing $D(\assign^*, H)$ is unit-stable, as a unit-breaking pair would lead to an assignment with higher diversity.
 We can use \cref{lem:ri-max,lem:si-max} to find $\assign^*$ efficiently.
\end{proof}

\begin{proof}[Proof of \subcref{thm:US:p}{US:p:Na}]
 If each agent approves only one unit, then $\{N(H):\house\in\Hset\}$ is a partition of~$A$.
 Therefore, the subinstances $\HG_{\house}=(G_{\house}, \{\house\}, \Lambda_{\house})$ with~$G_H\ceq (N(H)\uplus H,E_H)$, $E_H\ceq \{e\in E: |e\cap (N(H)\cup H)|=2\}$, and $\Lambda_{\house}$ preserving the house and agent labeling are not overlapping.
 Using \cref{lem:Na1} and \subcref{thm:US:p}{US:p:h}, the claim follows.
\end{proof}

}

\section{Parameterized Algorithms for Agent and Unit Stability}
\label{sec:fpt}
\appendixsection{sec:fpt}

Simple enumeration of all assignments shows that
$D$-\prob{$\Pi$-stable Assignment} is in \FPT{} with respect to $n+m$, and thus in \XP{} \wpb{} $n$ or $m$,
for $D \in \{\Ri, \Si\}$.

\begin{restatable}[\appref{thm:nm}]{theorem}{thmnm}
 \label{thm:nm}
 $D$-\prob{$\Pi$-stable Assignment}
 is solvable in $O((\max\{m,n\}+1)^{\min\{m,n\}}\cdot T_{D}^\Pi(I))$ time,
 where~$T_{D}^\Pi(I)$ is the running time to verify
 whether any given assignment for instance~$I$ of $D$-\prob{$\Pi$-stable Assignment} is $\Pi$-stable under~$D$.
\end{restatable}
\appendixproof{thm:nm}
{
	\thmnm*
\begin{proof}
 Let $I$ be an instance of $D$-\prob{$\Pi$-stable Assignment}.
 An assignment~$\pi$ is equivalent to an injective mapping~$\pi_A\colon A\to U$ and~$\pi_U\colon U\to A$ such that~$\pi_A(a)\in N(a)\cup\{\emptyset\}$ and $\pi_U(u)\in N(u)\cup\{\emptyset\}$,
 where~$\{a,u\}\in \pi$ if and only $\pi_A(a)=u$ resp.\ $\pi_U(u)=a$.
 Hence,
 there are at most~$(m+1)^n$ or~$(n+1)^m$ possible assignments.
 We can hence enumerate all possible assignments and check for each whether it is $\Pi$-stable under~$D$ in~$T_{D}^\Pi(I)$ time.
\end{proof}
}

\paragraph{Polynomial kernels.}
For $\Ri$ and $\Pi \in \{\text{agent},\text{unit}\}$, we can achieve polynomial-sized kernels.

\begin{restatable}[\appref{thm:R:as:PKnm}]{theorem}{RasPKnm}
 \label{thm:R:as:PKnm}
 \Ri-\prob{$\Pi$-stable Assignment} admits a problem kernel of size polynomial in~$n+m$.
\end{restatable}
\appendixproof{thm:R:as:PKnm}
{
	\RasPKnm*

\begin{proof}[Proof of \cref{thm:R:as:PKnm}]
 Let~$I=(G,\Hset,\Lambda)$ be an instance of \prob{$\Ri$-$\Pi$-Stable Assignment}.
 Since $\Hset$ is a partition,
 we know that~$h=|\Hset|\leq m$.
 We have~$|L_A|\leq n$,
 where~$L_A$ denote the labels of the agents.
 Apply \cref{lem:reducenalabels} to obtain in polynomial time an equivalent instance~$I'$
 with at most~$(h-1)\cdot\min\{m+1,n+1\}$ non-agent labels
 and $\lambda_\ell^H\leq 1$ for each label~$\ell$ and house~$H$.
 Thus,
 we have that there are at most $n+(h-1)\cdot\min\{m+1,n+1\}\leq n+(m-1)\cdot\min\{m+1,n+1\}$ labels,
 each appearing at most once in a house.
\end{proof}
}

To prove this, we need to bound the number of distinct non-agent labels that appear in the house labelings.

\begin{restatable}[\appref{lem:reducenalabels}]{lemma}{lemReducenalabels}
 \label{lem:reducenalabels}
 For an instance~$I$ of \Ri-\prob{$\Pi$-stable Assignment},
 we can compute an equivalent instance~$I'$
 with at most~$(h-1)\cdot\min\{m+1,n+1\}$ non-agent labels
 and $\lambda_\ell^H\leq 1$ for each label~$\ell$ and house~$H$ in polynomial time.
\end{restatable}
\appendixproof{lem:reducenalabels}{%
\begin{rrule}
 \label{rr:irrel}
  If there is a vertex with no incident edge,
  delete it.
\end{rrule}
\begin{rrule}[\Ri]
 \label{rrule:RiRi:keepunique}
 If for a house $H \in \Hset$ and $\ell \in L$ we have~$\lambda^H_\ell>1$,
 then set~$\lambda^H_\ell=1$.
\end{rrule}

\begin{rrule}[\Ri]
 \label{rrule:RiRi:irrevlabel}
 If there is a label~$\ell\in L\setminus L_A$ with~$\lambda^H_\ell\geq 1$ for every~$H\in \Hset$,
 then delete~$\ell$ from~$L$.
\end{rrule}

\lemReducenalabels*
\begin{proof}[Proof of \cref{lem:reducenalabels}]
 Assume that \cref{rrule:RiRi:keepunique} is inapplicable.
 The crucial observation is that the labels in~$L\setminus L_A$ do not have to be all different
 over all the houses.
 Let~$p=\max_{H\in\Hset} |L_H\setminus L_A|$,
 where~$L_H =\supp(\lambda^H)$ for every house~$H\in\Hset$.
 We introduce an artificial label set~$L'=\{x_1,\dots,x_p\}$ with labels each not included in~$L$.
 Now,
 we replace each label set~$L_H$ with~$L_H'=(L_A\cap L_H) \cup \{x_1,\dots,x_{|L_H|}\}$.
 Denote by~$\lambda'$ the associated label vectors.
 Since the number of labels any agent obtains by being assigned to a house unit does not change,
 this step is safe.
 Applying~\cref{rrule:RiRi:irrevlabel} results in the smallest label set being empty.
 We can now enumerate the houses to~$H_1,\dots,H_h$ such that~$|L_{H_i}'\setminus L_A|\leq |L_{H_{i+1}}'\setminus L_A|$, breaking ties arbitrarily.
 By construction,
 we have $L_{H_i}'\setminus L_A\subseteq L_{H_{i+1}}'\setminus L_A$.
 Let~$M\ceq \min\{m+1,n+1\}$.
 If $|(L_{H_{i+1}}\setminus L_A)|-|(L_{H_i}\setminus L_A)|\leq M$ for every~$i\in\set{p-1}$,
 then we are done.
 So suppose that there is an~$i$ such that~$|(L_{H_{i+1}}'\setminus L_A)|-|(L_{H_i}'\setminus L_A)|>M$.
 We iteratively apply the following.
 \begin{restatable}{claim}{claimCleanlabel}%
    \label{claim:cleanlabel}
		Let~$i\leq h-1$ be the smallest index such that~$|(L_{H_{i+1}}'\setminus L_A)|-|(L_{H_i}'\setminus L_A)|>M$.
		Then,
		we can delete a label in~$(L_{H_{i+1}}'\setminus L_A)\setminus (L_{H_i}'\setminus L_A)$ from all~$H_{i+1},\dots,H_h$.
 \end{restatable}

 So,
 we have that~$|(L_{H_{i+1}}'\setminus L_A)|-|(L_{H_i}'\setminus L_A)|\leq M$ for every~$i\in\set{h-1}$.
 Thus,
 since~$L_{H_1}'=\emptyset$,
 there are at most~$(h-1)M\leq mM$ non-agent labels.
\end{proof}
\begin{proof}[Proof of \cref{claim:cleanlabel}]
		\RD{}
		Let~$\pi$ be a $\Pi$-stable assignment.
		Suppose towards a contradiction that~$\pi$ is not $\Pi$-stable in the obtained instance,
		i.e.,
		there is a breaking pair~$(a,b)$ with $a$ possibly being assigned to some unit in~$H_x$ and~$b\in H_y$.
		Note that $a$ being unassigned or~$x\leq i$ implies that~$\pi$ is already not $\Pi$-stable in the input instance:
		If~$y\leq i$, then the instances look the same,
		and if~$y>i$,
		since $|(L_{H_{i+1}}'\setminus L_A)|$ is larger than $|(L_{H_i}'\setminus L_A)|$ by all possible assigned agent labels to~$H_y$,
		then agent~$a$ can only improve and unit~$b$ can improve in the obtained instance if and only if it can improve in the input instance since we only deleted a non-agent label.
		So we have~$x>i$.
		Since the label set of~$a$ is already larger by~$1$ to every label set~$\supp(\lambda(\pi,H_j))$ with~$j\leq i$,
		we have that~$y>i$.
		Finally,
		we have that for every~$j,j'>i$,
		it holds that
		$|\supp(\lambda'(\pi,H_j))|-|\supp(\lambda'(\pi,H_{j'}))|=|\supp(\lambda(\pi,H_j))|-|\supp(\lambda(\pi,H_{j'}))|$.
		Thus,
		$(a,b)$ would be breaking already in the input instance,
		a contradiction.

		\LD{}
		Let~$\pi$ be a $\Pi$-stable assignment in the obtained instance.
		Suppose towards a contradiction that~$\pi$ is not $\Pi$-stable in the input instance,
		i.e.,
		there is a breaking pair~$(a,b)$ with $a$ possibly being assigned to some unit in~$H_x$ and~$b\in H_y$.
		If~$a$ is unassigned or~$x\leq i$ and~$y\leq i$,
		then $(a,b)$ is already $\Pi$-breaking in the obtained instance.
		So,
		let~$x\leq i$ and~$y>i$.
		We have that~$|\supp(\lambda(\pi,H_x))|\leq |L_{H_x}\setminus L_A|+|L_A| < |(L_{H_{i+1}}\setminus L_A)| - n - 1 + |L_A| \leq |(L_{H_{i+1}}\setminus L_A)| - 1$.
		Thus,
		$(a,b)$ would be breaking in~$I'$,
		a contradiction.
		Analogously we can exclude the case with~$x>i$ and~$y\leq i$.
		Finally,
		the case for~$x,y>i$ uses again the fact that $|\supp(\lambda(\pi,H_j))|-|\supp(\lambda(\pi,H_{j'}))|=|\supp(\lambda'(\pi,H_j))|-|\supp(\lambda'(\pi,H_{j'}))|$ for every~$j,j'>i$.
 \end{proof}
}

Central to the proof of \cref{lem:reducenalabels} is that for $\Ri$,
we do not need to worry about multiplicities of labels, nor about labels carried by each house but no agent.
We leave open whether an analog can be proven for $\Si$.
A result such as \cref{thm:R:as:PKnm} as well as the following results therefore remain open for $\Si$.

\paragraph{Fixed-parameter tractability for the number of agents.}
\begin{restatable}[\appref{thm:R:AS:nkernel}]{theorem}{RASnkernel}
 \label{thm:R:AS:nkernel}
 \Ri-\prob{$\Pi$-stable Assignment}
 admits a problem kernel of size~$O(2^{2^n\log(n+2)+2n}\cdot n^3)$%
 and hence is in \FPT{} with respect to~$n$.
\end{restatable}
\appendixproof{thm:R:AS:nkernel}
{
	\RASnkernel*
By a simple re-order argument, we have the following.

\begin{rrule}
 \label{rr:unitsnghrhd}
 If there is unit~$u$ with the same neighborhood as~$n+1$ other units in $H(u)$,
 then delete~$u$.
\end{rrule}

Next we characterize houses.
Let~$L^A\uplus L^{\Hset} = L$ with~$L^A=\bigcup_{a\in A} \lambda(a)$ and~$L^{\Hset}=\bigcup_{H\in \Hset} (\lambda(H)\setminus L^A)$.
The \emph{fingerprint} of a house~$H\in\Hset$ is $F(H)\ceq (A_H,\phi_H,L^A_H,|L^{\Hset}_H|)$,
where~$A_H\subseteq A$ are all agents approving unit in~$H$,
$\phi_H\colon \Pot(A_H)\to \set[0]{n+1}$ describes the number of units per neighborhood
(note that this is bounded due to \cref{rr:unitsnghrhd}),
$L^A_H = \lambda(H)\cap L^A$,
and $L^{\Hset}_H = \lambda(H)\cap L^{\Hset}$.
The \emph{reduced} fingerprint of house~$H$ is~$\hat{F}(H)=(A_H,\phi_H,L^A_H)$.
We have the following.

\begin{observation}
 For each house~$H$,
 we can compute its fingerprint in polynomial time.
 Moreover,
 if two houses~$H$ and~$H'$ have the same reduced fingerprint,
 then there is a bijection~$\beta\colon H\to H'$ such that
 $N(u)=N(\beta(u))$ for all~$u\in H$.
\end{observation}

\begin{rrule}
 \label{rr:fingerprint}
 If there are at least~$n+2$ houses with the same fingerprint,
 then delete one of them.
\end{rrule}

\begin{proof}
 Let~$H$ be a house that has the same fingerprint as~$n+1$ other houses~$H_1,\dots,H_{n+1}$.
 Suppose that for all assignments~$\pi$,
 there is a set~$A'\subseteq A_H$ assigned to~$H$.
 Then,
 there are distinct~$i,j\in\set{n+1}$ such that no agent is assigned to~$H_i$ and to~$H_j$.
 Reassign all agents assigned to~$H$ to~$H_i$
 in accordance with a bijection~$\beta\colon H\to H_i$
 such that if~$a$ is assigned to~$u\in H$,
 then~$a$ is assigned to~$\beta(u)\in H_i$.
 Since they look exactly the same,
 there is a breaking pair if and only if there had been one before.
\end{proof}

\begin{rrule}
 \label{rr:redfingerprint}
 Let \cref{rr:fingerprint} be inapplicable.
 If there are more than~$(n+2)\cdot (n+1)$ houses with the same reduced fingerprint,
 then delete a house~$H$ among them with the smallest~$|L^{\Hset}_H|$
 (break ties arbitrarily).
\end{rrule}

\begin{proof}
 Let~$I'$ denote the instance~$I$ after applying the reduction rule.

 \RD{} Let~$I$ be \yes.
 We claim that there is no $\Pi$-stable assignment that assigns an agent to~$H=H_1$,
 where~$H_1,\dots,H_{q}$ with~$q>(n+2)(n+1)$ are the houses with the same reduced fingerprint as~$H_1$,
 enumerated in increasing order with respect to~$L_{H_i}^{\Hset}$.
 Suppose towards a contradiction that
 there is an assignment $\pi$ that assigns a subset $A'\subseteq A_H$ of agents to units in~$H$.
 Since \cref{rr:fingerprint} is inapplicable,
 we have that~$|L_{H_i}^{\Hset}|-|L_{H_1}^{\Hset}|> n$ for each~$i>(n+1)(n+1)$.
 Moreover,
 there is an~$i\in\set[(n+1)^2+1]{(n+2)\cdot (n+1)}$ such that no agent is assigned to~$H_i$.
 Then,
 there as an agent~$a\in A'$ and a unit~$u\in H_i$ such that~$(a,u)$ is $\Pi$-breaking,
 since~$|\lambda(\pi,H_i)|-|\lambda(\pi,H_1)| \geq |L_{H_i}^{\Hset}| - |L_{H_1}^{\Hset}| - |A'| > n - |A'| \geq 0$.
 This yields a contradiction.

 \LD{} Consider an arbitrary $\Pi$-stable assignment~$\pi$.
 We claim that~$\pi$ is also $\Pi$-stable when~$H$ is present.
 Suppose not,
 that is,
 there is a $\Pi$-breaking pair $(a,u)$ with~$a\in A_H$ and~$u\in H$.
 Since there are more than~$n$ houses distinct to~$H$ but with the same fingerprint,
 all agents of~$A_H$ are assigned.
 For agent-stability,
 observe that~$a$ current house has at least as many labels as~$H$,
 so~$a$ cannot improve when changing to~$H$.
 For unit-stability,
 observe that if~$a$ is not worse off when changing to~$u$,
 then,
 since there are more than~$n$ houses with the same fingerprint as~$H$,
 there is a house~$H'$ with bijection~$\beta\colon H\to H'$ such that no agent is assigned to~$\beta(u)$.
 Since~$H'$ has not fewer labels than~$H$,
 $(a,\beta(u))$ is a unit-breaking pair for~$\pi$ in~$I'$;
 a contradiction.
\end{proof}

\begin{proof}[Proof of \cref{thm:R:AS:nkernel}]
 We assume that \cref{rrule:RiRi:keepunique} and \cref{rrule:RiRi:irrevlabel} are inapplicable.
 When \cref{rr:unitsnghrhd} is inapplicable,
 every house has at most~$n+1$ many units with the same neighborhood.
 Thus,
 there are at most~$2^n\cdot (n+2)^{2^n}\cdot 2^n$ many pairwise different reduced fingerprints.
 When~\cref{rr:redfingerprint} is inapplicable,
 then there are at most~$(n+2)(n+1)$ houses with the same reduced fingerprint.
 Thus,
 in the obtained instance,
 we have for the number of houses~$h'\leq f(n)$ for some function~$f$.
 Applying \cref{lem:reducenalabels}
 now gives an equivalent instance with~$L^{\Hset} \leq (h'-1)\cdot (n+1)\leq f'(n)$,
 where each of these labels appears at most once per house.
\end{proof}
}

The key idea of the proof
is to fully characterize a house by the way agents approve units in the house as well
as their house labeling,
thereby distinguishing between agent and non-agent labels.
We call this a \emph{fingerprint} of a house.
The kernel then follows from \cref{lem:reducenalabels} and the following:
(1) we need only~$n+2$ houses with an identical fingerprint,
and
(2) if there are more than $(n+2)(n+1)$ houses whose fingerprints are identical except for the non-agent labels,
we can delete one of them with fewest non-agent labels in the house labeling.

\paragraph{Fixed-parameter tractabiltiy for the number of units.}

\begin{restatable}{theorem}{RASmFPT}
 \label{thm:R:AS:mFPT}
 \Ri-\prob{Agent-Stable Assignment}
 admits a problem kernel of size~$O(2^m\cdot m^3)$%
 and hence is in \FPT{} with respect to~$m$.
\end{restatable}

We use that
a unit with too many ``good'' choices is a witness for a \no-instance.

\begin{restatable}[agent-stable, \appref{rr:as:toomanydistinct}]{rrule}{rrAsToomanydistinct}
 \label{rr:as:toomanydistinct}
 If a unit~$u\in U$ is approved by more than~$m+1$ agents
 with pairwise different labels, none of which are in $\labelvec[H(u)]$,
 then return \no.
\end{restatable}
\appendixproof{rr:as:toomanydistinct}
{
	\rrAsToomanydistinct*
\begin{proof}
 We prove that the instance is a \no-instance in this case.
 Assume towards a contradiction that there is a solution~$\pi$.
 Let~$a_{i_1},\dots,a_{i_{m'}}$ be $m'> m+1$ neighbors of~$u$
 with the maximum number of
 pairwise distinct labels different to all labels of house~$H(u)$.
 If none or some $a_{i_j}$ is assigned to~$u$,
 then,
 since $m'> m+1$,
 there is one agent~$a_{i_\ell}$ with a label different to all at most~$m$ assigned labels to~$H(u)$
 (including~$a_{i_j}$).
 Thus,
 $(a_{i_\ell},u)$ forms an agent-breaking pair,
 since~$a_{i_\ell}$ improves without worsen~$H(u)$.
 This contradicts that~$\pi$ is a solution.
\end{proof}
}

We remark that this is incorrect for unit-stability and the missing piece to generalize \cref{thm:R:AS:mFPT} accordingly.

We define the \emph{type} of an agent by its neighborhood,
i.e.,
two agents are of the same type if and only if they have the same neighborhood.
Our goal is to upper-bound the number of agents of any type.
We first bound the number of labels contained in all neighboring houses,
and then the number of agents of the same type and label.

\begin{restatable}[\appref{rr:allappearing}]{rrule}{rrAllappearing}
 \label{rr:allappearing}
 If for an agent type,
 there are more than $m+1$ different labels each appearing in all neighboring houses,
 then pick one such label~$\ell$ with the smallest number of members and delete all agents of this type with label~$\ell$.
\end{restatable}
\appendixproof{rr:allappearing}
{
	\rrAllappearing*
\begin{proof}
 \RD{}
 Let~$\pi$ be a stable assignment in the input instance~$I$.
 Since there are more than~$m+1$ such labels,
 there is a label~$\ell'\neq\ell$ such that no agent of this type with label~$\ell'$ is assigned.
 Obtain~$\pi'$ by switching all agents with label~$\ell$ to agents with label~$\ell'$ within the type
 (note that this is possible by the choice of $\ell$).
 We claim that~$\pi'$ is stable.
 Note that~$\lambda(\pi',H)=\lambda(\pi,H)$ for all houses~$H$.
 Thus,
 if $(a,u)$ is a breaking pair for~$\pi'$,
 so it is for~$\pi$.

 \LD{}
 Let~$\pi'$ be a stable assignment for the obtained instance~$I'$.
 Suppose that~$\pi=\pi'$ is not stable for~$I$,
 and there is a breaking pair~$(a,u)$ with~$a$ being one of the deleted agents.
 Since there are more than~$m+1$ such labels,
 there is a label~$\ell'\neq\ell$ such that no agent of this type with label~$\ell'$ is assigned.
 Thus,
 $(a',u)$ with~$a'$ being of the type with label~$\ell'$ is also a breaking pair,
 since~$H(u)$ contains both~$\ell$ and $\ell'$.
\end{proof}
}

\begin{restatable}[\appref{rr:sametypeandlabel}]{rrule}{rrSametypeandlabel}
 \label{rr:sametypeandlabel}
 If there are more than $m+1$ agents of the same type and label,
 then delete one of them.
\end{restatable}
\appendixproof{rr:sametypeandlabel}
{
	\rrSametypeandlabel*
\begin{proof}
 Let~$a^*$ be the deleted agent to obtain instance~$I'$ from~$I$,
 let~$a_{i_1},\dots,a_{i_{m+1}}$ be other agents of the same type and label as~$a^*$,
 and let $A'\ceq \{a^*,a_{i_1},\dots,a_{i_{m+1}}\}$.
 We claim that~$I$ is a \yes-instance if and only if~$I'$ is a \yes-instance.

 \RD{}
 Let~$\pi$ be a stable assignment for~$I$.
 Note that at least two agents, say~$a'\neq a^*$ and $a''$,
 from $A'$ are not assigned by~$\pi$.
 For agent-stability,
 note that none of~$A'$ can be assigned to a unit~$u$:
 otherwise,
 $(a',u)$ forms an agent-breaking pair
 (since~$a'$ is unassigned and hence improves without~$H(u)$ being worse off).
 For unit-stability,
 if~$\pi$ assigns~$a^*$ to~$u$,
 then obtain the assignment~$\pi'$ by reassigning~$a''$ to~$u$,
 valid for~$I'$.
 Note that $\pi'$ is unit-stable for~$I$:
 suppose towards a contradiction that~$(a^*,u')$ for some~$u'$ forms a unit-breaking pair given~$\pi'$.
 Then,
 $(a',u')$ forms a unit-breaking pair given~$\pi$
 (since~$a'$ is unassigned and hence improves and~$u'$ receives the same label as with~$a^*$);
 a contradiction.
 It follows that $\pi'$ is also unit-stable for~$I'$,
 since every unit-breaking pair for~$\pi'$ and~$I'$
 would also be a unit-breaking pair for~$\pi'$ and~$I$.

 \LD{}
 Let~$\pi'$ be a stable assignment for~$I'$.
 Note that at least one agent, say~$a'\neq a^*$,
 from $A'$ is not assigned by~$\pi'$.
 We claim that~$\pi'$ is also stable for~$I$.
 For agent-stability,
 note that none of~$A'$ can be assigned to a unit~$u$:
 otherwise,
 $(a',u)$ forms an agent-breaking pair
 (since~$a'$ improves without~$H(u)$ being worse off).
 For unit-stability,
 suppose towards a contradiction that~$(a^*,u')$ forms a unit-breaking pair for~$\pi'$ and~$I$.
 Then,
 $(a',u')$ is a unit-breaking pair for~$\pi'$ and~$I'$;
 a contradiction.
\end{proof}
}

\cref{thm:R:AS:mFPT} now essentially follows from the three rules:
\cref{rr:allappearing} bounds the number of labels appearing in all houses,
\cref{rr:as:toomanydistinct} the number of labels not appearing in at least one house,
and \cref{rr:sametypeandlabel} the number of agents of the same type and label.

\appendixproof{thm:R:AS:mFPT}{
\begin{proof}[Proof of \cref{thm:R:AS:mFPT}]
 First apply \cref{lem:reducenalabels}
 to obtain an instance with at most~$m^2$ non-agent labels.
 Assume that each of \cref{rr:as:toomanydistinct} and~\ref{rr:allappearing} is inapplicable.
 We claim that there are at most~$m+1+m(m+1)$ distinct labels for an agent type.
 Suppose not,
 i.e.,
 there is an agent type with more than~$m+1+m(m+1)$ distinct labels.
 Due to the inapplicability of \cref{rr:allappearing},
 we know that at most~$m+1$ labels appear in all houses.
 Thus,
 for each of the at least $m(m+1)$ distinct labels there is a house not containing it.
 Distributing the more than~$m(m+1)$ non-appearances over the at most~$m$ houses
 results in a house with at least~$m+1$ distinct labels not appearing therein.
 Thus,
 \cref{rr:as:toomanydistinct} is applicable,
 a contradiction.
 If \cref{rr:sametypeandlabel} is inapplicable,
 we know that there are at most~$m+1$ agents of the same type and label.
 Altogether,
 having at most~$2^m-1$ agent types,
 we have that~$|A|\leq (2^m-1)\cdot (m+1)^3$.
\end{proof}
}

\section{Conclusion}

Our model offers an alternative, diversity-driven view on stable assignments of agents to units in houses.
It combines three ingredients usually studied in isolation:
diversity indices as a measure of heterogeneity;
endogenous preferences derived from these indices rather than explicit lists;
and structured externalities, where an agent's preference over a unit depends on the labels of its housemates.
The problem speaks to social sustainability,
where diverse, cohesive housing is a challenge for future societies and central decision makers benefit from knowing their options.

Complexity-wise, agent- and unit-stability behave similarly across the two indices,
though some differences are subtle:
for a single house, deciding agent-stability is \NP-hard while unit-stability is polynomial-time solvable.
The largest remaining gaps concern parameterized tractability,
where the Simpson index---sensitive to label multiplicities---makes preprocessing with respect to the input label set harder.

Several directions remain.
Beyond closing the open cases (targeted for the full version),
natural extensions include other diversity indices and stability notions;
seeking homogeneity instead of diversity (e.g., by flipping the signs of~$\Ri$ and~$\Si$);
approximate or relaxed stability admitting side constraints such as occupancy or agent assignment quotas;
and structural generalizations where houses need not partition the units or many-to-one assignments are allowed.
Finally,
we consider incorporating richer preferences under reasonable trade-offs with diversity as an interesting direction for future research.

\bibliography{references}

\clearpage
\onecolumn
\appendix
\appendixProofText

\end{document}